\PassOptionsToPackage{table}{xcolor}
\documentclass[Afour,sageh,times]{sagej}

\usepackage[T1]{fontenc}
\usepackage{cmap}
\usepackage{textcomp}
\usepackage{amsmath,amsfonts,amssymb,amsthm}
\usepackage{bm}
\usepackage{graphicx}
\usepackage{booktabs}
\usepackage{array}
\usepackage{tabularx}
\usepackage{multirow}
\usepackage{makecell}
\usepackage{stfloats}
\usepackage{siunitx}
\usepackage{algorithm}
\usepackage{algpseudocode}
\usepackage{tikz}
\usetikzlibrary{shapes.geometric, arrows.meta, positioning, fit, backgrounds,
                calc, decorations.pathreplacing, shapes.multipart}
\usepackage{url}
\usepackage[hidelinks]{hyperref}
\usepackage{subfiles}
\let\cite\citep

\theoremstyle{plain}
\newtheorem{theorem}{Theorem}
\newtheorem{lemma}[theorem]{Lemma}
\newtheorem{proposition}[theorem]{Proposition}
\newtheorem{corollary}[theorem]{Corollary}
\newtheorem{conjecture}[theorem]{Conjecture}
\theoremstyle{definition}
\newtheorem{definition}[theorem]{Definition}
\newtheorem{assumption}{Assumption}
\newtheorem{problem}{Problem}
\theoremstyle{remark}
\newtheorem{remark}[theorem]{Remark}

\newcommand{\Ad}{\operatorname{Ad}}
\newcommand{\ad}{\operatorname{ad}}
\newcommand{\Log}{\operatorname{Log}}
\newcommand{\Exp}{\operatorname{Exp}}
\newcommand{\Hol}{\operatorname{Hol}}
\newcommand{\se}{\mathfrak{se}(2)}
\newcommand{\SE}{\mathrm{SE}(2)}
\newcommand{\SEthree}{\mathrm{SE}(3)}
\newcommand{\LF}{L_{\mathcal{F}}}

\newcolumntype{Y}{>{\centering\arraybackslash}X}
\newcolumntype{Z}[1]{>{\hsize=#1\hsize\raggedright\arraybackslash}X}
\newcommand{\dd}{\mathrm{d}}
\newcommand{\R}{\mathbb{R}}
\newcommand{\Torus}{\mathbb{T}}
\newcommand{\F}{\mathcal{F}}
\newcommand{\Gr}{\mathcal{G}}

\DeclareMathOperator{\rank}{rank}
\newcommand{\lgap}{\lambda_{\mathrm{gap}}}
\newcommand{\mult}{\operatorname{mult}}
\newcommand{\im}{\operatorname{im}}
\newcommand{\blkdiag}{\operatorname{blkdiag}}
\newcommand{\spec}{\operatorname{spec}}
\newcommand{\symm}{\operatorname{sym}}
\newcommand{\icr}{\mathrm{icr}}
\newcommand{\sr}{\vartheta}

\usepackage{xcolor}

\let\origincludegraphics\includegraphics
\renewcommand{\includegraphics}[2][]{%
  \IfFileExists{#2}{\origincludegraphics[#1]{#2}}%
  {\fbox{\parbox{0.8\linewidth}{\centering\small Missing figure:\\ \path{#2}}}}%
}

\begin{document}

\runninghead{Hajieghrary}

\title{Constraint-Induced Estimation Sheaves for Decentralized Load-Pose Estimation in GNSS-Denied Multi-Vessel Towing}

\author{Hadi Hajieghrary\affilnum{1}}

\affiliation{\affilnum{1}School of Interactive Computing, Georgia Institute of
Technology, Atlanta, Georgia, USA}

\corrauth{Hadi Hajieghrary, Georgia Institute of Technology,
Atlanta, GA 30332, USA.}

\email{Hadi.Hajieghrary@gatech.edu}

\begin{abstract}
A fleet towing a load through taut cables in a GNSS-denied harbor has no absolute frame or fusion center: each agent has drifting odometry and senses only its own cable direction. We treat the cable constraint as organizing joint estimation rather than as a disturbance. It trivializes the agent-frame bundle over the shape torus, and its induced adjoints are locally computable restriction maps of a cellular estimation sheaf. This sheaf is isomorphic to the constant $\se$ sheaf through a mechanics-supplied vertex-wise transformation, enabling load beliefs to be compared without an absolute frame. Its static fusion kernel encodes exactly one global $\SE$ gauge: a full-pose anchor removes it, whereas a position-only anchor leaves one rotation about the pinned point. The metric sets the fusion rate: under a pullback metric, the sheaf Laplacian is similar to the graph Laplacian and fusion matches the graph rate, whereas a shape-blind Euclidean metric incurs a closed-form worst-case slowdown reaching a factor of $146$ at deployment cable lengths. A distributed invariant filter realizes the construction; its frozen fixed-gain surrogate contracts on a declared subspace transverse to the gauge, under a coercivity condition that fails on the shape block pointwise and along the own-heading direction, which no cable channel observes. Under frozen shapes, composing lagged transports without restriction maps can make traversal order matter. For a two-agent round trip, the defect is a bounded, periodic pure translation with exact closed-form amplitude; interleaving the maps removes it at every order. We verify predictions on the reduced plant, with selected robustness claims evaluated on an independent, non-reduced plant.
\end{abstract}


\maketitle

\section{Introduction}
\label{sec:intro}

We study fully decentralized estimation for a fleet of vehicles towing a single heavy load through a congested, GNSS-denied harbor. Each tug has access only to its own drifting odometry and senses only the direction of its own cable. Without an anchor, no absolute reference frame exists in which to express the load pose, no fusion center is present, and no common scalar is available for servoing. All agents reckon relative to a common odometric frame initialized before deployment. Its transformation to the world frame is unknown and drifts, but remains common to all agents. The taut, inextensible cables constitute the agents' only physical coupling. Cooperative manipulation provides the mechanics of such a system, while distributed estimation provides filters over communication graphs. At their intersection, however, the quantity to be fused is not a Euclidean vector, and the coupling constraint is typically modeled as a disturbance rather than as information.

We invert that modeling choice. A taut cable enforces an algebraic relation between the load pose and an agent's own pose. Differentiating this relation yields, at each instant, a hard equation that the agent's estimate must satisfy: the mechanical constraint is a measurement. Each cable constrains only its agent's relationship to the shared load. Two neighboring agents are therefore coupled by comparing their independently maintained beliefs about that load, with one comparison per edge of the communication graph $\Gr=(V,E)$. These per-agent beliefs and edgewise comparison relations define a cellular estimation sheaf $\F_\Sigma$: a vector space at each vertex, a comparison space on each edge, and restriction maps that carry the beliefs at incident vertices into the shared edge space. The designer does not choose these maps. They are the adjoint maps $\Ad_{m(s)}$ induced by the constraint trivialization: explicit, shape-dependent functions of the formation geometry that are computed locally from each agent's own sensing. Together, they make the load-block sheaf isomorphic to the constant sheaf with stalk $\se$ through a transformation that is locally computable precisely because the mechanics supply it. Fusion seeks a global section of $\F_\Sigma$. Its residual ambiguity is characterized by the kernel of the sheaf Laplacian, and the rate at which fusion resolves the remaining disagreement is determined by the Laplacian spectrum in a declared stalk metric. Whether a stale fusion protocol is order-dependent is determined by whether its transports are composed through those same edge maps.

Problem~\ref{prob} in Section~\ref{sec:problem} states four requirements, (i)--(iv), and the paper's four contributions address them. The status of each claim is stated where it appears: established results are presented as theorems, lemmas, propositions, or corollaries, whereas statements not established here are explicitly labeled as conjectures, confined to remarks, or identified as limitations.

\emph{First, constraint-derived comparison maps.} The taut-cable constraint trivializes the bundle of agent frames over the shape torus (Lemma~\ref{lem:m}); the pairwise comparison maps are shape-only and locally computable (Lemma~\ref{lem:edge}); and the resulting load-block estimation sheaf is isomorphic to the constant sheaf through the vertex-wise map $D(s)$ assembled from those local maps (Proposition~\ref{prop:constant}). The novelty does not lie in a nontrivial sheaf topology. Rather, the mechanics give each agent its own block of the trivializing isomorphism, allowing the shared load frame to be reconstructed without absolute sensing. This answers (i).

\emph{Second, the static fusion kernel.} The load-block fusion residual vanishes exactly modulo a single global $\SE$ gauge, $\ker\LF^{L}\cong\se$ (Theorem~\ref{thm:gauge}). One full-pose anchor removes this gauge (Corollary~\ref{cor:pin}), whereas a position-only anchor leaves exactly the rotational freedom about the pinned point (Proposition~\ref{prop:posonly}). These results characterize the static fusion kernel; they do not establish observability of the full dynamic state. Full-state observability instead requires temporal excitation (Proposition~\ref{prop:windowobs}). This answers (ii).

\emph{Third, the fusion metric and the rate.} For every stalk metric, the Dirichlet form of the load block is obtained by congruence from the weighted graph Laplacian (Theorem~\ref{thm:congruence}). The operator representing that form---and therefore its spectrum---depends on the stalk metric. The pullback metric makes the operator similar to $L_{\Gr,w}\otimes I_3$, so the fusion rate equals the graph rate (Theorem~\ref{thm:dichotomy}); this is the rule the filter implements. By contrast, the shape-blind Euclidean metric incurs a multiplicative rate factor bounded below by a closed-form function of the reduced cable length (Corollary~\ref{cor:gapbound}), with values as small as $1/146$ for the deployment cable lengths considered here. This answers (iii) for the fusion operator. The contraction estimate that combines fusion with sensing is proved for a frozen, fixed-gain surrogate of the executed filter (Theorem~\ref{thm:contract}, Proposition~\ref{prop:gamma}). That estimate requires coercivity on a subspace that must be declared rather than assumed to be the whole gauge complement: coercivity fails pointwise on the shape block, where it holds only in the windowed sense (Remark~\ref{rem:notadditive}, Proposition~\ref{prop:windowobs}), and it fails outright along the own-heading direction, which no cable channel observes (Section~\ref{sub:e7}).

\emph{Fourth, a protocol condition under latency.} If lagged transports are composed without first applying the restriction maps, the two traversal orders of a closed walk exhibit a leading-order discrepancy proportional to $\tau^{2}$ under turning motion. The discrepancy is a pure translation whose amplitude admits a closed-form expression and remains bounded and periodic, rather than diverging (Theorem~\ref{thm:floor}, Proposition~\ref{thm:puretrans}, Corollary~\ref{thm:exactamp}). Applying the restriction maps before composition, as prescribed by the sheaf, removes the defect at every order (Remark~\ref{rem:interleave}). This result concerns a particular transport convention, not a fundamental limitation imposed by latency, and it does not imply a steady-state disagreement floor. This answers (iv).

The distributed invariant filter DIEKF-$\Sigma$ (Definition~\ref{def:filter}) realizes this construction. Its fusion step uses the pullback-metric rule with fixed information weights. We adopt this idealization because it is the rule covered by the surrogate analysis. A covariance-intersection variant defined on the same sheaf performs better in practice (Section~\ref{sub:e11}), and developing a contraction theory for that variant is the paper's principal open problem.

Section~\ref{sec:related} positions the work. Section~\ref{sec:problem} defines the plant, the sensing model, and the four requirements. Section~\ref{sec:sheaf} constructs the sheaf, proves the kernel theorem, and settles the metric question. Section~\ref{sec:filter} presents the filter and its surrogate analysis; Section~\ref{sec:floor} presents the latency result; Section~\ref{sec:numerics} provides numerical verification on two plants; and Section~\ref{sec:discussion} presents the limitations and conclusion. Appendix~\ref{app:floor} contains the proofs, the Euclidean-stalk spectral details, the latency details, and the realization and reproducibility tables.

\section{Related Work}
\label{sec:related}

Several bodies of literature provide one ingredient each, but none assembles the complete package: a coordination sheaf whose restriction maps are dictated by a mechanical constraint and whose Laplacian spectrum is determined by the choice of stalk metric.

\emph{Sheaf-Laplacian fusion and coordination sheaves.} Hansen and Ghrist placed the use of cellular sheaves in networked systems, together with the spectral theory of the sheaf Laplacian, on a firm footing~\cite{hansen2019spectral}; work on distributed optimization and consensus over sheaves followed~\cite{hansen2019distributed}. Neural sheaf diffusion learns the same operator~\cite{bodnar2022neural}; Robinson's sensor-integration program derives restriction maps from sensor models~\cite{robinson2017sheaves}; and a chosen-sheaf ADMM framework encompasses consensus, formation, flocking, and multi-target tracking~\cite{hanks2025sheafcoord,hanks2025sheaftrack}. In each case, the restriction maps are prescribed by the designer, learned from data, or obtained from the sensor models. Here, by contrast, they are derived from the constraint and computed locally: $\F_\Sigma$ has maps $\Ad_{m(s)}$ obtained directly from the trivialization, and the sheaf they define is isomorphic to the constant sheaf through the vertex-wise map $D(s)$ (Proposition~\ref{prop:constant}). Asynchronous nonlinear sheaf diffusion~\cite{zhao2025async} establishes linear convergence of sheaf diffusion under bounded communication and computation delays. Section~\ref{sec:floor} is complementary: it concerns not whether delayed diffusion converges, but whether a particular method of composing lagged transports is order-consistent at all.

\emph{Invariant filtering on Lie groups.} The closest precedent in this literature lies in the single-agent setting. The invariant-EKF program~\cite{barrau2017iekf} and its equivariant successors~\cite{vangoor2023eqf} exploit state symmetry to obtain trajectory-independent leading-order error dynamics; our notation follows micro-Lie theory~\cite{sola2018micro}. Distributed cooperative localization extends these ideas to teams, ranging from Kalman-based and invariant multirobot schemes~\cite{roumeliotis2002distributed,xu2023dinekf,zhou2024dinekf} to the covariance-intersection-based DInCIKF~\cite{li2024dincikf}. These methods use inter-agent relative measurements---ranges, bearings, or relative poses between robots---as their sensing interface, and the coupling is an information channel opened by such a measurement. Here, no agent measures any other agent; each measures only its own cable, and the coupling is the mechanical constraint. Consequently, those pipelines cannot directly accommodate this paper's sensing model without redesign (Section~\ref{sub:e11}). This inversion has a single-body precedent: the contact-aided invariant EKF uses a stance-foot constraint as the measurement that arrests odometric drift~\cite{hartley2018contactRSS,hartley2020contact}. Here, the constraint acts pairwise across a communication graph, inducing the sheaf's edge maps (Definition~\ref{def:sheaf}) and making the residual ambiguity a kernel statement (Theorem~\ref{thm:gauge}), rather than a per-configuration unobservable subspace.

\emph{Constrained Kalman filtering and estimation from relative measurements.} The use of an equality constraint as a measurement in a single filter is classical, whether implemented by projection or by a perfect pseudo-observation~\cite{simon2010constrained}. Estimation on graphs from relative measurements~\cite{barooah2007graphs} supplies the other classical half: unanchored relative data determine a configuration only modulo a global action, which one anchor removes. Our kernel theorem transports that fact through shape-dependent, non-orthogonal maps; the new content is what surrounds it. The constraint generates the comparison maps between filters, rather than correcting a single filter's state, and the non-orthogonality of the transport carries a spectral price whose origin lies in the stalk metric and whose exact remedy is a different metric (Theorem~\ref{thm:dichotomy}).

\emph{Bearing-only localization and rigidity theory.} Work in these areas characterizes when a team's relative poses are determined, up to a global similarity or isometry, by a kinematic condition on the bearing graph~\cite{zhao2019bearing}. Rigid-graph formation control builds on that combinatorial condition~\cite{anderson2008rigid}. These are static, graph-generic statements. By contrast, our residual ambiguity arises from the constraint trivialization itself, and the rate at which it is resolved is set by the fusion metric rather than by the rank of a rigidity matrix.

\emph{Consensus with structured weights and with delay.} Matrix-weighted consensus makes the agreement set the kernel of a block Laplacian~\cite{trinh2018matrix}; matrix-scaled consensus achieves agreement up to inverse per-agent scalings~\cite{trinh2022scaled}. The latter is the exact algebraic form of the executed fusion: under the pullback metric, Algorithm~\ref{alg:diekf} is matrix-scaled consensus with scalings $\Ad_{m(s_j)}$. What this paper adds is the origin of those scalings in the constraint and their local computability. The graph connection Laplacian attaches an orthogonal transport to each edge, with its Cheeger inequality~\cite{bandeira2013cheeger} and vector diffusion~\cite{singer2012vdm}; delay margins for scalar protocols are classical~\cite{olfatisaber2004consensus,munz2010delay}. At frozen shapes, our sheaf specializes to both (Proposition~\ref{prop:limits}(ii)). The contrast is that a connection Laplacian is orthogonally similar to a graph Laplacian precisely when flat, whereas the instantaneous sheaf here is flat (Proposition~\ref{prop:limits}(iii)) but its trivialization is nonunitary (Proposition~\ref{prop:nonunitary}). Moreover, our latency result is not a delay margin: lags make transport composition order-dependent, not unstable.

\emph{Synchronization and holonomy obstructions.} The role of flat-bundle holonomy as an obstruction to synchronization recurs across angular synchronization~\cite{singer2011angular}, certifiably correct pose graphs~\cite{rosen2019sesync}, Riemannian consensus~\cite{tron2013riemannian}, initialization analysis~\cite{carlone2015initialization}, twisted Hodge theory~\cite{gao2021synchronization}, and topological multistability~\cite{markdahl2021multistable}, always as a static edge potential fixed by the problem data. Here, the ordering defect is instead generated by latency acting on a formation in motion. It is an ordering statement about one transport convention rather than a bound; whether the commutator admits an Ambrose--Singer curvature interpretation~\cite{ambrose1953holonomy} is left open.

\emph{Delay and consistency in cooperative localization.} Out-of-sequence-measurement filtering~\cite{barshalom2002oosm}, Bayes-tree incremental inference~\cite{kaess2012isam2}, the covariance-intersection family~\cite{julier1997nondivergent,noack2017ici}, and observability-constrained linearization rules~\cite{huang2010observability,huang2011mrcl} are algorithmic: given the delay or the unknown correlation, they design weights and updates that restore consistency. Section~\ref{sec:floor} addresses a logically prior question: before any weighting rule is chosen, composing stale transports around a cycle without the restriction maps is already order-dependent.

\emph{Marine cooperative localization without GNSS.} Cooperative localization of underwater vehicles using acoustic ranging and inter-vehicle data exchange~\cite{bahr2009cooperative,paull2014auv} is the nearest marine precedent for GNSS-denied teams. There, the inter-vehicle coupling is again a measurement between vehicles; here, it is a mechanical constraint involving a common load, and the vehicles never measure one another.

\emph{Cable-constrained cooperative manipulation and marine towing.} The plant's mechanics arise in studies of payloads suspended from multiple vehicles~\cite{sreenath2013dynamics} and aerial co-manipulation with cables~\cite{tognon2018aerial}. On the water, coordinated DP vessels hold back unactuated loads~\cite{ianagui2019dp}, autonomous tug teams tow ships under disturbance~\cite{du2021towing}, and multi-tug positioning of large hulls is classical~\cite{braganza2007tugboats}. These are control results that presume the availability of a load-pose estimate, typically satellite-based. They supply the constraint we exploit and the operations we target, but not the estimation layer under GNSS denial that their controllers would require. Towing hydrodynamics forms a separate literature: the course stability of a towed hull, including its yaw oscillation and slack-towline behavior in turns, is analyzed in~\cite{fitriadhy2011course}. The no-side-slip load assumption adopted in Section~\ref{sec:problem} excludes exactly those regimes; the independent plant of Section~\ref{sub:e16} reintroduces side-slip and slack to measure the resulting cost.

\emph{What is inherited and what is specific.} Congruence of the Dirichlet form, the kernel statement, and instantaneous flatness hold for any cellular sheaf with vertex-determined isomorphic restriction maps and are labeled as elementary where they appear. Specific to the mechanics are the consequences of the maps' particular form: local computability (Lemmas~\ref{lem:m} and~\ref{lem:edge}), the closed-form endpoints (Corollary~\ref{cor:gapbound}), the broadside collapse (Corollary~\ref{cor:inherit}), the metric dichotomy (Theorem~\ref{thm:dichotomy}), the protocol condition of Section~\ref{sec:floor}, and the coincidence of the observability coefficient with the weight law (Proposition~\ref{prop:windowobs}).

\emph{Relation to the companion deployment study.} The companion manuscript~\cite{hajieghrary_tase} reports the physics-based multibody validation of the same estimator on a Drake plant, the staleness campaign on that plant, and lever-enabled sensing for distinct attachment points. This paper contains the sheaf construction, the metric dichotomy, the protocol condition, the surrogate contraction analysis, and the verification campaign of Section~\ref{sec:numerics}; no theorem, figure, or experimental cell is shared.

\section{Problem Statement}
\label{sec:problem}

This section defines the plant, the sensing model, and the objective of decentralized fusion. Every subsequent theorem relies only on assumptions stated here and restates those it uses.

Two conventions apply throughout. Each agent's shape coordinates are the two relative cable angles: one is measured against the load heading and the other against the agent heading. Assumption~\ref{asm:kin}(d) makes both coordinates gauge-invariant. All lengths are normalized by the characteristic length $l_0$ of the stalk metric~\eqref{eq:stalkmetric}, with $l_0=1$\,m used in all numerical results. Under the no-side-slip conditions, the load has the body velocities $(v,\eta)$, whereas each agent has a scalar speed.

\begin{figure}[!tb]
  \centering
\begin{tikzpicture}[>=Stealth, font=\scriptsize,
  vesselj/.style={draw=teal!35!black,fill=teal!45,regular polygon,
                  regular polygon sides=3,minimum size=5.2mm,inner sep=0pt},
  vesseli/.style={draw=black!40,fill=orange!45,regular polygon,
                  regular polygon sides=3,minimum size=4.8mm,inner sep=0pt,opacity=0.5},
  load/.style={draw=black!75,fill=black!8,rounded corners=1.5pt},
  cable/.style={brown!65!black,line width=1.0pt},
  comm/.style={violet!60,dashed,line width=0.7pt},
  ax/.style={->,black!55,line width=0.5pt},
  wedge/.style={fill=teal!22,draw=teal!55!black,line width=0.4pt},
  bx/.style={draw=black!55,rounded corners=1.5pt,inner sep=2.8pt,
             font=\scriptsize,align=center,minimum height=6.5mm},
  flow/.style={->,black!65,line width=0.6pt}]

\begin{scope}
  \node[anchor=west,font=\scriptsize] at (-1.55,3.0)
    {\textbf{(a)}\; the cable fixes two angles};
  \coordinate (pL) at (0.55,0);
  \node[load,minimum width=13mm,minimum height=8mm,anchor=east]
    at ($(pL)+(-0.04,0)$) {$g_L$};
  \draw[ax] (pL) -- ++(0:1.85) node[right,inner sep=1pt,black!60] {$\theta$};
  \path[wedge] (pL) -- ++(0:0.72) arc (0:38:0.72) -- cycle;
  \node at ($(pL)+(19:1.04)$) {$\sigma^{(j)}$};
  \coordinate (pj) at ($(pL)+(38:2.85)$);
  \draw[cable] (pL) -- (pj)
    node[midway,above left=-3pt,inner sep=1pt] {$l$};
  \fill (pL) circle (1.1pt);
  \node[below=2pt of pL,inner sep=0.5pt] {$p_L$};
  \draw[black!35,line width=0.5pt] (pj) -- ++(38:0.95);
  \draw[ax] (pj) -- ++(-8:1.45) node[right,inner sep=1pt,black!60] {$\theta_j$};
  \path[wedge] (pj) -- ++(-8:0.56) arc (-8:38:0.56) -- cycle;
  \node at ($(pj)+(13:1.12)$) {$\sigma^{(j)}_j$};
  \node[vesselj,rotate=-98] at (pj) {};
  \node[black!70,anchor=east] at ($(pj)+(-0.30,0.14)$) {agent $j$};
  \coordinate (pi) at ($(pL)+(-30:2.15)$);
  \draw[cable,opacity=0.30] (pL) -- (pi);
  \node[vesseli,rotate=-70] at (pi) {};
  \node[black!50,anchor=west] at ($(pi)+(0.30,-0.02)$) {agent $i$};
  \draw[comm] (pj) to[bend left=38] (pi);
  \node[violet!60] at ($(pj)!0.52!(pi)+(1.02,0.10)$) {$e$};
  \node[anchor=west,align=left] at (-1.55,-1.85)
    {$s_j=(\sigma^{(j)},\sigma^{(j)}_j)\in\Torus^2$,\qquad
     $g_j=g_L\,m(s_j)$};
\end{scope}

\begin{scope}[shift={(0,-5.15)}]
  \node[anchor=west,font=\scriptsize] at (-1.55,2.45)
    {\textbf{(b)}\; no cable joins $i$ to $j$: the edge compares load beliefs};
  \node[bx,fill=orange!14,minimum width=27mm] (si) at (0.35,1.45)
    {agent $i$\\[-0.5pt] $\hat g_i,\ \hat s_i$};
  \node[bx,fill=teal!14,minimum width=27mm]   (sj) at (5.45,1.45)
    {agent $j$\\[-0.5pt] $\hat g_j,\ \hat s_j$};
  \draw[comm] (si) to[bend left=16]
    node[above,violet!60,inner sep=1.5pt] {$e\in E$} (sj);
  \node[bx,fill=orange!22,minimum width=27mm] (bi) at (0.35,-0.10)
    {$\hat g_{L,i}=\hat g_i\,m(\hat s_i)^{-1}$};
  \node[bx,fill=teal!22,minimum width=27mm]   (bj) at (5.45,-0.10)
    {$\hat g_{L,j}=\hat g_j\,m(\hat s_j)^{-1}$};
  \draw[flow] (si) -- node[right,inner sep=1.5pt,black!55] {own data only} (bi);
  \draw[flow] (sj) -- node[right,inner sep=1.5pt,black!55] {own data only} (bj);
  \node[bx,fill=violet!10,draw=violet!45!black,line width=0.8pt,
        minimum width=24mm,minimum height=7.5mm] (e) at (2.9,-1.65)
    {$\F_\Sigma(e)=\se$};
  \draw[flow] (bi) -- node[below left=-2.5pt,inner sep=1pt] {$\Ad_{m(s_i)}$} (e);
  \draw[flow] (bj) -- node[below right=-2.5pt,inner sep=1pt] {$\Ad_{m(s_j)}$} (e);
  \node[anchor=west,align=left,black!75] at (-1.55,-2.72)
    {residual $r_e$ is the sheaf coboundary;\; no absolute frame enters.};
\end{scope}
\end{tikzpicture}
  \caption{The construction in one picture. \textbf{(a)} agent $j$'s cable
  fixes it to the common attachment $p_L$ at range $l$, and the two angles it
  subtends, one against the load's heading and one against its own, form the
  shape $s_j$; the constraint trivializes the bundle of agent frames over the
  shape torus, $g_j=g_L\,m(s_j)$ (Lemma~\ref{lem:m}). \textbf{(b)} No cable
  joins $i$ to $j$. Each agent reconstructs the load pose from its own odometry
  and cable channel alone (Lemma~\ref{lem:edge}), and a communication edge
  compares the two reconstructions in the shared edge space through the adjoint
  transports $\Ad_{m(s)}$. That comparison is the sheaf coboundary, which fixes
  the gauge of Theorem~\ref{thm:gauge} and the spectrum of
  Theorem~\ref{thm:congruence}.}
  \label{fig:plant}
\end{figure}
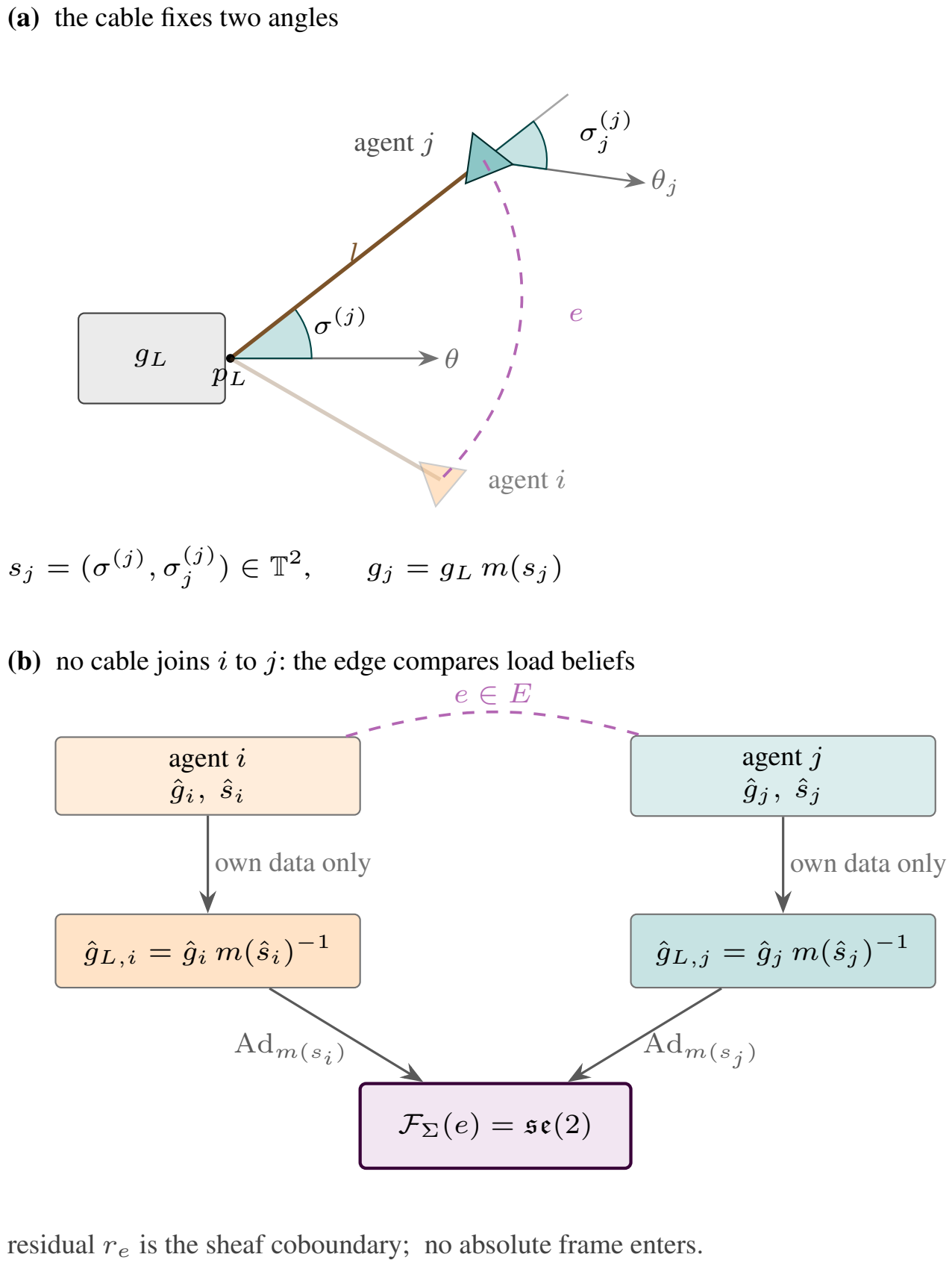

\begin{problem}[Fully decentralized estimation on the constrained manifold]\label{prob}
$N$ vehicles tow one load through taut, inextensible cables of known common
length $l$. The cables are attached at a common point, so the joint
configuration is
\[
\begin{gathered}
(g_L;\,s_1,\dots,s_N)\in\SE\times\Torus^{2N},\\[2pt]
s_j=(\sigma^{(j)},\sigma_j^{(j)})\in\Torus^2 .
\end{gathered}
\]
The environment is GNSS-denied. The agents share a common odometric frame established by a pre-transit calibration. Its transformation to the world is unknown and drifts thereafter. Each agent $j$ integrates odometry in that frame, measures its own pose in it, and senses only its own cable direction. Agents exchange messages over a communication graph $\Gr=(V,E)$, $|V|=N$, with per-edge latency $\tau_e\ge 0$. Agents have no absolute reference frame, no fusion center, and no shared scalar like those used by architectures that decentralize through a single broadcast consensus variable.

Any scheme is assessed against four requirements, independently of the filter and communication schedule used to realize it: (i) the intrinsic object on which decentralized fusion of the agents' beliefs takes place and the maps that compare neighboring beliefs; (ii) the exact residual ambiguity of decentralized fusion; (iii) the metric in which fusion is performed and the resulting rate; and (iv) the effect of latency and motion on the order-consistency of decentralized fusion, together with the protocol condition under which that effect disappears.
\end{problem}

The common-frame hypothesis is more restrictive than a model with fully independent per-agent frames. With independent frames $a_j$, the residual ambiguity is $3+3(N{-}1)$-dimensional rather than $3$, and the additional relative offsets enter the fusion residual. These offsets are plausibly recoverable under persistent shape variation, although we do not establish their observability. We absorb post-calibration relative drift as process noise. Extending the sheaf to carry per-agent frame offsets and recomputing the resulting kernel remain open problems (Section~\ref{sec:discussion}).

\begin{assumption}[Plant, kinematics, frame indifference]\label{asm:kin} (a) The load is a planar rigid body with pose $g_L=(R(\theta),p_L)\in\SE$ and moves without side-slip, so its body twist is $\xi=(v,0,\eta)\in\se$. (b) Agent $j$ is joined to the load by a taut, inextensible cable of known length $l>0$. The cable is attached at the point common to all cables, which is taken as the load-frame origin $p_L$, and at agent $j$'s own reference point. Thus, $p_j=p_L+l\,u(\varphi^{(j)})$ throughout, where $u(\alpha)=(\cos\alpha,\sin\alpha)$ and $\varphi^{(j)}$ is the world cable angle. (c) Agent $j$'s reference point also moves without side-slip, along its heading $\theta_j$ at speed $v_j$. (d) \emph{Frame indifference:} inputs are expressed in body frames and no force in the model depends on absolute position or heading, so the equations of motion are invariant under the simultaneous left $\SE$-action on $g_L$ and on every agent pose. Shape coordinates are $s_j=(\sigma^{(j)},\sigma^{(j)}_j)=(\varphi^{(j)}-\theta,\;\varphi^{(j)}-\theta_j)$. For a single pair, we drop the index and write $s=(\sigma,\sigma_i)$, with $v_i$ denoting the agent's speed and $(v,\eta)$ denoting the load's body velocities, as in Lemma~\ref{lem:m}.
\end{assumption}

Clauses (a)--(c) are kinematic and apply to each agent individually, whereas clause (d) is the sole hypothesis on the forces and permits the $\SE$ dependence to be removed algebraically. Together, they define \emph{taut mode}, in which the cables are inextensible and under tension, both bodies are slip-free, and all cables share the load-frame origin. Item (S2) states the conditions under which the direction channel suffices in this mode, and every subsequent result inherits that qualification. Clause (a) excludes the lateral drift and yaw oscillation that towed hulls exhibit in turns~\cite{fitriadhy2011course}; Section~\ref{sub:e16} measures the cost of that exclusion.

\begin{assumption}[Sensing model]\label{asm:sens}
Each agent measures the cable bearing in its own frame, $y_\varphi=\sigma_i+n_\varphi$, with constant variance $r_\varphi$. A bearing-rate pseudo-measurement $y_u=\dot\varphi+n_u$ with variance $r_u$ is produced by a specified causal first-order differentiator with pole $a$ applied to the bearing stream. Thus, $n_u$ is filtered bearing noise: it is temporally colored and is correlated with $n_\varphi$ at the same instant, with coefficient $\rho=\sqrt{(1+a)/2}$. Both variances are state-independent.
\end{assumption}

The value of $\rho$ follows from the differentiator's discretization. For the first-order recursion with pole $a$, $d_k=a\,d_{k-1}+\tfrac{1-a}{\Delta t}\big(y_{\varphi,k}-y_{\varphi,k-1}\big)$, the noise in $d_k$ is $\tfrac{1-a}{\Delta t}\sum_{q\ge0}a^{q}\big(n_{\varphi,k-q}-n_{\varphi,k-q-1}\big)$, with variance $\big(\tfrac{1-a}{\Delta t}\big)^{2}\big[1+\tfrac{(1-a)^2}{1-a^2}\big]r_\varphi=\big(\tfrac{1-a}{\Delta t}\big)^{2}\tfrac{2}{1+a}r_\varphi$ and covariance $\tfrac{1-a}{\Delta t}r_\varphi$ with $n_{\varphi,k}$; the quotient is $\rho=\sqrt{(1+a)/2}$. A different discretization gives a different $\rho$, and nothing below depends on which, for the reason given next.

We keep two consequences of the differentiator explicit throughout. First, the same-instant correlation enters the joint Fisher information of the two channels through the cross term displayed in (S3). The per-agent weight of Definition~\ref{def:sheaf} is the $(\sigma,\sigma)$ entry of that block. For this entry, the correlation contributes the agent-uniform factor $(1-\rho^2)^{-1}$; therefore, every ratio of weights and every spectral conclusion drawn from them is invariant with respect to $\rho$. Second, the executed filter does not model the temporal coloring. It treats $y_u$ as white at the update rate and therefore overcounts the rate channel's information. The numerical verification evaluates the filter's innovation consistency on that channel. A standard remedy is to augment the filter with the differentiator state, but that augmentation is not exercised here. For these reasons, the quantity $\iota$ defined in (S3) is a design information rate: it is a scalar that orders the agents' rate channels and is not the exact Fisher information of the executed measurement stream.

The standing structure is as follows.
\begin{itemize}
\item[\textbf{(S1)}] \emph{Coordinates.} Under Assumption~\ref{asm:kin}(a)--(b), $M_c\simeq\SE\times\Torus^2$ for each pair, with $\sigma=\varphi-\theta$, $\sigma_i=\varphi-\theta_i$ and the world pose factoring as $g_j=g_L\,m(s_j)$. This factorization is stated in Lemma~\ref{lem:m} and proved in Section~\ref{sec:sheaf}, together with the three constraint identities that it must reproduce.

\item[\textbf{(S2)}] \emph{Sufficiency of the direction channel.} If every output is a function only of the agent's own state and that state evolves independently of the load, all load states are indistinguishable, and only the prior support $|p_L-p_j|\le l$ remains. With the direction channel, in taut mode with $v_i\neq0$, $\cos\sigma_i\neq0$ and $|\sigma|<\pi/2$, the shape pair follows algebraically from the bearing and its filtered rate $\dot\varphi$,
\begin{equation}\label{eq:algobs}
\tan\sigma=\frac{\sin\sigma_i+l\dot\varphi/v_i}{\cos\sigma_i},
\qquad
v=\frac{v_i\cos\sigma_i}{\cos\sigma},
\end{equation}
after which the load pose follows from Lemma~\ref{lem:edge} (Proposition~\ref{prop:algobs}). The conditioning degrades as $\sec\sigma_i$ in \eqref{eq:algobs} and, through the speed slaving, as $\sec\sigma$. This statement concerns the exact kinematic map with $\dot\varphi$ available, not the error state of any particular filter. An implementation that does not propagate the shape dynamics realizes strictly less. Accordingly, Section~\ref{sub:gauge} characterizes what the fusion residual sees rather than trajectory observability.

\item[\textbf{(S3)}] \emph{Information rate.} Under Assumptions~\ref{asm:kin}--\ref{asm:sens}, in the chart $(\sigma_i,\sigma)$ and with $e_1$ the $\sigma_i$ axis, the instantaneous Fisher information of the two channels about the shape pair is
\begin{equation}\label{eq:fisher}
\begin{aligned}
\dot{\mathcal I}(s,v_i)=\frac{1}{1-\rho^{2}}\Big[&
\frac{e_1e_1^{\!\top}}{r_\varphi}
+\frac{v_i^{2}}{l^{2}r_u}\,p\,p^{\!\top}\\
&-\frac{\rho\,v_i}{l\sqrt{r_\varphi r_u}}\big(e_1p^{\!\top}+p\,e_1^{\!\top}\big)
\Big],
\end{aligned}
\end{equation}
where $p=\nabla(\cos\sigma_i\tan\sigma-\sin\sigma_i) =\big(-\sin\sigma_i\tan\sigma-\cos\sigma_i,\ \cos\sigma_i\sec^{2}\!\sigma\big)^{\!\top}$ is the bearing-rate sensitivity (Proposition~\ref{prop:fisher}). The bearing channel contributes a velocity-independent floor, the rate channel contributes a velocity-quadratic rank-one block, and the correlation contributes a cross term that is linear in $v_i$. The per-agent weight in Definition~\ref{def:sheaf} is the $(\sigma,\sigma)$ entry of the rate block,
\begin{equation}\label{eq:iota}
\iota=\frac{v_i^{2}\cos^{2}\!\sigma_i\sec^{4}\!\sigma}{l^{2}r_u},
\qquad
\iota^{-1}=r_u\Big(\frac{\partial\sigma}{\partial\dot\varphi}\Big)^{2}.
\end{equation}
This weight is the conditional information about $\sigma$ with $\sigma_i$ known, up to the uniform factor $(1-\rho^2)^{-1}$, while $\Xi=\tfrac{1}{l^2r_u}pp^{\!\top}$ is the gain map of Definition~\ref{def:filter}.

\item[\textbf{(S4)}] \emph{Non-orthogonality of the transports.} $\Ad_{(R,t)}$ is orthogonal for the Euclidean structure on $\se$ iff $t=0$, and every cable has $|t|=l>0$, so $\Ad_{m(s)}$ is never orthogonal (Lemma~\ref{lem:notorth}). This is why the stalk metric matters. In the shape-blind metric, the sheaf Laplacian is a congruence of the graph Laplacian but not a similarity, and the spectral gap acquires a dependence on shape and cable length that a different, equally local metric removes (Section~\ref{sub:dichotomy}).
\end{itemize}

The four principal results depend on the edge weights only through $w_e>0$ and therefore require only Assumption~\ref{asm:kin}. Consequently, relaxing the sensing model of Assumption~\ref{asm:sens} would forfeit Corollary~\ref{cor:inherit} but none of the other results.

\section{The Constraint-Induced Estimation Sheaf, Its Gauge, and Its Metric}
\label{sec:sheaf}

A cellular sheaf on the graph $\Gr$ assigns a vector space $\F(j)$ (a \emph{stalk}) to each agent and a vector space $\F(e)$ to each edge. For each incidence $j\triangleleft e$, it also assigns a linear \emph{restriction map} $\rho_{j\triangleleft e}\colon\F(j)\to\F(e)$ that carries an agent's local data into the space in which it is compared with its neighbor's. The \emph{coboundary} $\delta$ evaluates the disagreement on every edge: $(\delta x)_e=\rho_{j\triangleleft e}x_j-\rho_{i\triangleleft e}x_i$. A \emph{global section} is an assignment satisfying $\delta x=0$. The \emph{sheaf Laplacian} is the operator representing the weighted disagreement energy $\sum_ew_e|(\delta x)_e|^2$ under a declared inner product on the stalks. With scalar stalks and identity maps, this operator is the ordinary graph Laplacian. Here, the stalks are Lie-algebra errors, and the maps are dictated by the cable constraint. The entire construction rests on one exact identity: the constraint itself trivializes the bundle of agent frames over the shape torus.

\begin{lemma}[Constraint trivialization]\label{lem:m}
Under Assumption~\ref{asm:kin}(a)--(b), let $g_L\in\SE$ be the load pose and let $s_j=(\sigma^{(j)},\sigma_j^{(j)})$ be agent $j$'s shape pair. Then agent $j$'s world pose is
\begin{equation}
\begin{gathered}
g_j \;=\; g_L\, m(s_j),\\[3pt]
m(\sigma,\sigma_i)\;=\;\big(R(\sigma-\sigma_i),\; l\,(\cos\sigma,\,\sin\sigma)\big)\in\SE,
\end{gathered}
\label{eq:m}
\end{equation}
and \eqref{eq:m} reproduces the cable-length constraint, the world cable angle $\varphi=\theta+\sigma$, and the heading relation $\theta_j=\theta+\sigma^{(j)}-\sigma_j^{(j)}$ identically.
\end{lemma}
\begin{proof}
$g_L\,m$ has the translation $p_L+R(\theta)\,l(\cos\sigma,\sin\sigma)=p_L+l(\cos(\theta{+}\sigma),\sin(\theta{+}\sigma))$, which gives $|p_j-p_L|=l$ and $\varphi=\theta+\sigma$; its rotation is $R(\theta+\sigma-\sigma_i)$.
\end{proof}

\begin{lemma}[Edge maps are shape-only and locally computable]\label{lem:edge}
Under Assumption~\ref{asm:kin}(a)--(b), for agents $i,j$ attached at the common point by cables of known length $l$, the relative pose is
\begin{equation}
g_i^{-1}g_j \;=\; m(s_i)^{-1}m(s_j),
\label{eq:rel}
\end{equation}
independent of $g_L$. Moreover, agent $j$ can express the load pose using only its own data, $g_L = g_j\,m(s_j)^{-1}$, where $g_j$ is its own pose in the common odometric frame and $s_j$ is its own shape, recovered algebraically from its own cable-direction channel under the conditions of item (S2) (Proposition~\ref{prop:algobs}).
\end{lemma}

Lemma~\ref{lem:edge} makes a \emph{constraint-induced} sheaf possible. The maps identifying neighboring belief spaces are derived from the constraint geometry and are computable by each agent from local measurements. This local computability allows each agent to reconstruct the shared load frame without absolute sensing.

\subsection{The estimation sheaf and its two metrics}\label{sub:sheaf}

Fix the \emph{body-frame reduction} in which each agent's stalk coordinates are errors expressed in its current body frame, using the relation $\hat g_L^{-1}\hat g^{(j)}=m(\hat s_j)$ from Lemma~\ref{lem:edge}. Let $\pi_L$ denote the projection of an agent's error onto its load block.

\emph{Conventions, fixed once.} Fix a characteristic length $l_0$ and give $\se$ the inner product 
\begin{equation}
\label{eq:stalkmetric} \big\langle(v,\omega),(v',\omega')\big\rangle_{l_0} =\frac{v^{\!\top}v'}{l_0^{2}}+\omega\omega' .
\end{equation}
The associated Gram matrix is $G_0=\operatorname{diag}(l_0^{-2},l_0^{-2},1)$, which renders the translational and angular components commensurable; write $\bar l=l/l_0$ for the reduced cable length. Every edge space carries \eqref{eq:stalkmetric}. A stalk carries either the same inner product (the \emph{Euclidean} stalk metric, with Gram matrix $G_j=G_0$) or the \emph{pullback} inner product with Gram matrix $G_j=\Ad_{m(s_j)}^{\!\top}G_0\Ad_{m(s_j)}$ (Theorem~\ref{thm:dichotomy}). The metric in force is always declared. Edge weights are positive scalars $w_e$ that act as the operator $w_eI$ on the edge space. Two objects must then be distinguished. The \emph{Dirichlet form} is the quadratic function
\begin{equation}\label{eq:dirichlet}
\mathcal E(x)=\sum_{e\in E}w_e\,\big|(\delta x)_e\big|_{l_0}^{2}
=x^{\!\top}\,\delta^{\!\top}(W\otimes G_0)\,\delta\,x ,
\end{equation}
where $W=\operatorname{diag}(w_e)$ and $\delta$ is the coboundary matrix. The Dirichlet form does not depend on the stalk metric. The \emph{sheaf Laplacian} is the operator representing that form in the stalk inner product,
\begin{equation}\label{eq:operator}
\LF=G^{-1}\,\delta^{\!\top}(W\otimes G_0)\,\delta=\delta^{*}W\delta ,
\quad G=\blkdiag_j(G_j),
\end{equation}
where the adjoint $\delta^{*}=G^{-1}\delta^{\!\top}(I\otimes G_0)$ is taken from the stalk metric to the edge metric. Its spectrum is the set of generalized eigenvalues of the form matrix relative to $G$, and therefore depends on the stalk metric. Unless the pullback metric is declared, adjoints, orthogonality, and spectra are taken in the Euclidean stalk metric.

\begin{definition}[Estimation sheaf $\F_\Sigma$; sheaf Laplacian]\label{def:sheaf}
The \emph{estimation sheaf} of the constrained system over $\Gr$ is the cellular sheaf $\F_\Sigma$ with
\[
\begin{gathered}
\F_\Sigma(j)=\underbrace{\se}_{\text{load error}}\oplus\underbrace{\R^2}_{\text{shape error}},
\qquad
\F_\Sigma(e)=\se,\\[4pt]
\rho_{j\triangleleft e}\;=\;\Ad_{m(s_j)}\circ\pi_L ,
\end{gathered}
\]
whose restriction maps are induced by the constraint through \eqref{eq:m} and hence are smooth functions on the shape torus $\Torus^{2N}$. Fix the coboundary orientation once: for every edge $e=\{i,j\}$, take $j$ as its positive end and set $(\delta x)_e=\rho_{j\triangleleft e}x_j-\rho_{i\triangleleft e}x_i$ (the Laplacian is orientation-independent). The load-block Laplacian $\LF^{L}$ is the restriction of \eqref{eq:operator} to the load blocks under the declared stalk metric, with edge weights
\begin{equation}\label{eq:weights}
w_e=\big(\iota_i^{-1}+\iota_j^{-1}\big)^{-1}
\end{equation}
(series composition), where $\iota_j$ is the per-agent design information rate in \eqref{eq:iota}, capped as in \eqref{eq:cap}.
\end{definition}

The spectral results below require only positive weights. Theorems~\ref{thm:congruence}, \ref{thm:gauge}, and~\ref{thm:dichotomy}, together with Corollary~\ref{cor:gapbound}, hold verbatim for any $w_e>0$. The model $\iota_j$ enters only the conditioning claim of Corollary~\ref{cor:inherit}. Three degenerate limits locate the construction among its nearest relatives.

\begin{proposition}[Degenerate limits; nearest structures]\label{prop:limits}
\emph{(i)} Trivial constraint and common frame ($m\equiv e$): $\F_\Sigma$ is the constant sheaf and $\LF=L_{\Gr}\otimes I_3$, ordinary consensus. \emph{(ii)} Frozen shapes: $\F_\Sigma$ is a connection graph with fixed transports, and $\LF$ is a graph connection Laplacian / matrix-weighted Laplacian. \emph{(iii)} The maps $\rho$ compose exactly around every cycle at a common instant, $\prod_c m(s_{i_k})^{-1}m(s_{i_{k+1}})=e$, so the \emph{instantaneous} sheaf is flat (trivializable).
\end{proposition}
Parts (i)--(ii) follow by inspection of Definition~\ref{def:sheaf}; part (iii) telescopes in \eqref{eq:rel}.

The following stronger exact statement of flatness provides the principal structural result of this section and explains why no absolute frame is needed.

\begin{proposition}[The load-block sheaf is the constant sheaf, transported]\label{prop:constant}
Let $\F_\Sigma^{L}$ be the load-block sheaf ($\F(j)=\se$, $\rho_{j\triangleleft e}=\Ad_{m(s_j)}$) and $\underline{\se}$ the constant sheaf ($\F(j)=\F(e)=\se$, all restriction maps the identity). The vertex-wise map $D(s)=\bigoplus_j\Ad_{m(s_j)}$, with the identity on every edge, is an isomorphism of cellular sheaves $\F_\Sigma^{L}\to\underline{\se}$. In particular, every cohomological invariant of $\F_\Sigma^{L}$ is that of the constant sheaf, and the coboundary of $\F_\Sigma^{L}$ is the ordinary graph coboundary applied to $y=D(s)x$.
\end{proposition}
\begin{proof}
A morphism of cellular sheaves is a family of linear maps on the stalks and edges that commute with the restriction maps. With $\phi_j=\Ad_{m(s_j)}$ on stalks and $\phi_e=I$ on edges, $\phi_e\circ\rho_{j\triangleleft e}=\Ad_{m(s_j)} =\mathrm{id}\circ\phi_j$ for every incidence. Each $\phi_j$ is invertible, so $\phi$ is an isomorphism. Writing $y_j=\Ad_{m(s_j)}x_j$ gives $(\delta x)_e=y_j-y_i$.
\end{proof}

What the mechanics contribute is therefore not a nontrivial sheaf but the isomorphism $D(s)$. Each agent computes its own block $\Ad_{m(s_j)}$ from its own cable channel (Lemma~\ref{lem:edge}), allowing the team to compare load beliefs in a common frame that no agent measures. All subsequent spectral properties depend on one further choice---the stalk metric---because $D(s)$ is never an isometry.

\begin{proposition}[No unitary trivialization]\label{prop:nonunitary} The isomorphism of Proposition~\ref{prop:constant} is never an isometry under the Euclidean stalk metric: $\Ad_{(R,t)}$ is $G_0$-orthogonal if and only if $t=0$, whereas here $|t|=l>0$ always (Lemma~\ref{lem:notorth}). Hence, $\spec\LF^{L}$ can depend on the shapes under the Euclidean stalk metric even at fixed weights; Figure~\ref{fig:spectral}(a) shows that it does. The estimation sheaf is flat but not unitarily flat.
\end{proposition}

\begin{theorem}[Congruence of the Dirichlet form]\label{thm:congruence} For any stalk metric and any $w_e>0$, the load-block Dirichlet form factors as
\begin{equation}\label{eq:congruence}
\begin{gathered}
\mathcal E^{L}(x)\;=\;y^{\!\top}\big(L_{\Gr,w}\otimes G_0\big)\,y,\\[2pt]
y=D(s)\,x,\qquad D(s)=\bigoplus_j \Ad_{m(s_j)},
\end{gathered}
\end{equation}
where $L_{\Gr,w}$ is the ordinary weighted graph Laplacian. The form matrix $D^{\!\top}(L_{\Gr,w}\otimes G_0)D$ is congruent to $L_{\Gr,w}\otimes G_0$, so the two matrices have the same rank and inertia. The operator $\LF^{L}$ representing the form in a stalk metric $G$ shares the eigenvalues of $L_{\Gr,w}\otimes I_3$ only when the two operators are similar. The Euclidean metric does not provide such a similarity (Proposition~\ref{prop:nonunitary}), whereas the pullback metric does (Theorem~\ref{thm:dichotomy}).
\end{theorem}
\begin{proof}
By Proposition~\ref{prop:constant}, $(\delta x)_e=y_j-y_i$, and hence $\mathcal E^{L}(x)=\sum_ew_e|y_j-y_i|_{l_0}^2=y^{\!\top}(L_{\Gr,w}\otimes G_0)y$. Congruence preserves rank and inertia by Sylvester's law of inertia. By \eqref{eq:operator}, the operator is $G^{-1}D^{\!\top}(L_{\Gr,w}\otimes G_0)D$, and its eigenvalues are those of $L_{\Gr,w}\otimes I_3$ exactly when the two operators are similar.
\end{proof}

\subsection{The static fusion kernel}\label{sub:gauge}\label{sec:gauge}

The restriction maps act exclusively on the load block of each stalk, so the shape-error block is not compared across edges. Consequently, every shape assignment defines a global section, and $H^0(\F_\Sigma)=\ker\LF^{L}\oplus\R^{2N}$. The second summand encodes no aspect of cooperative fusion because the shape is recovered locally by each agent, as described in item (S2). The fusion residual is recorded solely in the load block, whose kernel we now compute. This kernel does not depend on the stalk metric because it is the kernel of the form \eqref{eq:dirichlet}.

\begin{theorem}[The static load-block fusion kernel is one global gauge]\label{thm:gauge}
Under Assumption~\ref{asm:kin}, let $\Gr$ be connected and $w_e>0$. Then, in either stalk metric,
\[
\ker\LF^{L} \;=\;\big\{\big(\Ad_{m(s_j)}^{-1}c\big)_{j\in V}\;:\;c\in\se\big\}\;\cong\;\se .
\]
The harmonic load-block sections are precisely the representations of a common load-frame perturbation $c$ in the respective body frames. Therefore, the inter-agent load-pose fusion residual is consistent modulo a single global $\SE$ gauge. This theorem characterizes only the nullspace of the static fusion residual. Observability of the full pose, shape, and bias dynamics requires temporal excitation (Proposition~\ref{prop:windowobs}) and is not established here.
\end{theorem}
\begin{proof}
$x\in\ker\LF^{L}\iff\mathcal E^{L}(x)=0\iff\delta x=0\iff
\Ad_{m(s_i)}x_i=\Ad_{m(s_j)}x_j$ on every edge. Connectedness propagates the common value $c$. All $\Ad$ are invertible, so the section is unique for each $c$, and $c\mapsto x$ is injective. Equivalently, by Proposition~\ref{prop:constant}, $\ker\LF^{L}=D^{-1}\ker(L_{\Gr,w}\otimes I_3)$.
\end{proof}

\begin{corollary}[Pinning]\label{cor:pin}
If one agent $a$ carries an absolute full-pose channel---an anchor measuring position and heading---the fused operator acquires a vertex potential $\LF^{L}+A_a$ with $A_a=\blkdiag(0,\dots,\Pi_a,\dots,0)$ and $\Pi_a\succ0$ on agent $a$'s load stalk. Then $\ker(\LF^{L}+A_a)=0$: a single anchor removes the gauge from the static kernel, and $\lambda_{\min}(\LF^{L}+A_a)$ becomes the relevant rate. This statement concerns the kernel. The rate at which an anchored team removes its gauge error and the transient coupling of that decay into the transverse error are dynamic quantities measured in Section~\ref{sub:e7}.
\end{corollary}

\begin{proposition}[Position-only pinning leaves exactly one direction]\label{prop:posonly} If the channel at agent $a$ measures position alone, $\Pi_a$ has rank two (the translation rows) and
\[
\begin{gathered}
\ker\big(\LF^{L}+A_a^{\mathrm{pos}}\big)
=\big\{\big(\Ad_{m(s_j)}^{-1}c\big)_j:\;c\in\mathcal K_a\big\},\\[2pt]
\mathcal K_a=\operatorname{span}\,\Ad_{m(s_a)}e_\omega .
\end{gathered}
\]
This kernel is exactly one-dimensional at every shape. The remaining gauge element has a translation component that vanishes in agent $a$'s stalk and corresponds to the residual rotation about the pinned point. \end{proposition}
\begin{proof}
Both summands are positive semidefinite, so the kernel is the intersection of $\ker\LF^{L}$ (Theorem~\ref{thm:gauge}) with $\ker A_a^{\mathrm{pos}}$; that is, it consists of gauge elements whose stalk-$a$ translation components vanish. The map $c\mapsto(\Ad_{m(s_a)}^{-1}c)_{\mathrm{trans}}$ is the composition of an isomorphism with a surjective projection and therefore has rank two at every shape. Its kernel is the span of $\Ad_{m(s_a)}e_\omega$, where $e_\omega$ is the rotation generator.
\end{proof}

Proposition~\ref{prop:posonly} predicts that a full-pose anchor contracts the heading component, whereas a position-only beacon leaves it unconstrained. We measure this effect as a factor of $760$ on the independent plant described in Section~\ref{sub:e16}.

\subsection{The spectral penalty is a property of the fusion metric}\label{sub:dichotomy}

Theorem~\ref{thm:congruence} leaves the spectrum dependent on the stalk metric. This metric is a design choice that each agent can make locally because each agent knows $\Ad_{m(s_j)}$ from its own cable channel. One such choice removes all additional dependence on shape and cable length induced by the stalk geometry.

\begin{theorem}[Metric dichotomy]\label{thm:dichotomy}
Let $\Gr$ be connected and $w_e>0$. Give agent $j$'s load stalk the pullback inner product with Gram matrix $G_j=\Ad_{m(s_j)}^{\!\top}G_0\,\Ad_{m(s_j)}$, keeping the edge metric $G_0$ and the weights $w_e$. Then the load-block Laplacian is given by the similarity transformation \begin{equation}\label{eq:dichotomy}
\begin{gathered}
\LF^{L}\;=\;D^{-1}\big(L_{\Gr,w}\otimes I_3\big)D,\\[2pt]
\spec\LF^{L}=\spec\big(L_{\Gr,w}\otimes I_3\big),
\end{gathered}
\end{equation}
so fusion runs at the graph rate $\lambda_2(L_{\Gr,w})$ for every shape, cable length, and graph. The pullback stalk norm of $x_j$ is the $G_0$-norm of the load-frame error $\epsilon_j=\Ad_{m(s_j)}x_j$. Thus, the dichotomy has a direct interpretation: measuring the error in the common load frame, where it lives, yields consensus at the graph rate; measuring it in body-stalk coordinates with a shape-blind metric incurs the factor in Corollary~\ref{cor:gapbound}.
\end{theorem}
\begin{proof}
With $G=\blkdiag(G_j)=D^{\!\top}(I_N\otimes G_0)D$, the operator \eqref{eq:operator} representing the form \eqref{eq:congruence} is
\begin{align*}
\LF^{L}&=G^{-1}D^{\!\top}(L_{\Gr,w}\otimes G_0)D\\
&=D^{-1}(I_N\otimes G_0)^{-1}D^{-\!\top}D^{\!\top}(L_{\Gr,w}\otimes G_0)D\\
&=D^{-1}(I_N\otimes G_0^{-1})(L_{\Gr,w}\otimes G_0)D ,
\end{align*}
and $(I_N\otimes G_0^{-1})(L_{\Gr,w}\otimes G_0)=L_{\Gr,w}\otimes I_3$.
\end{proof}

\begin{corollary}[The Euclidean stalk metric: lower endpoint of the penalty]\label{cor:gapbound}
Let $\Gr$ be connected and $w_e>0$, and take the Euclidean stalk metric. Define $\theta_-(\bar l):=\tfrac12\big(2+\bar l^{2}-\sqrt{\bar l^{4}+4\bar l^{2}}\big)$, the smallest eigenvalue of $\Ad_{m(s)}^{*}\Ad_{m(s)}$ in the metric \eqref{eq:stalkmetric}; it is a function only of the reduced cable length. Let $\lgap$ denote the smallest positive eigenvalue. Then, for every $s$,
\begin{equation}\label{eq:theta}
\lgap(\LF^{L}(s))=\sr(s)\,\lambda_2(L_{\Gr,w}),
\qquad \sr(s)\;\ge\;\theta_-(\bar l),
\end{equation}
where $\sr(s)$ is a spectral ratio. The lower endpoint is attained at every shape whenever $3\mult\lambda_2(L_{\Gr,w})>2N$; in particular, $\sr\equiv\theta_-(\bar l)$ on the complete graph for $N\ge4$. The condition number of every $\Ad_{m(s)}$ in the metric \eqref{eq:stalkmetric} at $\bar l=1$ is the universal constant $\varphi^2=(3+\sqrt5)/2\approx2.618$, independent of shape. With $l_0=1$\,m, $\theta_-(1)=0.382$ and $\theta_-(12)=0.00685$, so, on an attainment graph, the Euclidean-stalk rule for a $12$\,m cable runs at $1/146$ of the graph rate. The spectrum depends only on the load-frame angles $\sigma^{(j)}$, never on the body-frame angles. The upper endpoint $\sr\le1$ is proved in two cases and conjectured in general (Appendix~\ref{app:spectral}).
\end{corollary}
\begin{proof}
By Theorem~\ref{thm:congruence}, the load-block form is $D^{*}MD$ with $M=L_{\Gr,w}\otimes G_0$, taken relative to the stalk metric $I_N\otimes G_0$, and $D$ is invertible. The kernel $\ker M$ is three-dimensional for connected $\Gr$, so $\lambda_2(L_{\Gr,w})=\lambda_4(M)$ and $\lgap(\LF^{L})=\lambda_4(D^{*}MD)$. Ostrowski's theorem~\cite{hornjohnson2013} gives $\lambda_4(D^{*}MD)=\sr\lambda_4(M)$ with $\sr\in[\lambda_{\min}(D^{*}D),\lambda_{\max}(D^{*}D)]$, and $\Ad_{m(s)}^{*}\Ad_{m(s)}$ has eigenvalues $\{\theta_-,1,\theta_-^{-1}\}$ in the metric \eqref{eq:stalkmetric} at every shape (Appendix~\ref{app:spectral}), which gives $\lambda_{\min}(D^{*}D)=\theta_-(\bar l)$. The attainment construction, the load-frame-angle statement, and the two proved cases of the ceiling are given in Appendix~\ref{app:spectral}.
\end{proof}

\begin{remark}[Implementation: one symbol; the executed rule]\label{rem:onesymbol}
The stalk metric enters Algorithm~\ref{alg:diekf} only through the adjoint used in its fusion line. Euclidean stalks give $\rho_{j\triangleleft e}^{*}=G_0^{-1}\Ad_{m(s_j)}^{\!\top}G_0$, whereas the pullback metric gives $\rho_{j\triangleleft e}^{*}=\Ad_{m(s_j)}^{-1}$. Under the latter metric, the fusion step performs consensus on the reconstructed load poses $\hat g_{L,j}$ with weights $w_e$. This is matrix-scaled consensus~\cite{trinh2022scaled} with scalings $\Ad_{m(s_j)}$, and it is the rule executed by the filter (Definition~\ref{def:filter}). Its spectral statement is exact by \eqref{eq:dichotomy}: the spectrum is $\spec(L_{\Gr,w(s)}\otimes I_3)$, shape enters only through the scalar weights, and the broadside collapse of Corollary~\ref{cor:inherit} transfers verbatim through them. Section~\ref{sub:e9} measures the dichotomy at its predicted size, and Appendix~\ref{app:spectral} shows that discretization compounds the Euclidean penalty. A covariance-driven metric $G_j=\Sigma_j^{-1}$ is the natural third choice; it lies outside the scalar-weight similarity class and remains future theory (Remark~\ref{rem:ci}).
\end{remark}

\begin{corollary}[Network inheritance of the conditioning singularities]\label{cor:inherit}
Under Assumptions~\ref{asm:kin}--\ref{asm:sens} and the weight law \eqref{eq:weights}, suppose an agent approaches broadside, $\cos\sigma_j^{(j)}\to0$, or stops, $v_j\to0$. Its design information rate $\iota_j\to0$, every incident edge loses weight simultaneously, the vertex becomes isolated, and $\lambda_2(L_{\Gr,w})\to0$. Thus, the per-agent singular circle of item (S2) manifests as network-level estimation collapse under either stalk metric. The phenomenon is agent-local rather than edge-local: a single dead edge on a cycle preserves a connected path and does not collapse the gap. At $\sigma^{(j)}\to\pi/2$, the same $\iota_j$ diverges. This divergence marks the breakdown of taut-mode kinematic validity, where the speed slaving $v=v_i\cos\sigma_i\sec\sigma$ of item (S2) also diverges; it does not correspond to unbounded information. We therefore employ capped weights,
\begin{align}
\label{eq:cap}
\iota_j^{\mathrm{cap}}=\min\{\iota_j,\iota_{\max}\},\\
w_{ij}=\big[(\iota_i^{\mathrm{cap}})^{-1}+(\iota_j^{\mathrm{cap}})^{-1}\big]^{-1},\nonumber
\end{align}
where $\iota_{\max}$ is a declared model-validity bound and is dimensionless,
like $\iota$. The executed weight configuration is stated in
Section~\ref{sec:numerics} and recorded in the replay package.
\end{corollary}

\begin{figure*}[t]
\centering
\includegraphics[width=\textwidth]{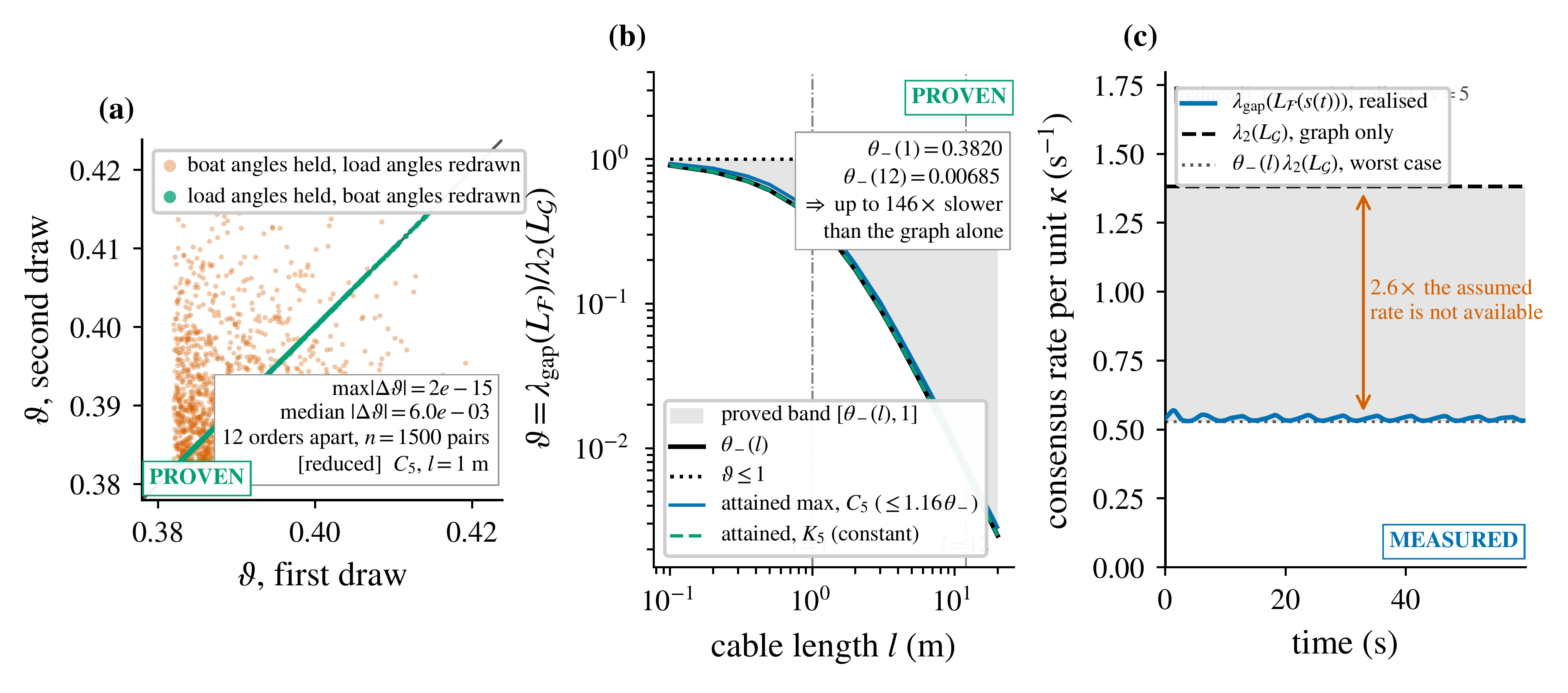}
\caption{The Euclidean-stalk spectral ratio $\sr$; the panels distinguish it from the eigenvalue $\theta_-(\bar l)$. \textbf{(a)}~Paired draws at fixed weights on $C_5$, $l=1$\,m: over $1500$ shape pairs, holding the load-frame angles and redrawing only the body-frame ones (green) moves $\sr$ by at most $2\times10^{-15}$, while the converse draw (orange) moves it by a median of $6\times10^{-3}$ (Proposition~\ref{prop:loadonly}). \textbf{(b)}~$\sr$ over cable length ($l_0=1$\,m): the solid curve is the proved lower endpoint $\theta_-(\bar l)$ of Corollary~\ref{cor:gapbound}; the dotted line at $1$ is the conjectured ceiling, and the shaded region the panel labels ``proved band'' is proved only at its lower edge (Appendix~\ref{app:spectral}). Over $20{,}000$ random taut shapes the attained values never exceed $1.16\,\theta_-(\bar l)$; on $K_5$, where $\lambda_2$ has multiplicity $4$ and $3\mult\lambda_2=12>2N=10$, $\theta_-(\bar l)$ is attained identically at every shape, as Corollary~\ref{cor:gapbound} requires. \textbf{(c)}~The same quantity along a maneuver, against the rate a graph-only analysis assumes. Under the pullback metric of Theorem~\ref{thm:dichotomy}, $\sr\equiv1$ and panels (b)--(c) collapse to the graph line.}
\label{fig:spectral}
\end{figure*}

\section{The Distributed Filter}
\label{sec:filter}

Section~\ref{sec:sheaf} treats the static problem: it characterizes a consistent global section and explains how $\LF^{L}$ measures departure from one. We now turn to the dynamic estimator. Each agent maintains an invariant filter on its own load-block belief and exchanges edge-local messages. Their interaction is a sheaf-diffusion flow driven by $\LF^{L}$. The analysis in this section concerns a frozen fixed-gain surrogate of the executed filter, and we maintain that distinction throughout. The surrogate separates two modes: the gauge is neutrally stable, whereas the transverse modes contract at a rate determined by the combined dissipation from sensing and fusion. The executed filter instead uses a covariance-driven gain; its behavior is measured against that of the surrogate in Section~\ref{sub:e7}. We write $\lgap$ rather than $\lambda_2$ because, by Theorem~\ref{thm:gauge}, $\ker\LF^{L}$ is three-dimensional. Consequently, $\lambda_2(\LF^{L})\equiv0$, and only $\lambda_2(L_{\Gr,w})$ retains its usual meaning.

\emph{Conventions, fixed once.} The invariant error is $\epsilon_j=\Log(\hat g_{L,j}^{-1}g_L)$. We use the retraction $\hat g\leftarrow\hat g\,\Exp(\chi)$, under which $\epsilon^{+}=\epsilon-\chi+O(|\cdot|^2)$. Thus, the retraction subtracts the increment from the error, fixing the signs below. The stalk coordinates are $x_j=\Ad_{m(s_j)}^{-1}\epsilon_j$, for which $\rho_{j\triangleleft e}x_j=\epsilon_j$. We adopt the coboundary orientation of Definition~\ref{def:sheaf}, $(\delta x)_e=\rho_{j\triangleleft e}x_j-\rho_{i\triangleleft e}x_i$. Every $\Log$ denotes the principal branch; all statements are local to the relevant injectivity radius, and shape residuals are wrapped to $(-\pi,\pi]$.

\begin{definition}[DIEKF-$\Sigma$]\label{def:filter}
Each agent $j$ executes the cycle in Algorithm~\ref{alg:diekf}. First, it propagates its own pose under the left-invariant $\SE$ model. The model is group-affine, so the log-linear error machinery of the invariant-filtering literature~\cite{barrau2017iekf,barrau2018annrev} applies and yields an autonomous, trajectory-independent linearization. Second, the agent performs a measurement correction using the bearing and bearing-rate channels, the Jacobians and noise model of Assumption~\ref{asm:sens}, and the gain map $\Xi$ of \eqref{eq:fisher}. Third, once per fusion epoch $\Delta_c$, it executes a sheaf-diffusion step at rate $\kappa$ in the pullback stalk metric of Theorem~\ref{thm:dichotomy}. The weighted residual is applied directly to the reconstructed load pose, making the fusion step a consensus update on the reconstructions $\hat g_{L,j}$ with the fixed information weights $w_e$ of \eqref{eq:cap}. Each agent reconstructs the load pose from its own data as $\hat g_{L,j}=\hat g^{(j)}m(\hat s_j)^{-1}$ (Lemma~\ref{lem:edge}), and comparisons across an edge are made directly between these group-level reconstructions. Agent $j$'s residual relative to the message from neighbor $i$ is
\begin{equation}\label{eq:edgeresid}
r_e\;=\;\Log\!\big(\hat g_{L,j}^{-1}\,\hat g_{L,i}\big),
\end{equation}
which has the expansion
$r_e=\rho_{j\triangleleft e}x_j-\rho_{i\triangleleft e}x_i+O(|x|^2)$. Its first-order term is the sheaf coboundary of Definition~\ref{def:sheaf} evaluated on the stalk errors, and it contains no zeroth-order term. At first order, the sender's nonlinear reconstruction applies the sender's restriction map: the differential of $\hat g_{L,i}=\hat g^{(i)}m(\hat s_i)^{-1}$ maps a stalk error to the load-frame error $\epsilon_i=\rho_{i\triangleleft e}x_i$. Thus, the residual realizes the coboundary to first-order using transmitted estimates alone and vanishes identically at agreement for every load pose. Through the retraction, the fusion step implements first-order gradient descent on the Dirichlet energy $\mathcal E^{L}(x)$ in the pullback stalk metric. The fixed-weight fusion rule is an idealization: it is the rule covered by the surrogate analysis in this section; it does not use the transmitted covariances, and a covariance-intersection variant that does use them is measured to outperform it (Section~\ref{sub:e11}, Remark~\ref{rem:ci}).
\end{definition}

\begin{remark}[Why not the conjugation form]\label{rem:conjugation}
Comparing conjugated estimates $\mathcal{R}_j(g)=m(\hat s_j)\,g\,m(\hat s_j)^{-1}$ yields the same differential because $d\mathcal{R}_j|_I=\Ad_{m(s_j)}$. It is nevertheless biased: at perfect agreement, it evaluates to the group commutator $\Log\!\big(m_i\,g^{-1}hgh^{-1}m_i^{-1}\big)$, $h=m_i^{-1}m_j$, whose norm reaches $1.06$ on the campaign trajectory by $t=30$\,s. This value is an order of magnitude larger than the disagreement signal, so the update pushes agreeing estimates away from the truth. The deviation form \eqref{eq:edgeresid} has no such bias in either stalk metric. \end{remark}

\begin{algorithm}[t]
\caption{DIEKF-$\Sigma$, one cycle at agent $j$ (propagation step $\Delta t$; fusion epoch $\Delta_c$, a multiple of $\Delta t$; every quantity and every formula is listed in Appendix~\ref{app:real})}
\label{alg:diekf}
\begin{algorithmic}[1]
\State \textbf{state} own pose $\hat g^{(j)}\!\in\SE$, shape $\hat s_j=(\hat\sigma^{(j)},\hat\sigma^{(j)}_j)$, bias states, covariance $P_j\!\succ\!0$ (Table~\ref{tab:states})
\State \textbf{propagate} (every $\Delta t$) $\hat g^{(j)}\!\leftarrow\hat g^{(j)}\Exp(\Delta t\,\hat\xi_j)$ with $\hat\xi_j$ the bias-corrected odometric twist; $\hat\sigma^{(j)}_j\!\leftarrow\hat\sigma^{(j)}_j+\Delta t\,\big(\dot\varphi(\hat s_j)-\hat\omega_j\big)$ with $\dot\varphi$ from \eqref{eq:algobs}; $\hat\sigma^{(j)}$ slaved to the trivialization identity
\State \hspace{1.1em} $P_j\!\leftarrow\!F_jP_jF_j^{\!\top}\!+Q_j$,\quad $F_j=\exp(\Delta t\,A_j)$
\State \textbf{measure} $y_j=(y_\varphi,y_u)$ per Assumption~\ref{asm:sens}; the executed update uses $R_j=\mathrm{diag}(r_\varphi,r_u)$ (the same-instant correlation $\rho$ is not modeled, Section~\ref{sec:problem})
\State \textbf{correct} $K_j=P_jH_j^{\!\top}(H_jP_jH_j^{\!\top}\!+R_j)^{-1}$, $H_j=\partial h/\partial x|_{(\hat g^{(j)},\hat s_j)}$
\State \hspace{1.1em} $\chi_j=(\chi^{g}_j,\chi^{s}_j,\chi^{b}_j)\!\leftarrow\!K_j\big(y_j-h(\hat g^{(j)},\hat s_j)\big)$, split into the own-pose, shape, and bias blocks of Table~\ref{tab:states};\quad $P_j\!\leftarrow\!(I{-}K_jH_j)P_j(I{-}K_jH_j)^{\!\top}\!+K_jR_jK_j^{\!\top}$
\State \textbf{broadcast} (every $\Delta_c$) the packet $\big(\hat g_{L,j},\,\hat s_j,\,P^{L}_j,\,t_j\big)$: reconstructed load pose, shape pair, pose-block covariance, stamp
\State \textbf{fuse} (every $\Delta_c$) for each received packet of stamped age $\tau$: fast-forward $\hat g_{L,i}$ by the receiver's own slaved load twist over $\tau$, form $r_e$ by \eqref{eq:edgeresid}, and set
\Statex \hspace{1.1em} $\displaystyle \chi_j^{L}\;\leftarrow\;\Delta_c\,\kappa\!\sum_{e\ni j}w_e\,\Ad_{m(\hat s_j)}^{-1}\,r_e$
\State \textbf{retract} $\hat g^{(j)}\!\leftarrow\hat g^{(j)}\Exp\big(\chi^{g}_j+\chi_j^{L}\big)$ with the invariant reset Jacobian applied to $P_j$; $\hat s_j\!\leftarrow\hat s_j+\chi_j^{s}$ wrapped to $(-\pi,\pi]$; biases by $\chi^{b}_j$
\end{algorithmic}
\end{algorithm}

Every quantity in Algorithm~\ref{alg:diekf} is locally computable. The restriction maps and weights are constructed from relative geometry that each agent recovers through its own cable channel (Lemma~\ref{lem:edge}); therefore, no agent requires an absolute world frame. Line~8 uses the pullback-metric adjoint $\rho_{j\triangleleft e}^{*}=\Ad_{m(\hat s_j)}^{-1}$ of Remark~\ref{rem:onesymbol}. Its sign is positive because the retraction in line~9 subtracts the increment from the error; hence, the closed-loop fusion generator is $-\kappa\LF^{L}$ in the executed metric. Line~6 uses the Joseph form. The measurement and fusion increments are applied together at line~9 in the block decomposition declared at line~6: $\chi^{g}_j\in\se$ acts on the own pose, $\chi^{s}_j\in\R^{2}$ on the shape pair, $\chi^{b}_j$ on the biases, and fusion contributes only to the pose block, with $\chi^{L}_j=0$ on cycles that are not fusion epochs. Line~8 leaves $\chi^{L}_j$ in agent $j$'s stalk coordinates, and applying it to the agent pose is what implements consensus on the reconstructions: for every $\chi\in\se$,
\[
\hat g^{(j)}\Exp\big(\Ad_{m(\hat s_j)}^{-1}\chi\big)\,m(\hat s_j)^{-1}
=\hat g_{L,j}\,\Exp(\chi),
\]
since conjugation by $m(\hat s_j)$ cancels the adjoint. Fusion does not touch $\hat s_j$, so the retracted reconstruction is exactly $\hat g_{L,j}\Exp\big(\Delta_c\kappa\sum_{e\ni j}w_er_e\big)$. The pose-block covariance $P^{L}_j$ transmitted in line~7 is used by the covariance-intersection variants and the consistency diagnostics of Section~\ref{sub:e11}. The fixed-weight rule in line~8 does not use this covariance, so an implementation of that rule alone may omit it from the packet (Section~\ref{sub:e8}). The transport in line~8 fast-forwards the received reconstruction using the receiver's own twist. This is one of several possible transport conventions; Section~\ref{sec:floor} computes the ordering defect of a different convention. Appendix~\ref{app:real} tabulates the per-agent state, the process model and correction channel for each state, and every formula used by the algorithm.

\begin{lemma}[Fusion preserves first-order log-linearity]\label{lem:loglin}
For frozen restriction maps, the sheaf-diffusion term in Definition~\ref{def:filter} is linear to first order in the stacked log-errors, with coefficients of the form $\rho^{*}W\rho$. It therefore preserves, to first order, the defining invariant-error property that the dynamics close in the Lie algebra independently of the estimated trajectory. In the executed filter, however, the maps are evaluated at the current shape estimate, making the coefficients state-dependent. Exact group-affinity of the fused flow is therefore not established; Theorem~\ref{thm:contract} represents the resulting time-varying and higher-order effects through its moving-shape and linearization-residual terms.
\end{lemma}

\begin{lemma}[The gauge is invariant under the frozen generator]\label{lem:gaugeinv}
Under Assumptions~\ref{asm:kin}--\ref{asm:sens}, let $B(s)=A(s)-\symm M(s)-\kappa\bar\LF(s)$ be the frozen error generator of the closed loop, and $K(s)$ the gauge basis of Theorem~\ref{thm:gauge}. Then $\bar\LF K=0$ and $\symm M\,K=0$, and $A\im K\subseteq\im K$; hence $B(s)\im K(s)\subseteq\im K(s)$ and $\Pi_\perp B\,z_\parallel=0$.
\end{lemma}
\begin{proof}
$\bar\LF K=0$ is Theorem~\ref{thm:gauge}. The measurement channels are functions only of the shape pair and relative geometry (Assumption~\ref{asm:sens}, Lemma~\ref{lem:edge}), so they are invariant under the simultaneous left $\SE$-action in Assumption~\ref{asm:kin}(d). A gauge element applies exactly this action to every stalk; hence, $M K=0$. The propagation is left-invariant, so the same global action commutes with the propagation and maps $\im K$ into itself.
\end{proof}

\begin{theorem}[Contraction of the frozen fixed-gain surrogate]\label{thm:contract} Let $z=\operatorname{col}(\epsilon_1,\tilde s_1,\dots,\epsilon_N,\tilde s_N)\in\R^{5N}$ denote the stacked invariant load errors $\epsilon_j=\Log\big(\hat g_{L,j}^{-1}g_L\big)$ and shape errors $\tilde s_j=s_j-\hat s_j$. Let $A(s)$ be the frozen error generator and let $M(s)\succeq0$ be the measurement information operator supported on the directions observed by the bearing and bearing-rate channels. Here, $M$ is a fixed-gain frozen surrogate for the correction term, whereas the executed filter's gain $K_jH_j$ is covariance-driven. Passing from the discrete cycle of Algorithm~\ref{alg:diekf} to this frozen generator is therefore a modeling step, not a derived equivalence. Accordingly, this theorem establishes contraction only for the surrogate, not for Algorithm~\ref{alg:diekf}; Section~\ref{sub:e7} measures how closely the executed filter follows the surrogate. Let $K(s)\in\R^{5N\times3}$ carry the load gauge of Theorem~\ref{thm:gauge}, $K(s)c=\operatorname{col}\big(\Ad^{-1}_{m(s_1)}c,\,0_2,\dots,\Ad^{-1}_{m(s_N)}c,\,0_2\big)$, and set $\Pi_\parallel=K(K^{\!\top}K)^{-1}K^{\!\top}$, $\Pi_\perp=I-\Pi_\parallel$. Coercivity below is required not on all of $\im\Pi_\perp$ but on a subspace that must be declared: let $\mathcal S(s)\subseteq\im\Pi_\perp(s)$ be a subspace field with orthogonal projector $\Pi_{\mathcal S}(s)$, and write $z_{\mathcal S}=\Pi_{\mathcal S}z$ and $z_{\mathcal S^{\perp}}=(I-\Pi_{\mathcal S})z$. The block operator $\bar\LF$ is the Laplacian associated with the stalk metric used by the fusion rule; it acts as $\LF^{L}$ on the load blocks $(\epsilon_j)_j$ and as zero on the shape blocks $(\tilde s_j)_j$, which in the blocked ordering $(\epsilon;\tilde s)$ reads $\bar\LF=\blkdiag(\LF^{L},0_{2N})$. Under the executed pullback metric, $\lgap=\lambda_2(L_{\Gr,w})$ (Theorem~\ref{thm:dichotomy}); the Euclidean-stalk operator evaluated in Section~\ref{sub:e7} instead carries $\sr(s)$ (Corollary~\ref{cor:gapbound}). Assume that the shapes remain in a compact taut domain bounded away from the broadside circle and that, on this domain, $c_\Pi=\sup|\partial_s\Pi_{\mathcal S}|$ and $c_A=|\symm A|$ are finite. Define
\begin{equation}
\label{eq:alpha}
Q_{\mathcal S}(s)=\Pi_{\mathcal S}\big[\symm M(s)+\kappa\bar\LF(s)-\symm A(s)\big]\Pi_{\mathcal S} ,
\end{equation}
and assume \emph{(C1)} $B(s)\,\mathcal S(s)^{\perp}\subseteq\mathcal S(s)^{\perp}$, equivalently $\Pi_{\mathcal S}B(I-\Pi_{\mathcal S})=0$; and \emph{(C2)} $Q_{\mathcal S}(s)\big|_{\im\Pi_{\mathcal S}}\succeq\alpha(s)I$ with $\inf_t\alpha(s(t))>0$. For frozen shapes, the declared component then satisfies
\[
|z_{\mathcal S}(t)|\;\le\;\exp\Big(-\!\int_0^t\!\alpha(s(\varsigma))\,\dd\varsigma\Big)\,|z_{\mathcal S}(0)| ,
\]
which gives uniform exponential contraction on $\mathcal S$. Lemma~\ref{lem:gaugeinv} supplies (C1) for the largest admissible choice, $\mathcal S=\im\Pi_\perp$, whose complement is the gauge; for that choice the estimate reads as contraction of every mode except the global gauge. Whether (C2) also holds for that choice is a separate question, answered negatively for this system in Remark~\ref{rem:notadditive} and below.

Two mechanisms turn $\mathcal S^{\perp}$ into a forcing input rather than an invariant direction: shapes that move, which move $\mathcal S$ with them, and a declared $\mathcal S$ whose complement $B$ does not preserve. Both enter the same estimate,
\begin{equation}\label{eq:twocase}
\tfrac{\dd}{\dd t}\tfrac12|z_{\mathcal S}|^2\;\le\;
-\alpha|z_{\mathcal S}|^2+c_\Pi|\dot s|\,|z_{\mathcal S}|\,|z_{\mathcal S^{\perp}}|
+|z_{\mathcal S}|\,|r_{\mathrm{lin}}| ,
\end{equation}
with $r_{\mathrm{lin}}$ collecting higher-order residuals, moving-linearization residuals, and, when (C1) fails, the term $\Pi_{\mathcal S}B\,z_{\mathcal S^{\perp}}$. Writing $\overline{(\cdot)}$ for a finite uniform bound over $t$ and $\underline\alpha=\inf_t\alpha>0$ for the denominator,
\[
\limsup_{t\to\infty}|z_{\mathcal S}(t)|\;\le\;
\frac{c_\Pi\,\overline{|\dot s|}\;\overline{|z_{\mathcal S^{\perp}}|}
+\overline{|r_{\mathrm{lin}}|}}{\underline\alpha}.
\]
When a full-pose anchor is included and $\mathcal S=\im\Pi_\perp$, it removes $z_{\mathcal S^{\perp}}$ (Corollary~\ref{cor:pin}) and therefore eliminates the first forcing term. It does not remove the residual $r_{\mathrm{lin}}$, which bounds the remaining error.
\end{theorem}
\begin{proof}
Take $V=\tfrac12|z_{\mathcal S}|^2$ on $\im\Pi_{\mathcal S}$. Differentiating along the frozen-linearization flow, the measurement term contributes $-\langle z_{\mathcal S},\symm M\,z_{\mathcal S}\rangle$, the antisymmetric part of $A$ drops out and its symmetric part contributes at most $\langle z_{\mathcal S},\symm A\,z_{\mathcal S}\rangle$, and the fusion term contributes $-\kappa\langle z_{\mathcal S},\bar\LF z_{\mathcal S}\rangle$. Collecting these terms gives the quadratic form of $Q_{\mathcal S}(s)$ on $\im\Pi_{\mathcal S}$, which (C2) bounds below by $\alpha(s)$. By (C1), $\Pi_{\mathcal S}B\,z_{\mathcal S^{\perp}}=0$, so the complement does not force the declared component when the shapes are frozen; for $\mathcal S=\im\Pi_\perp$ this is exactly Lemma~\ref{lem:gaugeinv}. Coercivity of $Q_{\mathcal S}$ on $\im\Pi_{\mathcal S}$ then closes the argument, and Gr\"onwall's inequality gives the exponential estimate. For moving shapes, $\Pi_{\mathcal S}\dot\Pi_{\mathcal S}\Pi_{\mathcal S}=0$; consequently, differentiating $\tfrac12|\Pi_{\mathcal S}z|^2$ produces the cross term $z_{\mathcal S}^{\!\top}\dot\Pi_{\mathcal S}z_{\mathcal S^{\perp}}$, linear in $|z_{\mathcal S}|$ with coefficient $c_\Pi|\dot s||z_{\mathcal S^{\perp}}|$. When (C1) fails, $\Pi_{\mathcal S}B\,z_{\mathcal S^{\perp}}$ is bounded into $r_{\mathrm{lin}}$ in the same way. Adding the linearization residual gives \eqref{eq:twocase}; the asymptotic bound then follows from the standard input-to-state estimate for this differential inequality.
\end{proof}

\emph{Which subspace, and why one must be declared.} The theorem is a conditional, and the choice $\mathcal S=\im\Pi_\perp$ makes it vacuous for this system rather than merely conservative. Fusion never compares shapes, so (C2) fails pointwise on the entire shape block (Remark~\ref{rem:notadditive}); and no cable channel observes an agent's own heading, so it fails again along the own-heading directions, where Section~\ref{sub:e7} measures $\gamma_{\mathrm{full}}=0$. The subspace on which this paper asserts (C2) is accordingly the load block transverse to the gauge with the own-heading directions removed,
\begin{equation}\label{eq:declaredS}
\mathcal S_{L}(s)=\big\{z\in\im\Pi_\perp(s)\;:\;\tilde s=0\big\}\cap\mathcal H(s)^{\perp},
\end{equation}
where $\mathcal H(s)$ is the span of the own-heading directions, the images in $z$-coordinates of a perturbation of each agent's own heading with its body-frame angle held fixed and its load-frame angle slaved. Section~\ref{sub:e7} validates the implication on $\mathcal S_L$ and on that subspace only. Two caveats travel with the declaration. The shape block is covered by no pointwise choice of $\mathcal S$; Proposition~\ref{prop:windowobs} supplies the windowed replacement for it. And $\mathcal S_L^{\perp}$ is not $B$-invariant, because an uncorrected own-heading error biases the slaved conjugation, so (C1) fails for $\mathcal S_L$ and those components act as the persistent input in \eqref{eq:twocase} whose consistency cost Section~\ref{sub:e11} measures. Converting the windowed shape statement and the covariance-driven gain into a contraction theorem for Algorithm~\ref{alg:diekf} remains future work.

\begin{proposition}[A complementarity bound on $\alpha$]\label{prop:gamma}
Fix a declared $\mathcal S\subseteq\im\Pi_\perp$ as in Theorem~\ref{thm:contract}. Suppose $\symm M\succeq\mu P_{\mathcal O}$ with $P_{\mathcal O}$ the orthogonal projector onto the sensing-observable directions, $\bar\LF\succeq\lgap P_{\mathcal C}$ with $P_{\mathcal C}$ the projector onto the complement of $\ker\bar\LF$, and that the two together cover the declared subspace, $P_{\mathcal O}+P_{\mathcal C}\succeq\gamma\,\Pi_{\mathcal S}$ for some $\gamma>0$ (a coercivity constant). Then $\symm M+\kappa\bar\LF\succeq\gamma\min\{\mu,\kappa\lgap\}\Pi_{\mathcal S}$, so
\[
\alpha\;\ge\;\gamma\,\min\{\mu,\;\kappa\lgap\}\;-\;c_A ,
\qquad c_A=|\symm A| .
\]
\end{proposition}
\begin{proof}
$\symm M+\kappa\bar\LF\succeq\mu P_{\mathcal O}+\kappa\lgap P_{\mathcal C} \succeq\min\{\mu,\kappa\lgap\}(P_{\mathcal O}+P_{\mathcal C}) \succeq\gamma\min\{\mu,\kappa\lgap\}\Pi_{\mathcal S}$, and subtracting $\symm A$ reduces the lower bound by at most $c_A$.
\end{proof}

\begin{remark}[Why the rate is not a sum, and where the hypothesis fails]\label{rem:notadditive}
It is tempting to read \eqref{eq:alpha} as $\mu+\kappa\lgap-c_A$. That additive form requires both $M$ and $\kappa\bar\LF$ to be coercive, with the stated constants, on the declared subspace. In general, neither condition holds: measurement is coercive only in the directions observed by its channels, whereas fusion is coercive on the complement of $\ker\bar\LF$, and the two subspaces may overlap only partially. Proposition~\ref{prop:gamma} gives the valid and more informative bound. The constant $\gamma$ quantifies how completely local sensing and network fusion jointly span the declared subspace; $\gamma>0$ means that no direction of $\mathcal S$ is invisible to both mechanisms. The achievable rate is therefore determined by the weaker mechanism, not by their sum. Establishing $\gamma>0$ is a verifiable condition on $P_{\mathcal O}$ and $P_{\mathcal C}$ and is a hypothesis that any deployment must check. This condition is especially demanding on the shape block. Fusion never compares shapes ($\bar\LF$ has a zero shape block), so $P_{\mathcal O}$ alone must cover all $2N$ shape directions, with rank two per agent. The bearing channel supplies one direction ($e_1$, the $\sigma_i$ axis); the bearing-rate channel must supply the second and is informative only away from broadside. On the shape block, the bearing channel alone gives $\rank P_{\mathcal O}\le N<2N$, and therefore $\gamma=0$ pointwise. The executed filter has a second, independent failure of the hypothesis: no cable channel observes an agent's own heading, and Section~\ref{sub:e7} measures $\gamma_{\mathrm{full}}=0$ in that direction. These two failures are why Theorem~\ref{thm:contract} is stated on a declared $\mathcal S$: with $\mathcal S=\im\Pi_\perp$ its hypothesis (C2) is unsatisfiable for this system, so the conditional would be vacuous rather than conservative. Proposition~\ref{prop:windowobs} establishes the per-agent basis for the appropriate windowed relaxation on the shape block. Extending that result through the covariance-driven gain to obtain a windowed contraction theorem for the executed filter remains future work.
\end{remark}

\begin{proposition}[Windowed observability of the shape pair with the load yaw rate]\label{prop:windowobs}
Under Assumptions~\ref{asm:kin}--\ref{asm:sens}, the shape pair of one agent obeys $\dot\sigma_i=\dot\varphi(\sigma,\sigma_i)-\omega_i$ and $\dot\sigma=\dot\varphi(\sigma,\sigma_i)-\eta$, with $\dot\varphi=(v_i/l)(\cos\sigma_i\tan\sigma-\sin\sigma_i)$ from \eqref{eq:algobs}. Here, $\omega_i$ is the agent's measured yaw-rate input, whereas $\eta$ is the unmeasured load yaw rate. Model $\eta$ as an additional state with $\dot\eta=0$. The resulting linearized three-state system $(\delta\sigma_i,\delta\sigma,\delta\eta)$ with bearing output $y=\delta\sigma_i$ has observability matrix of determinant
\[
-\Big(\frac{\partial\dot\varphi}{\partial\sigma}\Big)^{2},
\qquad
\frac{\partial\dot\varphi}{\partial\sigma}
=\frac{v_i}{l}\,\cos\sigma_i\sec^{2}\!\sigma ,
\]
so it is observable on any window over which $v_i\neq0$ and the shape remains in the taut cone away from broadside. A uniform bound $|\partial\dot\varphi/\partial\sigma|\ge c>0$ on a window of fixed positive length then gives a uniformly positive observability Gramian. This coefficient is the same sensitivity used to define $\iota$ in \eqref{eq:iota}. At any single time, the channel has rank one (the $\gamma=0$ count above); shape-block coercivity is therefore intrinsically windowed rather than pointwise. The executed filter does not carry $\eta$ as a state. Instead, it slaves $\sigma$ to the trivialization identity (Algorithm~\ref{alg:diekf}, line~2), a realization that item (S2) already identifies as strictly less informative than the integrated pair.
\end{proposition}
\begin{proof}
With $x=(\sigma_i,\sigma,\eta)$ and $f=(\dot\varphi-\omega_i,\dot\varphi-\eta,0)$, the Jacobian $A=\partial f/\partial x$ has the rows $(\partial_{\sigma_i}\dot\varphi,\partial_\sigma\dot\varphi,0)$, $(\partial_{\sigma_i}\dot\varphi,\partial_\sigma\dot\varphi,-1)$ and $0$, and $C=(1,0,0)$. For the frozen linearization, the rows of the algebraic observability matrix are $C$, $CA$ and $CA^2$. Direct computation gives $\det\operatorname{col}(C,CA,CA^2)=-(\partial_\sigma\dot\varphi)^2$, which is nonzero exactly when $\cos\sigma_i\neq0$, $v_i\neq0$ and $|\sigma|<\pi/2$. For the time-varying linearization, derivative terms enter the third observability row but do not alter this determinant. Differentiating \eqref{eq:algobs} with respect to $\sigma$ gives the displayed coefficient. On a compact window of fixed positive length, its stated uniform lower bound, together with bounded coefficients, yields uniform observability through the standard linear-time-varying Gramian estimate.
\end{proof}

\begin{proposition}[Discrete contraction of the fixed-gain cycle at frozen shapes]\label{thm:discrete}
Consider the cycle of Algorithm~\ref{alg:diekf} at frozen true shapes $s$ and constant load twist $\xi=(v,0,\eta)$. The fusion rule uses the executed pullback metric, the capped weights $w_e(\hat s_k)>0$ of \eqref{eq:cap}, and fusion epoch $\Delta_c$. Express the load blocks in load-frame coordinates $\epsilon\in\R^{3N}$; the shape estimates enter through hypothesis (iv). Assume the following four conditions: \emph{(i)} the step-size rule $\kappa\Delta_c\,\lambda_{\max}(L_{\Gr,w(\hat s_k)})\le1$; \emph{(ii)} exact twist in the propagation, so that the per-epoch transport of the load-frame error is $T_k=I_N\otimes A$ with $A=\Ad_{\Exp(-\Delta_c\xi)}$; \emph{(iii)} a fixed-gain measurement correction $U_k=I-\Delta_c\bar M$ with $\bar M\succeq0$ self-adjoint in the metric of the case at hand---$I_N\otimes G_\icr$ in case (a) and $I_N\otimes G_0$ in case (b)---together with $\bar M K=0$ and $\Delta_c|\bar M|\le1$; \emph{(iv)} restriction maps and weights evaluated at the shape estimates $\hat s_k$, with $|\hat s_k-s|\le\bar s$ on a compact taut domain where the reconstruction and weight maps have Lipschitz constant $c_\rho$. Let $\Pi_\perp=(I_N-\tfrac1N\mathbf 1\mathbf 1^{\!\top})\otimes I_3$ project onto the complement of the gauge $\mathbf 1\otimes\R^3$, and let $\nu_k$ be the epoch's measurement and process noise.

\emph{(a) Turning motion, $\eta\neq0$.} Let $p_\icr=(0,v/\eta)$ be the instantaneous center of rotation in the load frame and $G_\icr=\Ad_{(I,p_\icr)}^{\!\top}G_0\Ad_{(I,p_\icr)}$. In the norm $|\cdot|_\icr$ induced by $I_N\otimes G_\icr$, the map $A$ is an isometry and \begin{align}\label{eq:discrete} \big|\Pi_\perp\epsilon_{k+1}\big|_\icr \;\le\;\big(1-&\kappa\Delta_c\,\lambda_2(L_{\Gr,w(\hat s_k)})\big) \big|\Pi_\perp\epsilon_k\big|_\icr\\ &\;+\;c_\rho\,|\tilde s_k|\big(1+|\epsilon_k|_\icr\big) \;+\;|\nu_k|_\icr ,\nonumber \end{align} which gives exact per-epoch contraction at rate $\kappa\lambda_2(L_{\Gr,w})$ when the shape estimates are exact and the noise vanishes, and it gives an ISS estimate otherwise. The two norms satisfy $\theta_-(\bar p)\,|\cdot|_{G_0}^2\le|\cdot|_\icr^2\le\theta_-(\bar p)^{-1}|\cdot|_{G_0}^2$, $\bar p=|p_\icr|/l_0=|v|/(|\eta|l_0)$, so in the Euclidean norm the same estimate holds with a single leading factor $\theta_-(\bar p)^{-1}$ rather than a factor that compounds over epochs.

\emph{(b) Straight motion, $\eta=0$.} The map $A=\Ad_{(I,(-\Delta_cv,0))}$ is unipotent. No metric of the form $I_N\otimes G$ makes it an isometry, and its $G_0$-operator norm is $\theta_-(\Delta_c|v|/l_0)^{-1/2}$. In this case, \eqref{eq:discrete} holds in the $G_0$ norm with the contraction factor replaced by $\theta_-(\Delta_c|v|/l_0)^{-1/2}\big(1-\kappa\Delta_c\lambda_2\big) =1-\Delta_c\big(\kappa\lambda_2-|v|/(2l_0)\big)+O(\Delta_c^{2})$: the transport expands the transverse error by $|v|/(2l_0)$ per unit time, and contraction requires $\kappa\lambda_2(L_{\Gr,w})>|v|/(2l_0)$ at leading order.

The proposition does not cover the covariance-driven gain or Riccati dynamics of the executed filter; it governs only the fixed-gain realization of the cycle. The proof is given in Appendix~\ref{app:proofs}.
\end{proposition}

At the campaign twist $\xi=(0.8,0,0.12)$ of Section~\ref{sec:numerics}, $\bar p=6.67$, and the Euclidean-norm factor in case (a) is the one-time constant $\theta_-(6.67)^{-1}\approx46$. At the same speed during a straight tow, case (b) incurs a rate cost of $|v|/(2l_0)=0.4$\,s$^{-1}$, compared with $\kappa\lambda_2(L_{C_5})\approx1.38$ at $\kappa=1$.

\begin{remark}[Correlations and double-counting]\label{rem:ci}
Consensus-type fusion double-counts information along cycles, which covariance intersection~\cite{julier1997nondivergent,noack2017ici} and its distributed invariant-filter extensions~\cite{li2024dincikf} are designed to manage. Theorem~\ref{thm:contract} gives a rate statement for the fixed weights of Definition~\ref{def:sheaf}. In general, a CI-consistent rule is not a scalar reweighting of the same linear diffusion: its weights depend on the transmitted covariances and therefore on the estimator state. Consequently, the argument above does not transfer \eqref{eq:alpha} to such a rule, and no such transfer is claimed. The kernel does carry over: every $W_e\succ0$ leaves $\ker\LF^{L}$ unchanged (Theorem~\ref{thm:gauge}), so the gauge structure is independent of the weights. Determining the optimal achievable dissipation under a no-double-counting constraint remains future work, and the numerical results indicate that it is worthwhile. In Section~\ref{sub:e11}, a covariance-intersection variant achieves a $6\times$ reduction in anchored terminal error relative to the fixed-weight rule, with no over-bound seeds.
\end{remark}

\section{Latency: What a Stale Message Must Pass Through}
\label{sec:floor}

This section establishes protocol correctness for one way of handling stale messages. Its design rule is concise: \emph{apply the restriction maps before composing lagged transports}. A receiver can follow this rule only if it has access to the sender's restriction map. The sender can provide the required information either by transmitting its two-scalar shape pair or by first applying its own map to the load estimate, as Algorithm~\ref{alg:diekf} does before broadcasting. Composing lag operators directly in the agents' local coordinates, without these maps, produces an order-dependent discrepancy. The results below give its leading-order form for a general closed walk and its exact amplitude for a two-agent round trip. In that case, the discrepancy is bounded and periodic; for any closed walk, its rank is at most one. Under the frozen-shape assumptions used below, interleaving the maps removes it identically. This discrepancy is not a fundamental limit of latency. It is the cost of a particular composition convention and can be avoided by protocol design. The executed transport in Algorithm~\ref{alg:diekf}, which fast-forwards each received reconstruction using the receiver's own twist, is a third convention whose defect is not computed here. At each instant, the sheaf is flat because all restriction maps compose to the identity around every cycle (Proposition~\ref{prop:limits}(iii)). Thus, cycle-consistent decentralized load comparisons exist, although flatness alone does not remove the global gauge or other estimation errors.

\subsection{The lag operators in local coordinates}

With lag $\tau$ on edge $e$, agent $j$ receives the neighbor state $x_{j'}(t-\tau)$ and must carry it forward to the present before comparing it with its own belief. In the load frame, every agent's invariant error transports under the common load twist with frozen generator $\ad_\xi$. In the stalk coordinates of agent $j$, $x_j=\Ad_{m(s_j)}^{-1}\epsilon_j$ (Section~\ref{sec:filter}), the corresponding generator is
\begin{equation}
\begin{gathered}
C_j(s_j;\xi)\;=\;\Ad_{m(s_j)}^{-1}\,\ad_\xi\,\Ad_{m(s_j)}\;=\;\ad_{\zeta_j},\\[2pt]
\zeta_j=\Ad_{m(s_j)}^{-1}\xi ,\qquad
\ad_{(v_x,v_y,\omega)}=\begin{pmatrix}0&-\omega&v_y\\ \omega&0&-v_x\\ 0&0&0\end{pmatrix},
\end{gathered}
\label{eq:Cj}
\end{equation}
with $\xi=(v,0,\eta)\in\se$ the common load twist, $m(s_j)$ the constraint trivialization of Lemma~\ref{lem:m}, and $\zeta_j$ the load twist expressed in agent $j$'s body frame. A stale error represented in agent $j$'s coordinates is propagated by $\exp(\tau C_j)$. Agents with different shapes generally have different generators $C_i\neq C_j$. The effect studied below is caused specifically by the failure of these generators to commute, rather than by their difference alone. Composing the operators around a closed walk retains the first-order sum $\tau\sum_kC_{j_k}$, a term common to both traversal directions. The order-dependent discrepancy appears at the next order. For a two-agent round trip, it is the group commutator $\Hol_c(\tau)=\exp(\tau C_i)\exp(\tau C_j)\exp(-\tau C_i)\exp(-\tau C_j)$. Appendix~\ref{app:latency} shows that writing $\Ad_{m(s_j)}$ in place of $\Ad_{m(s_j)}^{-1}$ in \eqref{eq:Cj} gives the generator of the relabeled shape $\bar s_j=(\sigma^{(j)}_j+\pi,\sigma^{(j)}+\pi)$, so every statement below holds in either convention with $\zeta_j$ read accordingly.

\subsection{The ordering defect and its exact size}

\begin{theorem}[Ordering defect of non-interleaved lag transport]\label{thm:floor} Under Assumption~\ref{asm:kin}, let $c=(j_1\cdots j_n)$ be a closed walk in $\Gr$, with $n=2$ representing an edge round trip. Assume a common load twist $\xi=(v,0,\eta)$, equal lags $\tau$ on every edge of $c$, and shapes that remain frozen over the lag; the Baker--Campbell--Hausdorff bookkeeping below is indifferent to the value of $\eta$, and $\eta\neq0$ is required only by Corollary~\ref{thm:exactamp}, which divides by it. The problem formulation permits edge-dependent $\tau_e$, but only the equal-lag idealization is analyzed here. Let $\Hol_c(\tau)$ denote the discrepancy between the two traversal orders of the lag operators $\exp(\tau C_{j_k})$. Each operator is written in its own agent's stalk coordinates \eqref{eq:Cj}, and the operators are composed without the restriction maps; Remark~\ref{rem:interleave} fixes this convention. Then
\begin{equation}
\Log\Hol_c(\tau)\;=\;\tau^2\!\sum_{k<k'}\big[\,C_{j_k},\,C_{j_{k'}}\big]\;+\;O(\tau^3),
\label{eq:floorlaw}
\end{equation}
where the constant in $O(\tau^3)$ depends on the walk length $n$ and
$\max_k|C_{j_k}|$ through the Baker--Campbell--Hausdorff remainder
(Lemma~\ref{lem:alpha}, Appendix~\ref{app:latency}).
\end{theorem}

\begin{proposition}[The defect is a pure translation]\label{thm:puretrans}
Under the hypotheses of Theorem~\ref{thm:floor}, $\exp(\tau C_j)=\Ad_{g_j}$ with $g_j=m(s_j)^{-1}\Exp(\tau\xi)\,m(s_j)$, whose rotation angle is $\tau\eta$, independently of the shape. Because the rotation projection is a homomorphism into the abelian $SO(2)$, the two traversal orders have the same rotation. Their underlying group discrepancy $\Hol_c(\tau)$ is therefore a pure translation, exactly and for every $\tau$. Consequently, $\Ad(\Hol_c)$ is unipotent and satisfies $\rank\big(I-\Ad(\Hol_c)\big)\le1$, with equality exactly when the translational defect is nonzero. Thus, for every closed walk and every staleness, at least two of the three load-error directions carry no ordering defect.
\end{proposition}

\begin{corollary}[Exact amplitude, all orders]\label{thm:exactamp}
For $n=2$ with $\eta\ne0$, write $d=(\zeta_i-\zeta_j)_{\mathrm{trans}}$ with $\zeta_j=\Ad_{m(s_j)}^{-1}\xi$. Then
\begin{equation}\label{eq:exactamp}
\big|\Log\Hol_c(\tau)\big|_F
\;=\;\frac{4}{|\eta|}\,\sin^{2}\!\Big(\frac{\tau\eta}{2}\Big)\,|d|
\end{equation}
exactly, for every $\tau$.
\end{corollary}

The small-lag expansion of \eqref{eq:exactamp} is $\tau^2|\eta|\,|d|+O(\tau^4)$, which recovers \eqref{eq:floorlaw}. The shape enters only through the scalar $|d|$, so the log--log slope with respect to $\tau$ is formation-independent wherever the amplitude is nonzero. Equation \eqref{eq:exactamp} is $2\pi/|\eta|$-periodic and has maximum $4|d|/|\eta|$. Thus, the $\tau^2$ law is the small-lag limit of an exact law that remains bounded and periodic in the staleness. The proofs use the homomorphism property of $\Ad$ and the closed-form group exponential; the general-cycle coefficients are collected in Appendix~\ref{app:latency}.

\begin{remark}[The bracket in closed form]\label{rem:reduction}
Since $\Ad_g\ad_X\Ad_g^{-1}=\ad_{\Ad_gX}$ and $\ad$ is injective on $\se$, $C_j=\ad_{\zeta_j}$ and
\begin{equation}\label{eq:bracketclosed}
[C_i,C_j]=\ad_{w},\qquad w=\eta\,J(\zeta_i-\zeta_j)_{\mathrm{trans}} ,
\end{equation}
with $Jt=(t_y,-t_x)$. Thus, the amplitude is the turn rate multiplied by the disagreement between the agents' body-frame representations of the load twist. Three classes switch off the defect. For $\eta\neq0$, the bracket vanishes if and only if $\zeta_i=\zeta_j$. Identical shape pairs along the walk therefore make all lag operators commute and give $\Hol_c\equiv I$ at every order (Corollary~\ref{cor:sym}). More generally, a level set of $s\mapsto\zeta(s)$---generically an elbow-flip pair of shapes---is protected at all orders (Corollary~\ref{cor:levelset}, Appendix~\ref{app:latency}). The factor $\eta$ identifies the third class: under straight motion, $\eta=0$, the bracket vanishes at every shape even when $\zeta_i\neq\zeta_j$, and the defect is therefore identically zero across the formation. Turning, rather than translation alone, generates the defect.
\end{remark}

\subsection{The protocol condition}

\begin{remark}[Interleave the restriction maps, and what the defect is not]%
\label{rem:interleave}
Theorem~\ref{thm:floor} composes the lag operators alone, each written in its own agent's stalk coordinates, without the maps that identify the coordinate systems. Under the same frozen-shape hypothesis, if the instantaneous restriction maps are instead interleaved between successive lag operators, the error is transformed into the next agent's coordinates before that agent's lag is applied. The resulting word telescopes to a common-frame transport, and the two traversals agree exactly at every order and for every $\tau$. This agreement was verified to $7.7\times10^{-16}$ for $n=2,3$ and for $\tau$ up to $5$~s. Thus, \eqref{eq:floorlaw} measures the failure of locally represented lag operators to commute; it is not a curvature of the interleaved lagged sheaf, which is flat. The design consequence is exact, not merely asymptotic: a protocol that passes every message through the sender's restriction map before composing lags has no defect of the form \eqref{eq:floorlaw}. Forming the sender's map from raw local coordinates requires its shape pair. A sender that transmits its reconstructed load pose, as Algorithm~\ref{alg:diekf} does, has already applied the map. Transmitting the shape pair is therefore sufficient for interleaving but not necessary; the receiver needs the two scalars for the weight $w_e$ in Definition~\ref{def:sheaf}, rather than for the transport itself.

Two observations delimit what \eqref{eq:floorlaw} establishes. First, the generators $C_j$ represent one operator in $N$ different coordinate systems. The per-node transformations $h_j=\Ad_{m(s_j)}$ return them to a common representation and simultaneously trivialize their brackets, which is the algebraic counterpart of interleaving the restriction maps. Second, no Cheeger-type frustration bound is established here. By Proposition~\ref{thm:puretrans}, each individual defect has rank at most one and therefore cannot be coercive on a three-dimensional load block. Thus, \eqref{eq:floorlaw} establishes an ordering discrepancy, not by itself a steady-state disagreement floor. Whether aggregated ordering effects arise in the executed transport convention of Algorithm~\ref{alg:diekf} is a separate question that is not settled here.
\end{remark}

\section{Numerical Verification}
\label{sec:numerics}

The structural results are verified on the reduced plant. Because its simulation cells integrate the theory's shape ODEs, they test the model's derived consequences --- kernel dimensions, exponents, closed forms, and symmetry switch-offs --- rather than the model itself. Two studies extend this verification: Section~\ref{sub:e11} adds matched noise, while Section~\ref{sub:e16} runs the unchanged estimator against an analytic non-reduced simulation that does \emph{not} integrate the shape ODEs. The physics-based multibody validation on Drake is reported in the companion deployment study~\cite{hajieghrary_tase} and is not reused here. Except for the explicitly stated robustness arms, all runs use protocol class $\mathcal{P}$ (uniform lags, zero jitter and loss, and realized age equal to $\tau$ per fusion event). The estimator, metric functional, window rules, and fit code remain fixed throughout, and every reported number can be replayed deterministically from its seeded driver. Every median below is reported without an interquartile range or confidence interval; dispersion across seeds is retained in the campaign records but is not tabulated in this manuscript.

\subsection{Setup}
\begin{figure}[!tb]
  \centering
\resizebox{\linewidth}{!}{%
\begin{tikzpicture}[>=Stealth, font=\scriptsize,
  sens/.style={draw=blue!45!black,fill=blue!8,rounded corners=1.5pt,
               align=center,inner sep=2.4pt,minimum width=21.5mm},
  est/.style={draw=teal!40!black,fill=teal!12,rounded corners=1.5pt,
              align=center,inner sep=2.4pt,minimum width=27mm},
  net/.style={draw=black!45,fill=orange!16,rounded corners=1.5pt,
              align=center,inner sep=2.4pt,minimum width=25mm},
  outp/.style={draw=black!55,fill=black!5,rounded corners=1.5pt,
               align=center,inner sep=2.4pt,minimum width=25mm},
  bkn/.style={draw=red!55!black,fill=red!6,rounded corners=1.5pt,
              align=center,inner sep=2.4pt,minimum width=21.5mm},
  truth/.style={draw=black!45,fill=black!4,rounded corners=1.5pt,
                align=center,inner sep=2.4pt},
  meas/.style={->,blue!55!black,line width=0.65pt},
  anch/.style={->,red!60!black,line width=0.65pt},
  comm/.style={->,violet!60,dashed,line width=0.7pt},
  flow/.style={->,black!70,line width=0.55pt},
  world/.style={black!45,line width=0.45pt}]

  \node[truth,rotate=90,minimum width=16mm] (tru) at (-0.98,0.05)
    {plant: $g_L,\,s$};
  \node[sens] (odo) at (0.72, 1.45) {odometry\\[-1pt] $50$\,Hz};
  \node[sens] (dir) at (0.72, 0.05) {bearing $20$\,Hz\\[-1pt] and its filtered rate};
  \node[bkn]  (bcn) at (0.72,-2.75) {beacon, one agent\\[-1pt] Cor.~\ref{cor:pin}};
  \draw[world] (tru.south|-odo.west) -- (odo.west);
  \draw[world] (tru.south|-dir.west) -- (dir.west);
  \draw[world] (tru.west) |- (bcn.west);
  \node[est] (prop) at (3.55, 1.45) {IEKF propagate\\[-1pt] slaved twist $\xi(\hat s_j)$};
  \node[est] (upd)  at (3.55, 0.05) {update, gain $\Xi$ of \eqref{eq:fisher}};
  \node[est] (rec)  at (3.55,-1.35) {$\hat g_{L,j}=\hat g_j\,m(\hat s_j)^{-1}$};
  \node[est] (fus)  at (3.55,-2.75) {fuse $\tau$-stale $\hat g_{L,j'}$\\[-1pt] capped weights \eqref{eq:cap}};
  \draw[meas] (odo) -- (prop);
  \draw[meas] (dir) -- (upd);
  \draw[anch] (bcn) -- (fus);
  \draw[flow] (prop) -- (upd);
  \draw[flow] (upd)  -- (rec);
  \draw[flow] (rec)  -- (fus);
  \node[net]  (pkt) at (6.42,-1.35) {neighbor packets\\[-1pt] age $\tau$: $(\hat g^{(j')}\!,\hat s_{j'}\!,P_{j'})$};
  \node[outp] (o)   at (6.42,-2.75) {broadcast $\hat g_{L,j}$};
  \draw[comm] (pkt.west) -- ++(-0.20,0) |- (fus.east);
  \draw[comm] (fus) -- (o);
  \begin{scope}[on background layer]
    \node[draw=black!50,dashed,rounded corners=3.5pt,inner sep=4.5pt,
          fill=black!3,fit=(prop)(upd)(rec)(fus),
          label={[black!60,font=\scriptsize,yshift=1pt]below:%
            truth enters only through the sensor models}] (bnd) {};
  \end{scope}
  \node[teal!40!black,anchor=south east,inner sep=1pt]
    at ($(bnd.north east)+(-0.06,0.03)$) {agent $j$};
\end{tikzpicture}}
  \caption{The executed estimator pipeline and its information boundary. The
  load pose is reconstructed from own data alone (Lemma~\ref{lem:edge}),
  $\tau$-stale neighbor reconstructions are fused at the capped weights
  \eqref{eq:cap}, and one absolute beacon at a single agent implements
  Corollary~\ref{cor:pin}. Truth crosses the dashed boundary only through the
  sensor models.}
  \label{fig:pipeline}
\end{figure}
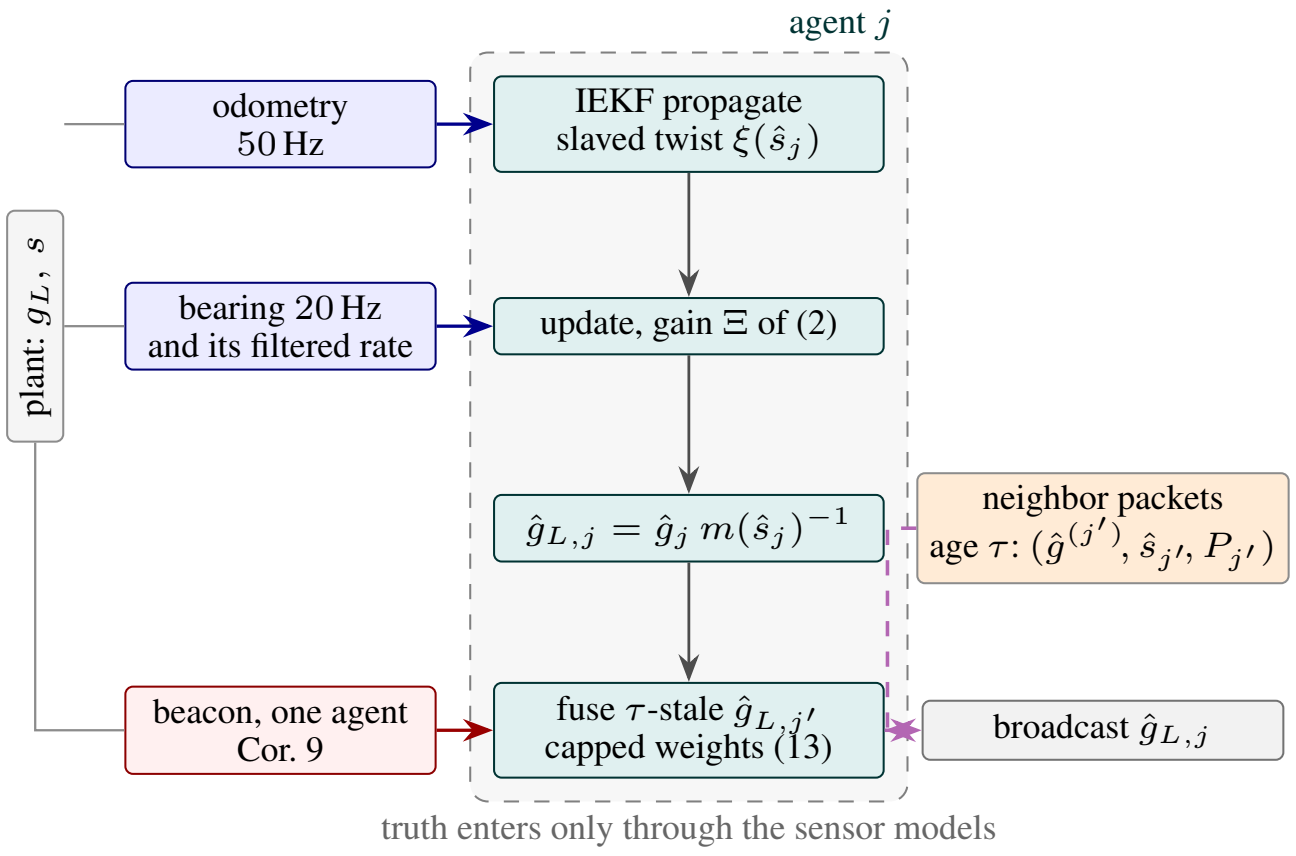

In the default reduced-plant setup, each of the $N$ agents tows a common load on a taut unit cable, carries the shape pair $s_j=(\sigma_j,\sigma_{i,j})$, and communicates over a graph whose algebraic connectivity $\lambda_2(L_\Gr)$ is a controlled variable ($C_5$ default). Fig.~\ref{fig:pipeline} shows the per-agent pipeline and its machine-checked information boundary: each agent accesses only its two onboard sensors and its neighbors' stale estimates; when anchored, one agent also receives one absolute beacon. The executed fusion is the fixed-weight pullback rule of Definition~\ref{def:filter}. The contraction study in Section~\ref{sub:e7} instead executes the Euclidean-stalk operator, whose gap carries $\sr(s)$ (Corollary~\ref{cor:gapbound}), and the ablation in Section~\ref{sub:e9} compares both operators.

Unless stated otherwise, the sampling interval is $\Delta t=0.01$\,s, the fusion epoch is $\Delta_c=0.05$\,s, and the horizon is $30$\,s. The gain parameter takes $\kappa\in\{0.5,1,2\}$ subject to $\kappa\Delta_c\lambda_{\max}(\LF)<2$, and $\sigma_\varphi=1^\circ$ is constant. Anchored arms use a full-pose beacon at agent~$0$ at $5$\,Hz with $R=\operatorname{diag}(0.05^2,0.05^2,(\pi/360)^2)$. We take $l=l_0=1$\,m and the frozen load twist $\xi=(0.8,0,0.12)$. Fits use the decay band after a $1$\,s transient cut. Fusion weights follow the capped series-information law \eqref{eq:cap}, whose $\sec^4$ pole is guarded at $10^{-12}$; weights are uniform in the contraction study's primary arms. The replay configuration specifies the cap $\iota_{\max}$ and the per-state process-noise intensities; they are not restated here. The noisy studies inject load-frame twist noise at the sensor intensities $(1.4\times10^{-5},\,2\times10^{-6},\,2.4\times10^{-7})$ and use the filter's declared noise ceilings. Each cell uses $50$ seeds ($25$ for robustness and $15$ on the independent plant).

\subsection{Gauge structure and pinning (Thm.~\ref{thm:gauge}, Cor.~\ref{cor:pin})}
\begin{figure}[!tb]
  \centering
  \includegraphics[width=\linewidth]{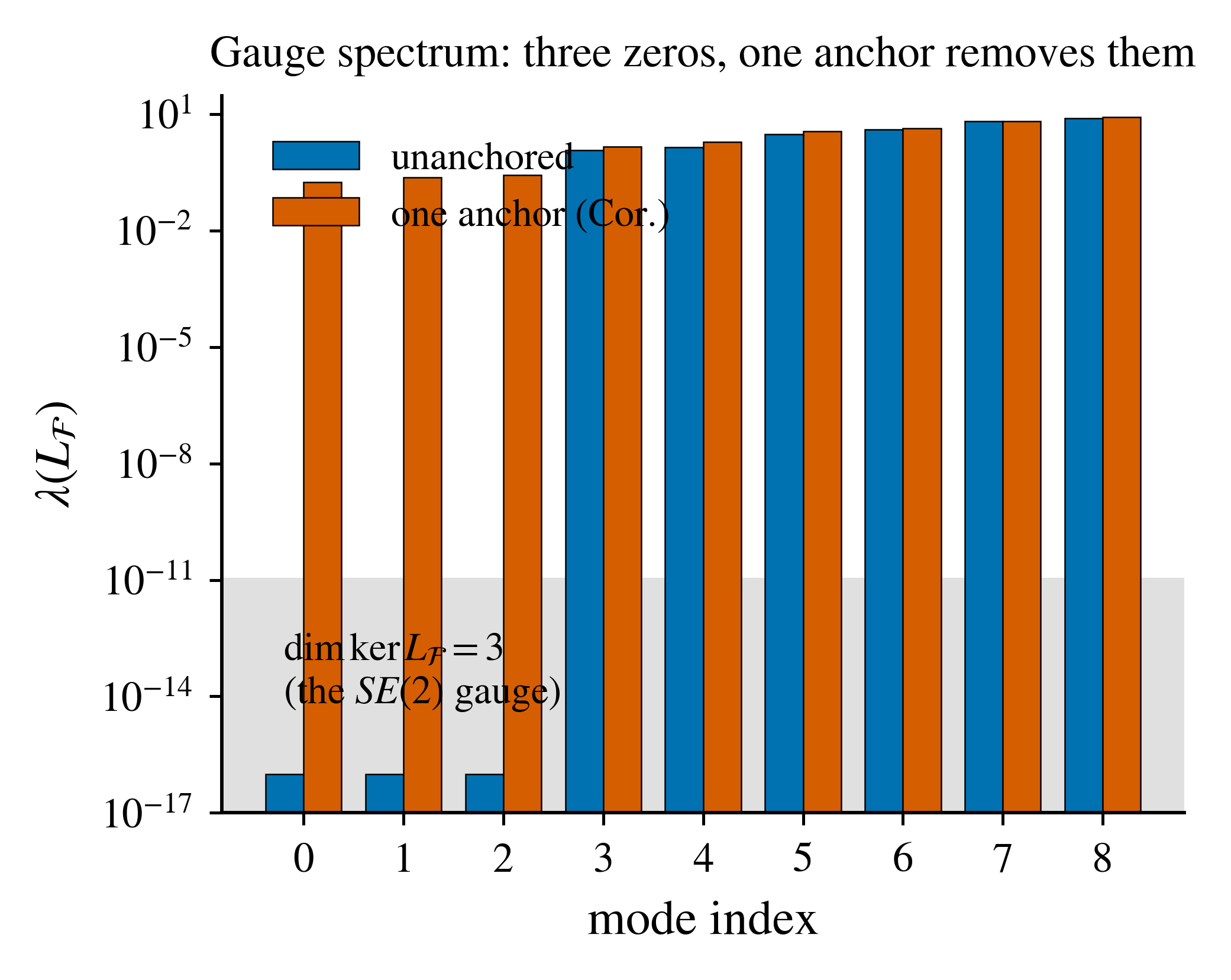}
  \caption{Gauge spectrum: $\dim\ker \LF^{L} = 3$ unanchored, collapsing to   zero with one anchor whose $\lambda_{\min}$ becomes the rate. The harmonic-section identity --- kernel $=$ body-framed images of one common load-frame perturbation --- holds to $1.3\times10^{-15}$.}
  \label{fig:f3}
\end{figure}

\begin{figure*}[t]
\centering
\includegraphics[width=0.33\textwidth]{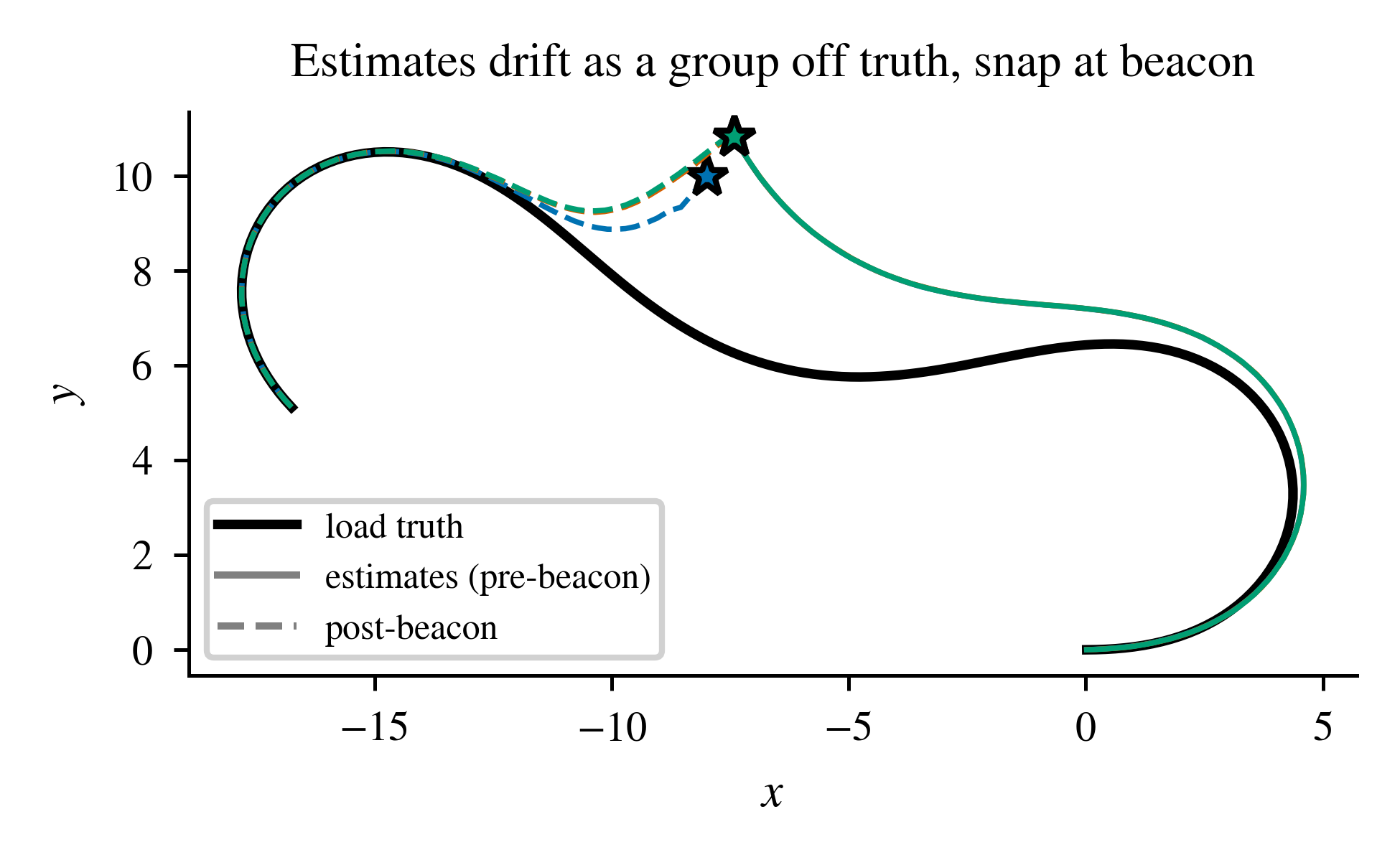}\hfill
\includegraphics[width=0.33\textwidth]{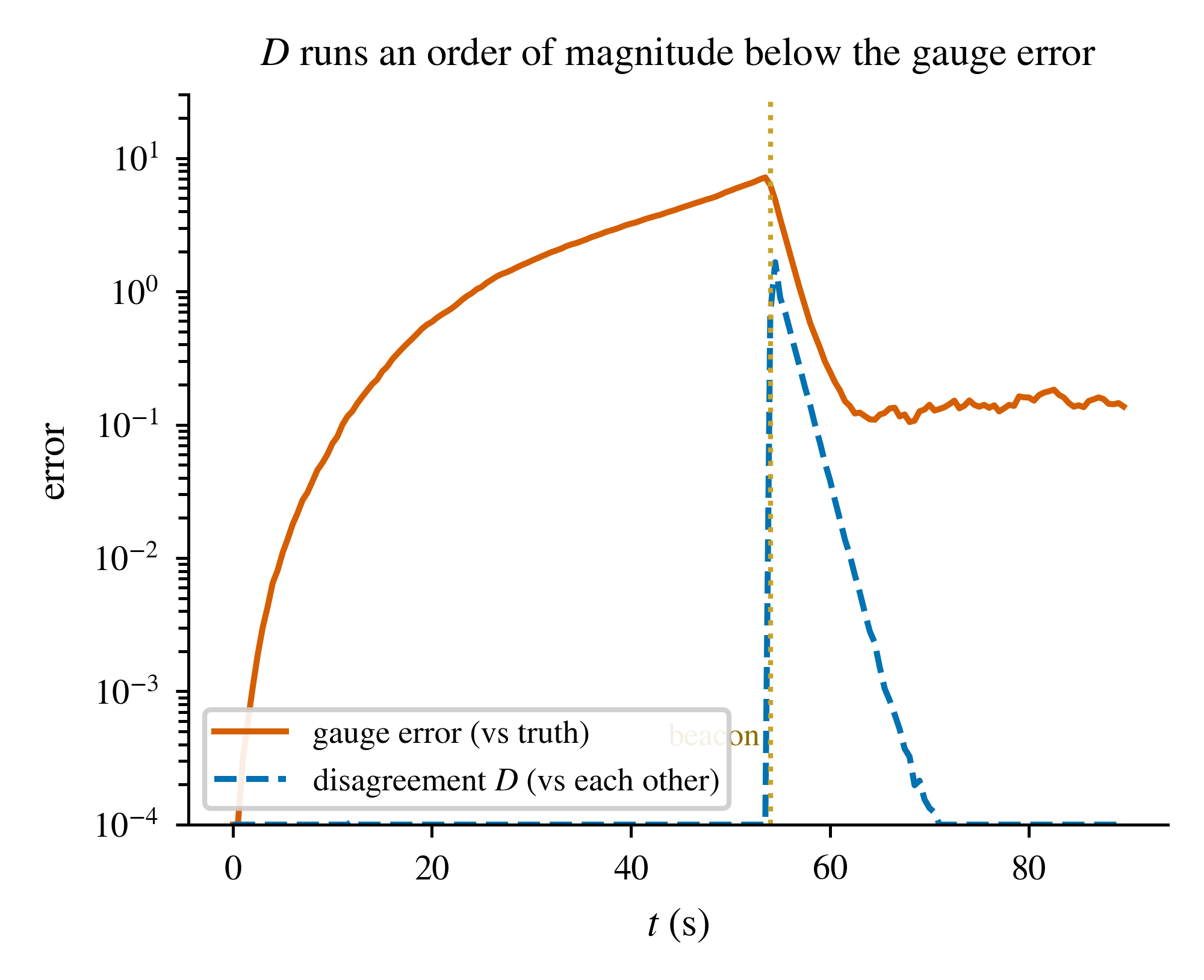}\hfill
\includegraphics[width=0.33\textwidth]{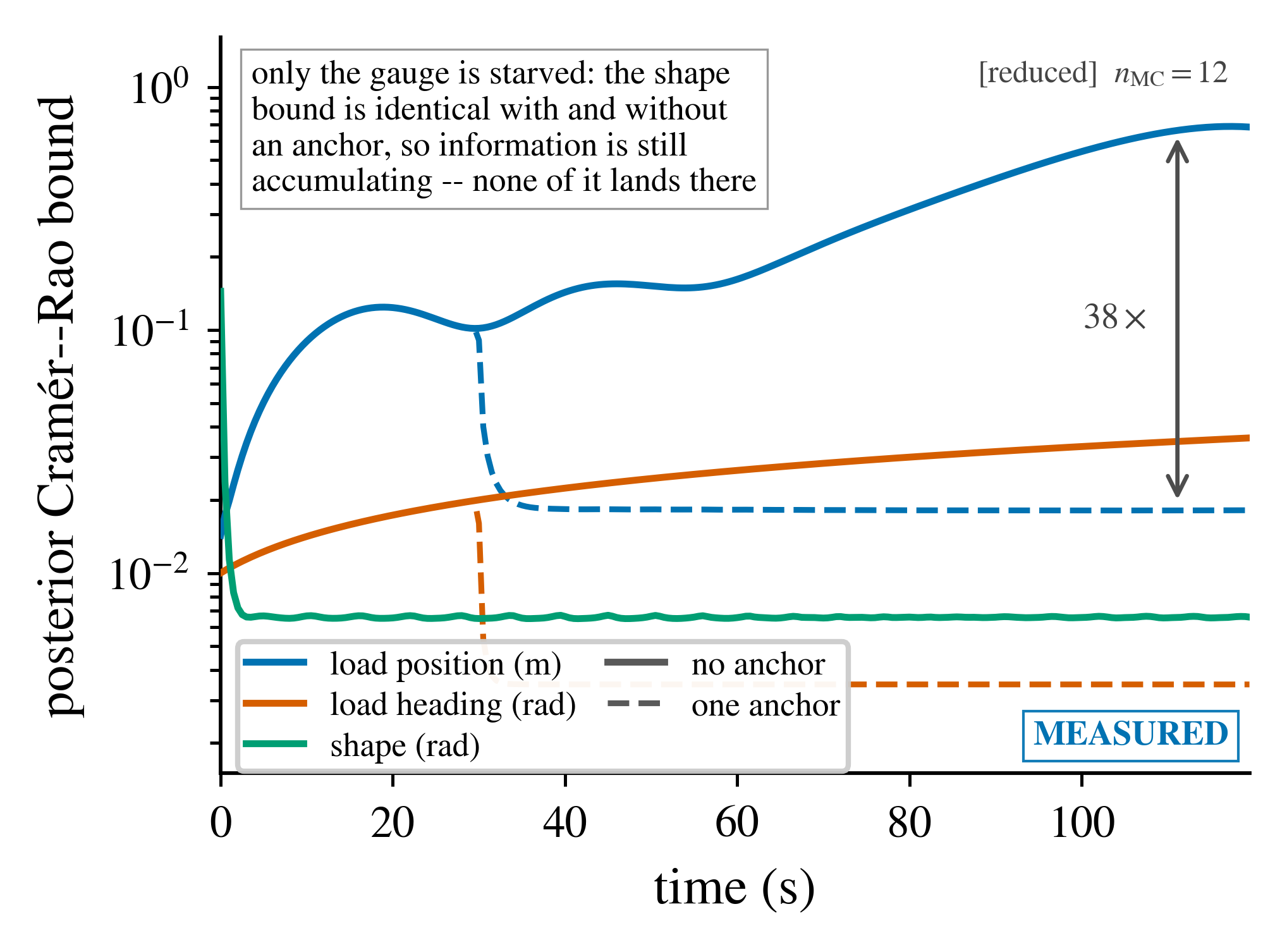}
\caption{Theorem~\ref{thm:gauge} and Corollary~\ref{cor:pin}, established three ways. \textbf{(a)}~Unanchored trajectories: the estimates track one another while the group drifts off truth along the gauge direction. \textbf{(b)}~The same run in error coordinates; the beacon engages and the group snaps onto truth. \textbf{(c)}~Posterior Cram\'er--Rao bounds, Monte-Carlo averaged: unanchored load-position bound (solid), anchored (dashed, engaged at $30$\,s), and the shape bound (green), identical in both arms.}
\label{fig:gaugetrails}\label{fig:gaugeerr}\label{fig:pcrlb}
\end{figure*}

For generic shapes on the triangle, the sheaf Laplacian is PSD and satisfies $\dim\ker \LF^{L} = 3$. The gauge section $(\Ad^{-1}_{m(s_j)} c)_j$ is annihilated to $1.3\times10^{-15}$, and a single anchor potential removes the kernel, after which $\lambda_{\min}$ determines the convergence rate (Fig.~\ref{fig:f3}). The corresponding closed-form spectrum appears in Fig.~\ref{fig:spectral}. At the trajectory level, the unanchored estimates track one another but drift away from truth as a rigid group until a beacon aligns them with truth (Fig.~\ref{fig:gaugetrails}(a)). Inter-agent disagreement remains orders of magnitude below the gauge error (Fig.~\ref{fig:gaugetrails}(b)), and one anchor suppresses both. The posterior Cram\'er--Rao bound~\cite{tichavsky1998pcrb}, which does not use $\LF^{L}$, provides an independent check (Fig.~\ref{fig:gaugetrails}(c)). Without an anchor, the load-position bound grows from $\SI{0.014}{\meter}\to\SI{0.68}{\meter}$ across the run, confirming that the gauge subspace of Theorem~\ref{thm:gauge} is unavailable to \emph{any} estimator of this system. One absolute channel at a single agent reduces the bound to $\SI{0.018}{\meter}$, a factor of $38$ --- the information-form counterpart of Corollary~\ref{cor:pin}. The shape bound, by contrast, is identical with and without the anchor: the anchor supplies information in the previously unobserved gauge direction without changing the shape information.

\subsection{The ordering defect (Thm.~\ref{thm:floor}, Cor.~\ref{thm:exactamp})}
\begin{figure*}[t]
  \centering
  \includegraphics[width=\textwidth]{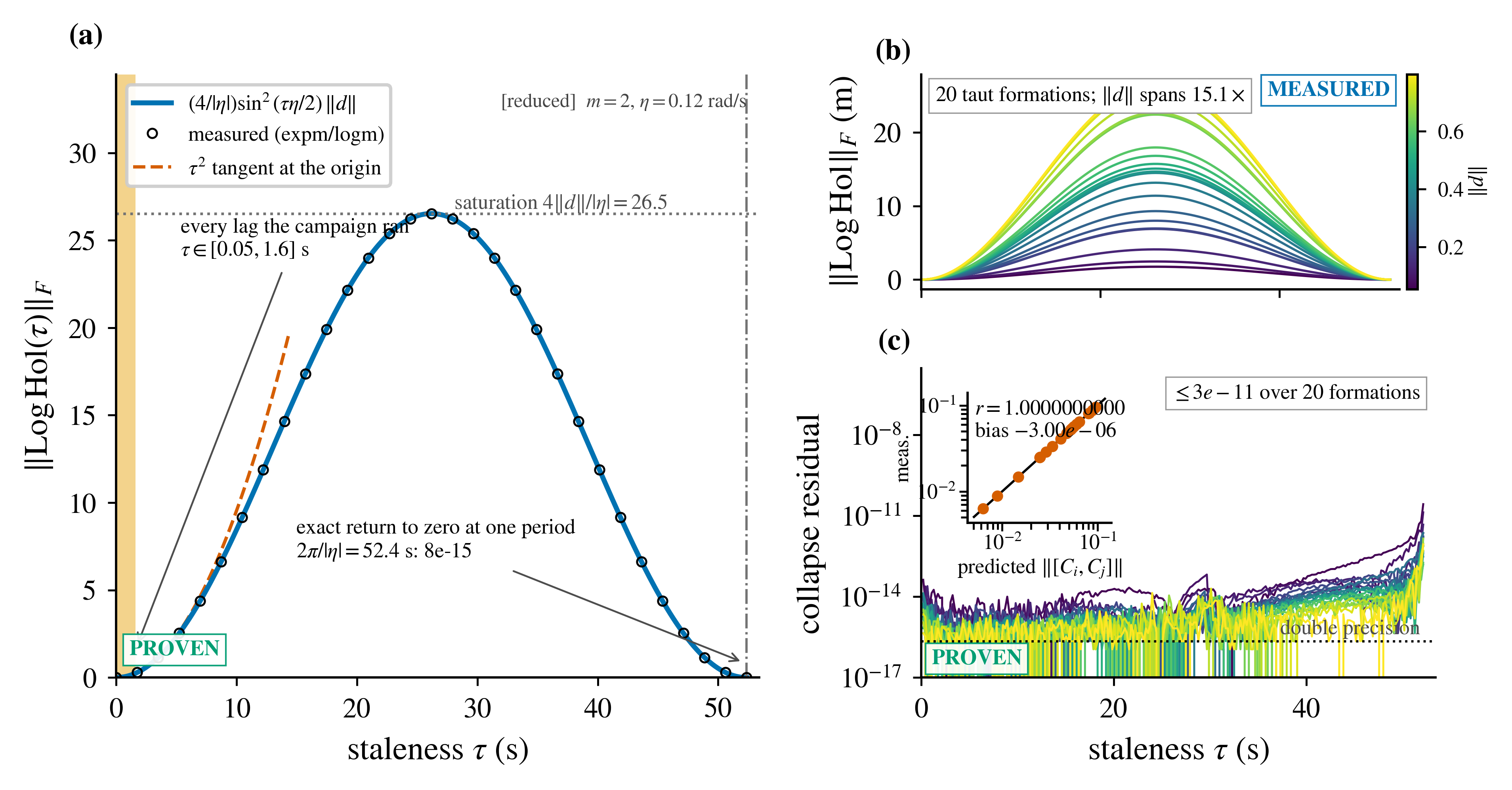}
  \caption{Corollary~\ref{thm:exactamp} over its whole domain. \textbf{(a)}~The closed form $(4/|\eta|)\sin^{2}(\tau\eta/2)\|d\|$ against   \texttt{expm}/\texttt{logm} evaluation across a full period; the small-lag study, $\tau\in[0.05,1.6]$\,s, is the shaded sliver at the left edge. \textbf{(b)}~The $20$ taut formations, raw, coloured by $\|d\|$.\textbf{(c)}~Divided by their own $\|d\|$, all $20$ collapse onto one master curve (residual $\le3\times10^{-11}$); inset, predicted against measured
  commutator norm.}
  \label{fig:exactamp}
\end{figure*}

This study evaluates the commutator word of the lag operators; it does not evaluate the fusion path of Algorithm~\ref{alg:diekf}. The generators are evaluated in the convention recorded with the driver, and the relabeling in Appendix~\ref{app:latency} makes every quantity below the same function of the formation in either convention. The measured amplitude $\|\mathrm{Log\,Hol}\|$ on the $m{=}2$ round trip has fitted slope $1.9993$ over $\tau \in [0.05, 1.6]$\,s, consistently across $20$ random taut formations. The switch-off arms remain at machine zero ($s_i{\equiv}s_j$: $<10^{-15}$; $\eta{=}0$: $<10^{-16}$; $\xi{=}0$ and $\tau{=}0$: exactly $0$). This slope is the small-lag behavior of the exact amplitude $(4/|\eta|)\sin^{2}(\tau\eta/2)\|d\|$ (Fig.~\ref{fig:exactamp}); its slight departure from $2$ is caused by the finite-lag $\sin^2$ factor. The coefficient provides the more discriminating test: Remark~\ref{rem:reduction} predicts $\|[C_i,C_j]\| = |\eta|\,\|\Ad_{m(s_i)}\xi - \Ad_{m(s_j)}\xi\|$ for each formation. This prediction spans $15.1\times$ across the $20$ draws ($0.00631$ to $0.09550$) and matches the measured $\|\mathrm{Log\,Hol}\|_F/\tau^2$ at $\tau=0.05$, with $r=1.0000$ and relative error $-3.0\times10^{-6}$ --- exactly the $-(\tau\eta)^2/12$ bias of Corollary~\ref{thm:exactamp}. At one period $\tau=2\pi/|\eta|=52.4$\,s, the amplitude returns to zero ($8\times10^{-15}$ measured), confirming the bounded, periodic law of Corollary~\ref{thm:exactamp} over its whole domain. The only zero-commutator pairs at $\ge1$\,rad shape separation have $C_i=C_j$ to $10^{-16}$, so the protected class of Corollary~\ref{cor:sym} is the level set of $s\mapsto C(s;\xi)$. Remainder-constant and elbow-flip-twin checks are recorded with the verification manifest (Appendix~\ref{app:floor}).

\subsection{The surrogate against the executed filter
(Thm.~\ref{thm:contract}, Lem.~\ref{lem:gaugeinv}, Prop.~\ref{prop:gamma})}
\label{sub:e7}

\begin{figure*}[!tb]
  \centering
  \includegraphics[width=0.92\textwidth]{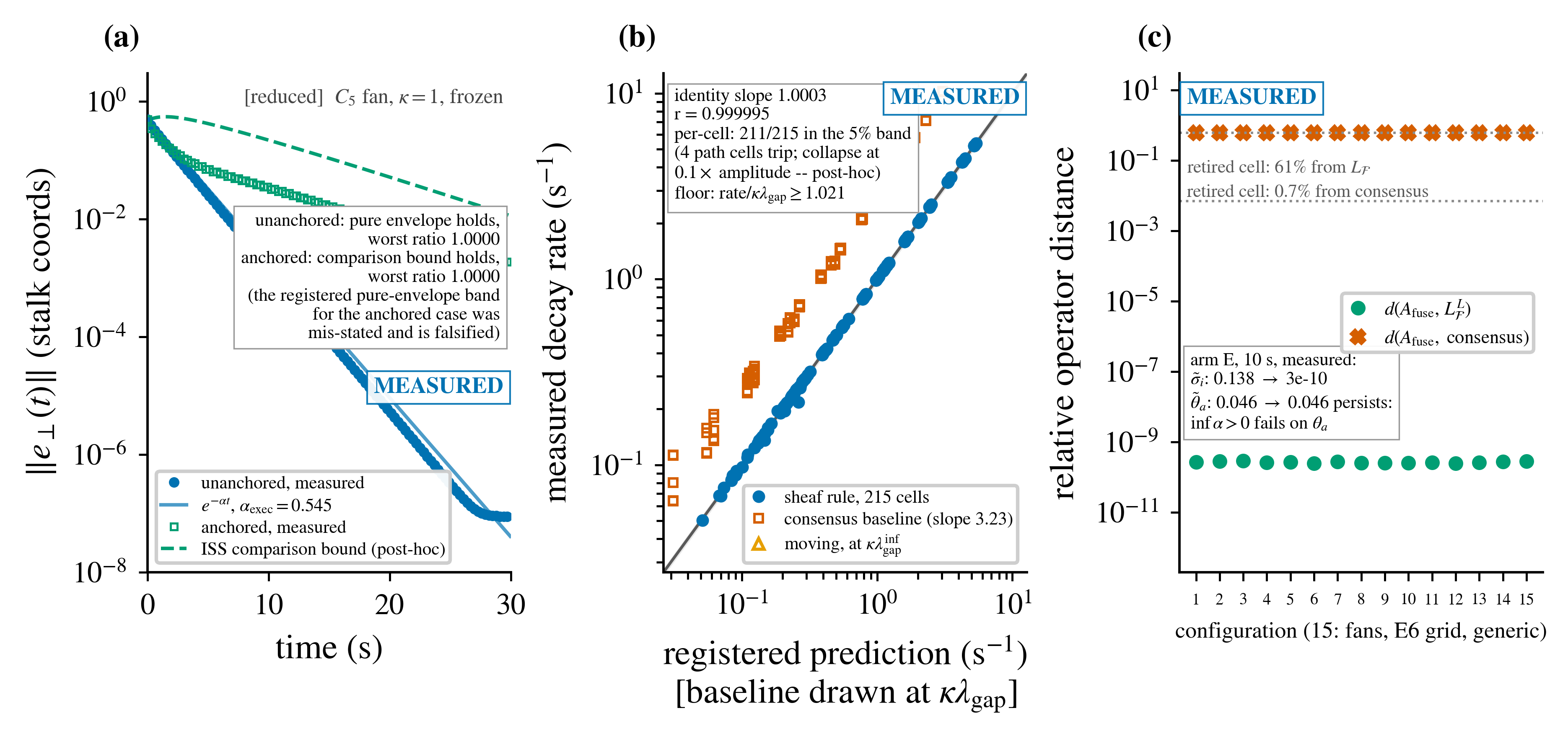}
  \caption{Theorem~\ref{thm:contract} under the executed Euclidean-stalk rule; the inline statistics are those of the campaign record. \textbf{(a)}~Envelopes on the executed filter ($C_5$ fan, $\kappa=1$):   unanchored, $\|e_\perp(t)\|$ against $\exp(-\alpha_{\mathrm{exec}}t)$ from the identified generator; anchored, the same with the beacon in the loop. \textbf{(b)}~Measured decay rate against the per-cell frozen-model   prediction, $215$ unanchored cells: identity slope $1.0003$, $r=0.999995$; the consensus baseline (open squares, drawn at $\kappa\lgap$) sits at slope   $3.2$; moving-shape cells (triangles) enter at the window infimum. \textbf{(c)}~Per configuration, the identified fusion generator's distance to $\LF^{L}$ ($\sim\!3\times10^{-10}$) and to graph consensus ($\ge0.61$); annotation: $\sigma_i$ errors contract while $\theta_a$ errors persist --- the direction on which $\inf\alpha>0$ fails.}
  \label{fig:e7}
\end{figure*}

This study executes the Euclidean-stalk operator of Remark~\ref{rem:onesymbol} with the production filter core and tests Theorem~\ref{thm:contract} at precisely the level at which it is stated: the frozen fixed-gain surrogate. It then measures how closely the executed, covariance-driven filter tracks that surrogate (Fig.~\ref{fig:e7}). The executed operator matches the declared one: finite-differencing one fusion epoch returns a generator within $3\times10^{-10}$ of $\LF^{L}$ and shows that the operator differs from graph consensus by at least $61\%$ in all fifteen identification configurations. The executed transport also matches its closed form to $10^{-13}$.

\emph{Agreement.} On the frozen linear flow, the envelope $\exp(-\int\alpha)$ holds at every sample in every cell (worst ratio $0.913$). This includes cells in which $\kappa\lgap<c_A$ makes $\alpha<0$ and the bound permits growth; the residual in Lemma~\ref{lem:gaugeinv} is $2\times10^{-17}$. On the executed filter, the measured decay rates match the per-cell frozen-model predictions to within $5\%$ in $211$ of $215$ unanchored cells, across fourteen topologies spanning $\sim\!60\times$ in $\lgap(\LF^{L})$ (Fig.~\ref{fig:e7}(b)). The unanchored traces obey the unforced envelope $\exp(-\alpha_{\mathrm{exec}}t)$ at every sample, and every measured rate exceeds $\kappa\lgap$ (minimum ratio $1.021$ against the registered $0.97$ floor). On the moving plant, all forty cells fit predictions based on the window infimum of $\lgap(\LF^{L}(s_{\mathrm{true}}(t)))$.

\emph{Where the agreement ends.} The four path-topology cells outside the $5\%$ band (worst $17\%$) return to $\le4.5\%$ when the amplitude is reduced to $0.1\times$, indicating a linearization-radius effect on nearly degenerate path spectra. With an anchor, the beacon lies outside Lemma~\ref{lem:gaugeinv}'s $M$ by design. The identified closed loop therefore contains the cross-coupling $\|\Pi_\perp M_{\mathrm{cl}}\Pi_\parallel\|=0.18$--$0.24$, through which the decaying $e_\parallel$ transiently forces $e_\perp$. The comparison bound that includes this forcing --- the ISS statement in \eqref{eq:twocase} --- holds with ratio $1.0000$ in all four anchored cells. At $\kappa=0$, the transverse norm is conserved in canonical coordinates, with numerical change $-1.7\times10^{-15}$, and the slaved trivialization identity holds to $2\times10^{-13}$ unanchored and $1.5\times10^{-7}$ anchored.

\emph{The hypothesis fails where the filter says it fails.} The filter contracts $\sigma_i$ errors through the direction channel ($0.14\to3\times10^{-10}$ in $10$\,s) but leaves the own-heading $\theta_a$ uncorrected. A $\theta_a$ perturbation persists bit-for-bit and biases the slaved conjugation, so $\gamma_{\mathrm{full}}=0$ and $\inf\alpha>0$ fails in that direction even in the anchored case. The validated implication is therefore the one Theorem~\ref{thm:contract} states on the declared subspace \eqref{eq:declaredS}: the load block transverse to the gauge, with the own-heading directions removed. The heading gap is the cost of an architecture in which no channel observes an agent's own heading.

\subsection{The metric dichotomy (Thm.~\ref{thm:dichotomy},
Prop.~\ref{prop:doublepenalty})}
\label{sub:e9}

The two fusion metrics --- one symbol apart (Remark~\ref{rem:onesymbol}) --- are run with identical seeds and weights over four topologies $\times$ $l\in\{1,6,12\}$\,m and unanchored frozen shapes. The experiments use both a common gain at $0.8\times$ the tighter stability limit and, separately, per-rule stability-limited gains. Each cell's prediction is obtained by passing the frozen one-epoch closed-loop map through the same fit estimator used for the data. Across all $96$ cells, the measured-to-predicted rate ratio has median $0.999$, with $65$ cells within $2\%$. Apart from $K_5$ at $l=1$, every deviation beyond $5\%$ ($19$ cells, worst ratio $0.54$) exhibits the same mechanism: at large $l$, the executed transverse error stops decaying at a level that is second order in the ambient gauge error ($\sim\!5\times10^{-4}$ relative at $l=12$). This is the ISS forcing term of \eqref{eq:twocase}, while the frozen-linear model continues to decay.

At $l=1$, the measured rate ratio between the two metrics broadly agrees with $1/\sr$ on the path, cycle, and star, but not on the complete graph ($2.40$ vs.\ $2.42$ on the path; $2.72$ vs.\ $2.57$ on the cycle; $2.63$ vs.\ $2.61$ on the star; $3.34$ vs.\ $2.62$ on $K_5$). At $l=12$ on $K_5$, the common-gain ratio is $198$ against the frozen prediction of $146$. One candidate explanation is the observed ISS floor, which stalls the Euclidean arm's late decay at large $l$ and would depress its fitted rate below the frozen model. No dedicated run at reduced initial error and reduced gain has isolated this mechanism, so the discrepancy remains unexplained. The $K_5$ excess at $l=1$, $3.34$ against $2.62$ and so $27\%$ high, is unexplained for a stronger reason. It cannot be the ISS floor, which acts only at large $l$, and it cannot be inexact attainment of $\theta_-$, because $K_5$ is the one tested topology on which Corollary~\ref{cor:gapbound} guarantees exact attainment at every shape ($3\mult\lambda_2=12>2N=10$, so $\sr\equiv\theta_-$). At least one constituent cell therefore misses its own frozen prediction by well over $5\%$ at $l=1$, where neither mechanism above applies, and we have not isolated the cause. At per-rule stability-limited gains, the measured wall-clock double penalty of Proposition~\ref{prop:doublepenalty} is $8.0\times10^{3}$, below the proposition's frozen ideal of ${\approx}2\times10^{4}$. The derivation of that ideal assumes exact $\theta_-$ attainment and rates at the stability limit; the executed cells attain neither exactly (measured $\sr\le1.16\,\theta_-$). The shape-blind metric incurs both factors; the executed rule incurs neither.

\emph{Region of attraction.} In a sweep of the initial-error amplitude over $\{0.5,\dots,32\}\times$, the $5\%$ rate agreement holds up to an initial transverse stalk norm of $\approx2.5$ for both metrics at $l=1$. At $l=12$, the executed rule satisfies the criterion throughout the tested range. The boundary is at the scale of the $\Log$-injectivity radius and is reproduced on a second set of seeds.  

\subsection{Scaling and cost}
\label{sub:e8}

Across cycle, star, complete, and random $4$-regular families at $N\in\{4,\dots,20\}$ and both cable lengths, the gap's $N$-dependence is entirely accounted for by the graph factor $\lambda_2(L_{\Gr,w})$ (cycle $\sim\!N^{-2}$, star constant, complete $\sim\!N$, and expander-like constant). Under the pullback metric, the gap \emph{is} $\lambda_2$ at every $N$. Under the Euclidean-stalk metric, the measured $\sr$ is independent of $N$ and topology at the tested shapes ($0.389$ at $\bar l=1$, $0.0069$ at $\bar l=12$, and within $1.16\times\theta_-$ everywhere; Fig.~\ref{fig:spectral}(b)). The congruence itself is verified pairwise. Over $1500$ shape pairs at fixed weights, redrawing only the body-frame angles changes $\sr$ by $2\times10^{-15}$, whereas redrawing the load-frame angles changes it by twelve orders of magnitude (Proposition~\ref{prop:loadonly}, Fig.~\ref{fig:spectral}(a)). Over $20{,}000$ random taut shapes, the attained $\sr$ never exceeds $1.16\,\theta_-(\bar l)$. The broadside collapse of Corollary~\ref{cor:inherit} is monotone along the approach segment ($120$-point sweeps at both lengths, with zero increases). Per-agent work scales as $O(\mathrm{degree})$ and takes $72\,\mu$s per cycle on one core ($139\times$ real-time at $\Delta t=10$\,ms). The $96$\,B message contains the pose, shape pair, pose-block covariance, and timestamp. It includes the $16$\,B of shape scalars from which the receiver forms the weight \eqref{eq:weights}; the pose-block covariance is its largest field and is used only by the covariance-consuming variants in Section~\ref{sub:e11}.

\subsection{Consistency, baselines, and robustness under matched noise}
\label{sub:e11}

The matched-noise study uses the $C_5$ cycle at $l=1$\,m, with load-frame twist and direction noise at their declared intensities. Initial estimates are sampled from the filter's own prior, and all arms use identical noise streams. The per-seed, tail-averaged normalized estimation-error squared (NEES) on the load-pose block, and its seed-and-time average (ANEES), are scored against $\chi^2(3)$ bounds; per-channel normalized innovation squared (NIS) is scored likewise~\cite{barshalom2001estimation}. Two limitations apply. First, the tail average spans temporally correlated epochs, so its effective sample size is smaller than the epoch count and the $\chi^2$ bounds are indicative rather than exact. Second, for unanchored arms, the load-pose NEES includes the gauge direction, which no estimator can resolve (Theorem~\ref{thm:gauge}); the unanchored figures therefore overstate inconsistency relative to scoring on the observable quotient. Per-epoch scoring across seeds with the correct degrees of freedom is not reported here.

\emph{Consistency.} The local filter without fusion exceeds the upper NEES bound in every seed (median ANEES ${\approx}20$ at $30$\,s). An attribution test reinitializes $\theta_a$ to satisfy the slaving identity while leaving everything else unchanged, and reduces the median ANEES of the cell it is run on by $731\times$; that cell's absolute figures are held in the campaign record and are not comparable with the ${\approx}20$ above. The own-heading state --- which no channel corrects and whose coupling into the load-pose error is absent from the propagation Jacobian --- is therefore both the direction on which the coercivity hypothesis fails and the dominant consistency-failure channel. Fusion improves both error and consistency: the median unanchored ANEES falls $20\to5.1\to2.1$ across the no-fusion, Euclidean-stalk, and executed rules. The anchored executed rule has median ANEES $0.57$, with $6\%$ of seeds over the bound ($36\%$ when unanchored, through the same heading channel). A covariance-intersection variant that uses the transmitted covariances attains median anchored error $0.047$, compared with the executed rule's $0.29$ ($6\times$), and median disagreement $0.014$, compared with $0.25$. No seed exceeds the bound (median ANEES $0.51$): the anchored agent's small covariance propagates through the intersection weights, carrying the anchor through the network much faster than fixed weights do. These measurements motivate the covariance-consistent weighting rule whose analysis is left open in Remark~\ref{rem:ci}. Direction-channel NIS coverage is $0.82$ under the production noise ceilings and $0.98$ under sensor-matched ones.

\emph{Baselines.} A centralized joint filter over the load pose and all shape pairs, in the same model class as the team (the same slaving and the same omission of own-heading coupling), attains median anchored error $0.053$. The executed fixed-weight rule has $5.4\times$ the error of that reference. The covariance-consuming variants close the observed gap: CI attains $0.047$, and pairwise inverse covariance intersection attains $0.052$ with median ANEES $0.886$, the closest to consistency among all arms. CI's $0.047$ sits $11\%$ below the reference's $0.053$, and we do not read that as a decentralized rule outperforming a centralized filter: the two arms share a model class, both figures are medians reported without dispersion, and a margin of this size is within the seed-to-seed spread that the campaign records retain but this manuscript does not tabulate. The two are best read as reaching the same error level rather than as ordered. Thus, the distance from the centralized reference reflects the fixed-weight idealization, not decentralization itself. At the other extreme, uniform-weight consensus is applied directly to the agent poses, with no restriction maps or shape payload---the map-free composition that Section~\ref{sec:floor} names. It incurs $2.4\times$ the error and loses consistency: median ANEES is $164$--$189$, with every seed over the bound and a persistent $1.7$-radian pose disagreement that the restriction maps would have removed. Published distributed pipelines (DInCIKF and OC-EKF) are not re-implemented because their sensing interfaces require inter-agent relative measurements that this plant does not provide (Section~\ref{sec:related}). An adapted distributed invariant estimator that uses each agent's reconstructed load pose as its relative measurement is the missing architecture-compatible baseline and is not reported here.

\emph{Robustness.} Under the executed rule, $20\%$ packet loss increases anchored error by $15\%$ and produces no discernible change beyond noise in the unanchored case. Heterogeneous per-edge delays of up to two fusion epochs, with $\pm1$-epoch jitter and reordering, handled by the stamped fast-forward transport, increase anchored error by $2\%$, while disagreement remains bounded throughout. A true lateral drift of $10\%$ of the surge speed, unmodeled by the filter, changes the error by less than $1\%$; a $5\%$ cable-length miscalibration increases it by $5\%$.

\subsection{An independent plant}\label{sub:e16}

The independent test uses an analytic, non-reduced simulation: a rigid-body load with mass, inertia, asymmetric linear-plus-quadratic hydrodynamic drag, and a weathervane yaw moment; elastic, damped cables with slack transitions; distinct bridle attachment points and heterogeneous unstretched lengths; and agents with nonzero sway. The unchanged estimator runs during a turning tow. Each agent is calibrated with its own rigged cable length and the attachment offsets, while elasticity and load side-slip remain unmodeled. The plant is taut for $100\%$ of the post-transient horizon, with slack transients at startup and side-slip equal to $7.7\%$ of surge. Four results follow. \emph{(i)} The gauge structure survives: when unanchored, inter-agent disagreement remains $17.8\times$ smaller than the absolute error. The team therefore maintains agreement while the common gauge drifts, even under dynamics that the theory does not integrate. \emph{(ii)} Proposition~\ref{prop:posonly} is confirmed: a full-pose anchor at one agent reduces the median heading error to $0.004$, whereas a position-only beacon leaves it at $3.04$. This is the surviving one-dimensional gauge of the rank-two potential, reported at $760\times$. \emph{(iii)} Inter-agent disagreement does not grow over the $300$\,s horizon: the ratio of its value at the end of the horizon to its value at the start is $1.00$, so own-heading drift excites the common gauge rather than inter-agent disagreement. \emph{(iv)} The unmodeled attachments, elasticity, and side-slip increase the median anchored error by $2.8\times$ relative to the reduced plant ($0.81$ against $0.29$). These four results are based on $15$ seeds per arm. The physics-based multibody validation belongs to the companion study, and hardware validation remains beyond the scope of this paper.

The closed-loop runs do not support extending the deterministic $O(\tau^2)$ commutator law of Theorem~\ref{thm:floor} to a stochastic steady-state disagreement floor $D_{\mathrm{ss}}$; no theorem in this paper relies on that conjecture.

\section{Discussion, Limitations, and Conclusion}
\label{sec:discussion}

A single construction---the shape-dependent trivialization $m(s)$ together with the adjoint transports it induces---controls what decentralized fusion can resolve, the metric in which fusion should be performed, and the ordering discrepancy incurred when stale transports are composed without the corresponding restriction maps. Through the restriction maps it defines for $\F_\Sigma$, this construction makes the load-block sheaf isomorphic to the constant sheaf via a locally computable isomorphism (Prop.~\ref{prop:constant}). This isomorphism determines the static kernel (Thm.~\ref{thm:gauge}) and, together with the congruence of Thm.~\ref{thm:congruence} and the metric dichotomy of Thm.~\ref{thm:dichotomy}, identifies the fusion metric and the spectral gap that sets the fusion rate. The generators obtained from the same adjoint determine the failure of locally represented lag operators to commute and hence the ordering discrepancy of Thm.~\ref{thm:floor}, together with the protocol condition that removes it. The fact that one trivialization supplies a static kernel statement, a fusion metric, and a protocol condition under latency is the paper's principal structural claim. We have not shown that the generating bracket is a curvature evaluation. The obstruction is a statement about $\SE$ non-commutativity, but whether it can be identified with curvature in the sense of Ambrose and Singer remains open.

The limitations of the present treatment and the corresponding directions for future work are as follows.

\emph{(i) The own-heading channel.} No cable channel observes an agent's own heading. Consequently, the coercivity hypothesis of Thm.~\ref{thm:contract} fails in that direction (Section~\ref{sub:e7}). Errors along that direction are also the dominant source of load-pose inconsistency in the local filter (Section~\ref{sub:e11}). Two potential remedies are available, neither of which is evaluated here. The first is a heading sensor independent of satellite positioning, such as a gyrocompass; this would add one measurement row and restore rank in the unobserved direction. The second is to carry the load yaw rate as a filter state (Prop.~\ref{prop:windowobs}) and use the heading relation of Lemma~\ref{lem:m} as a pseudo-measurement. Either modification would change $P_{\mathcal O}$, $\gamma$, and the resulting consistency behavior, which would then have to be re-evaluated.

\emph{(ii) Contraction scope.} Thm.~\ref{thm:contract} and Prop.~\ref{thm:discrete} are statements about a frozen fixed-gain surrogate, validated at that same level in Section~\ref{sub:e7} and empirically observed to hold within the measured region of attraction of Section~\ref{sub:e9}. The analysis does not cover the covariance-driven gain of the executed filter, including its Riccati chain from Prop.~\ref{prop:windowobs}'s Gramian to bounded covariance. Nor does it cover the fully nonlinear loop beyond the measured radius. In addition, the executed filter treats the bearing-rate pseudo-measurement as white. This information overcount is identified in Section~\ref{sec:problem}, and its consequence for the rate channel's innovation consistency is reported in Section~\ref{sub:e11}.

\emph{(iii) Scope of the ordering result.} Thm.~\ref{thm:floor} is a leading-order, deterministic result for one transport convention: composing lag operators in local coordinates without first applying the restriction maps. It gives the exact amplitude of Cor.~\ref{thm:exactamp} at $n=2$ and the general-cycle coefficients of Lem.~\ref{lem:alpha}. The transport executed by Algorithm~\ref{alg:diekf} uses a different convention, whose defect has not been computed. The numerical check evaluates the commutator word rather than the deployed fusion path. Moreover, the closed-loop runs of Section~\ref{sub:e16} do not justify extending the result to a stochastic disagreement floor; no result here depends on that conjecture.

\emph{(iv) The fusion weights.} The filter in Definition~\ref{def:filter} uses fixed information weights because the surrogate analysis covers that case. Specifically, Thm.~\ref{thm:contract} and Prop.~\ref{thm:discrete} require weights that do not depend on the estimator state, whereas covariance-consistent weights do depend on it (Rem.~\ref{rem:ci}). The numerical results quantify the cost of that choice. Relative to the centralized reference, the fixed-weight idealization incurs a $5.4\times$ cost, whereas a covariance-intersection variant on the same sheaf closes the gap entirely and yields no over-bound seeds (Section~\ref{sub:e11}). The paper's most consequential open problem is therefore to establish a contraction theorem for the covariance-consistent rule favored by the numerical results. Until such a theorem is available, the fixed-weight rule should be regarded as the analyzable baseline and the covariance-intersection variant as the empirically preferred candidate for deployment-oriented validation.

\emph{(v) Statistics and baselines.} Every median in Section~\ref{sec:numerics} is reported without an interquartile range or a confidence interval. The consistency scoring is indicative rather than exact (Section~\ref{sub:e11}), and the independent-plant results are based on $15$ seeds per arm. The architecture-compatible baselines are limited to the centralized filter and the covariance-consuming variants. A deployment claim would require an adapted distributed invariant estimator using the same cable-derived interface, a delay-aware comparator, and a larger
independent-plant campaign with interval estimates.

\emph{(vi) Assumptions of the plant.} The common odometric frame, the common attachment point, the common cable length, and the no-side-slip load are modeling choices. Independent per-agent frames enlarge the kernel to $3+3(N-1)$ dimensions (Section~\ref{sec:problem}); distinct attachments and heterogeneous lengths are handled in the companion study through a lever transport; and the independent plant of Section~\ref{sub:e16}, which violates the last three assumptions, incurs a $2.8\times$ cost in median anchored error. The construction is planar. On $\SEthree$, the ambient group is no longer flat, and extending the construction remains an open problem. Likewise, the $N$-scaling of $\lgap$, observed numerically to be governed entirely by the graph factor $\lambda_2(L_{\Gr,w})$ (Section~\ref{sub:e8}), remains unproved.

\subsection{Conclusion}
The mechanical constraint coupling a towing team is not merely a disturbance to be rejected; it organizes the team's joint estimation problem. It supplies the maps that compare load beliefs without an absolute frame (Lemmas~\ref{lem:m}--\ref{lem:edge}, Prop.~\ref{prop:constant}), determines what decentralized fusion can resolve statically (Thm.~\ref{thm:gauge}), identifies the fusion metric and the resulting rate (Thms.~\ref{thm:congruence} and~\ref{thm:dichotomy}), and specifies the maps through which a stale message must pass (Cor.~\ref{thm:exactamp}, Rem.~\ref{rem:interleave}). The estimator realizing this construction is analyzed through a frozen fixed-gain surrogate (Thm.~\ref{thm:contract}). The limitations above delineate the scope of that analysis, the fixed-weight idealization it covers, and the evidence supported only by simulation. In simulations on an independent non-reduced plant, the gauge and anchor-type predictions, together with bounded long-horizon disagreement, persist at a measured $2.8\times$ error cost (Section~\ref{sub:e16}). These observations do not establish a fundamental limit of the construction.

\begin{dci}
The author declared no
potential conflicts of interest with respect to the research, authorship,
and/or publication of this article.
\end{dci}

\begin{funding}
The author received no financial support for the research, authorship, and/or publication of this article.
\end{funding}

\begin{sm}{The replay package includes the seeded driver, configuration registry, campaign records, and figure generators.}
\end{sm}

\appendix
\section{Appendix}
\label{app:floor}

\subsection{Proofs for Section~\ref{sec:sheaf} and the standing structure}\label{app:proofs}

\begin{lemma}[No orthogonal adjoint; item (S4)]\label{lem:notorth}
For the inner product \eqref{eq:stalkmetric} on $\se$, $\Ad_{(R,t)}$ is
orthogonal iff $t=0$; since every cable has $\|t\|=l>0$, $\Ad_{m(s)}$ is never
orthogonal.
\end{lemma}
\begin{proof}
$\Ad_{(R,t)}=\bigl(\begin{smallmatrix}R&Jt\\0&1\end{smallmatrix}\bigr)$ with
$Jt=(t_y,-t_x)$ and $\|Jt\|=\|t\|$, so
$G_0^{-1}\Ad^{\!\top}G_0\Ad
=\bigl(\begin{smallmatrix}I&R^{\!\top}Jt\\ l_0^{-2}(Jt)^{\!\top}R&l_0^{-2}\|t\|^2+1\end{smallmatrix}\bigr)$,
which equals $I_3$ iff $\|t\|=0$. By Assumption~\ref{asm:kin}(b) the
translation block of $m(s)$ is $l\,u(\sigma)$, of norm $l>0$. The same
computation shows that $G_0^{-1}\Ad_{(R,t)}^{\!\top}G_0\Ad_{(R,t)}$ has
eigenvalues $\{\theta_-(\bar t),1,\theta_-(\bar t)^{-1}\}$ with
$\bar t=\|t\|/l_0$ and $\theta_-$ as in Corollary~\ref{cor:gapbound}: the
rotation block is $G_0$-orthogonal and drops out, and the remaining
$2\times2$ block $\bigl(\begin{smallmatrix}1&\bar t\\ \bar t&\bar t^2+1\end{smallmatrix}\bigr)$
in the $G_0$-orthonormal basis $(l_0Jt/\|t\|,\,e_\omega)$ has trace
$\bar t^2+2$ and determinant $1$.
\end{proof}

\emph{Attainment in Corollary~\ref{cor:gapbound}} (norms and adjoints in the
metric \eqref{eq:stalkmetric}). Let $n_j$ be a unit eigenvector of
$\Ad_{m(s_j)}\Ad_{m(s_j)}^{\!*}$ for its smallest eigenvalue $\theta_-$, let
$\mathcal E_2$ be the $\lambda_2$-eigenspace of $L_{\Gr,w}$ with
$d_2=\dim\mathcal E_2$, and seek $y$ with $y_j=c_jn_j$ and
$y\in\mathcal E_2\otimes\R^3$. Collecting $y$ into the $N\times3$ matrix with
rows $y_j^{\!\top}$, membership in $\mathcal E_2\otimes\R^3$ requires each of
its three columns to lie in $\mathcal E_2$: $3(N-d_2)$ linear conditions on
$N$ unknowns $c$, so a nonzero solution exists when $3d_2>2N$. For such $y$,
$\|D^{-1}y\|^2=y^{\!*}(DD^{\!*})^{-1}y=\theta_-^{-1}\|y\|^2$ while
$y^{\!*}My=\lambda_2\|y\|^2$, so $x=D^{-1}y$ has Rayleigh quotient exactly
$\theta_-\lambda_2$. Admissibility requires
$x\perp\ker\LF^{L}=D^{-1}\ker M$, i.e.\
$\sum_j(\Ad_{m(s_j)}\Ad_{m(s_j)}^{\!*})^{-1}y_j=0$; since each $y_j=c_jn_j$
is a $\theta_-$-eigenvector of $\Ad_{m(s_j)}\Ad_{m(s_j)}^{\!*}$, that inverse
maps $y_j$ to $\theta_-^{-1}y_j$, so the condition reduces to $\sum_jy_j=0$,
which $\mathcal E_2\perp\mathbf 1$ forces. With \eqref{eq:theta}, this is an
equality. On $K_N$, $\mathcal E_2=\mathbf 1^{\perp}$ and the conditions
collapse to $\sum_jc_jn_j=0$, solvable for $N\ge4$. \hfill$\square$

\begin{proposition}[Cable channel necessary; taut-mode algebraic observability; item (S2)]\label{prop:algobs}
Under Assumption~\ref{asm:kin}: \emph{(i)} if every output is a function of the
agent's own state alone and that state evolves independently of the load, all
load states are indistinguishable; \emph{(ii)} in taut mode with $v_i\neq0$,
$\cos\sigma_i\ne0$ and $|\sigma|<\pi/2$, knowledge of $\sigma_i$ and
$\dot\varphi$ determines the shape pair uniquely through \eqref{eq:algobs},
after which the load pose follows from Lemma~\ref{lem:edge}. The sensitivity
of $\tan\sigma$ to the bearing-rate channel is $\sec\sigma_i$, and the
recovered speed carries $\sec\sigma$: the two singular circles that reappear
at network level in Corollary~\ref{cor:inherit}.
\end{proposition}
\begin{proof}
(i) The output trajectory is a functional of the agent's own trajectory, which
by hypothesis is the same for every load initial condition.
(ii) Differentiating $p_j=p_L+l\,u(\varphi)$ gives
$\dot p_j=\dot p_L+l\dot\varphi\,u^{\perp}(\varphi)$,
$u^\perp(\alpha)=(-\sin\alpha,\cos\alpha)$, while Assumption~\ref{asm:kin}(a),(c)
give $\dot p_L=v\,u(\theta)$ and $\dot p_j=v_i\,u(\theta_i)$. Projecting on
$u(\varphi)$, with $\langle u(\theta_i),u(\varphi)\rangle=\cos\sigma_i$ and
$\langle u(\theta),u(\varphi)\rangle=\cos\sigma$, gives the speed slaving
$v_i\cos\sigma_i=v\cos\sigma$; projecting on $u^\perp(\varphi)$, with
$\langle u(\theta_i),u^\perp(\varphi)\rangle=-\sin\sigma_i$ and
$\langle u(\theta),u^\perp(\varphi)\rangle=-\sin\sigma$, gives
$l\dot\varphi=v\sin\sigma-v_i\sin\sigma_i$. Substituting
$v=v_i\cos\sigma_i\sec\sigma$ yields
$l\dot\varphi/v_i=\cos\sigma_i\tan\sigma-\sin\sigma_i$, which is
\eqref{eq:algobs}; uniqueness holds because $\tan$ is a bijection of
$(-\pi/2,\pi/2)$ onto $\R$ and $\cos\sigma_i\ne0$. The sensitivities are read
off \eqref{eq:algobs} and $v=v_i\cos\sigma_i\sec\sigma$.
\end{proof}

\begin{proposition}[Fisher information of the two channels; item (S3)]\label{prop:fisher}
Under Assumptions~\ref{asm:kin}--\ref{asm:sens}, with $v_i\ne0$,
$\cos\sigma_i\ne0$ and $|\sigma|<\pi/2$, the instantaneous Fisher information
of the bearing and bearing-rate channels about the shape pair, in the chart
$(\sigma_i,\sigma)$, is \eqref{eq:fisher}, and its $(\sigma,\sigma)$ entry is
$\iota/(1-\rho^2)$ with $\iota$ as in \eqref{eq:iota}.
\end{proposition}
\begin{proof}
Both variances are state-independent (Assumption~\ref{asm:sens}), so the
Gaussian Fisher information is the mean-only term $H^{\!\top}R^{-1}H$
exactly, with $H$ stacking the two measurement gradients and $R$ the joint
noise covariance. The bearing channel measures $\sigma_i$ itself, so its row
is $e_1^{\!\top}$. The bearing-rate channel measures
$\dot\varphi=(v_i/l)(\cos\sigma_i\tan\sigma-\sin\sigma_i)$ by
\eqref{eq:algobs}, so its row is $(v_i/l)\,p^{\!\top}$ with
$p=\nabla(\cos\sigma_i\tan\sigma-\sin\sigma_i)
=(-\sin\sigma_i\tan\sigma-\cos\sigma_i,\ \cos\sigma_i\sec^2\!\sigma)^{\!\top}$.
With $R=\bigl(\begin{smallmatrix}r_\varphi&\rho\sqrt{r_\varphi r_u}\\
\rho\sqrt{r_\varphi r_u}&r_u\end{smallmatrix}\bigr)$,
$R^{-1}=\frac{1}{1-\rho^2}\bigl(\begin{smallmatrix}r_\varphi^{-1}&-\rho/\sqrt{r_\varphi r_u}\\
-\rho/\sqrt{r_\varphi r_u}&r_u^{-1}\end{smallmatrix}\bigr)$, and expanding
$H^{\!\top}R^{-1}H$ gives the three terms of \eqref{eq:fisher}. Since $e_1$
has no $\sigma$ component, the $(\sigma,\sigma)$ entry receives only the
rate-channel term,
$(1-\rho^2)^{-1}(v_i/l)^2(\partial\dot\varphi/\partial\sigma)^2/r_u
=(1-\rho^2)^{-1}(v_i/l)^2\cos^2\!\sigma_i\sec^4\!\sigma/r_u$, which is
$\iota/(1-\rho^2)$; equivalently $\iota^{-1}=r_u(\partial\sigma/\partial\dot\varphi)^2$
with $\partial\sigma/\partial\dot\varphi=l\cos^2\!\sigma/(v_i\cos\sigma_i)$,
the reconstruction sensitivity of \eqref{eq:algobs}. The cross term is
nonzero whenever $\rho\ne0$ and is omitted from the weight \eqref{eq:iota}
by declaration.
\end{proof}

\emph{Proof of Proposition~\ref{thm:discrete}.}
Work in load-frame coordinates; write
$\lambda_{2,k}=\lambda_2(L_{\Gr,w(\hat s_k)})$ and $\lambda_{\max,k}$
accordingly. One epoch of the cycle factors, to first order in the error and
exactly in its linear part, as
$\epsilon_{k+1}=C_k\,U_k\,T_k\,\epsilon_k+\delta_k+\nu_k$: the fusion factor
$C_k=I-\kappa\Delta_c\,(L_{\Gr,w(\hat s_k)}\otimes I_3)$; the correction
factor $U_k=I-\Delta_c\bar M$; the transport factor $T_k=I_N\otimes A$ with
$A=\Ad_{\Exp(-\Delta_c\xi)}$, which is the first-order transport of the
left-invariant error $\epsilon=\Log(\hat g_L^{-1}g_L)$ when both $\hat g_L$
and $g_L$ are propagated by the same twist over one epoch; and $\delta_k$
collecting every term in which the maps or weights are evaluated at
$\hat s_k$ rather than $s$ (hypothesis (iv)).

\emph{Metrics.} Let $G$ be either $G_0$ or $G_\icr$ and equip $\R^{3N}$ with
$I_N\otimes G$. The gauge subspace is $\mathbf 1\otimes\R^3$ in these
coordinates, and $\Pi_\perp=(I_N-\tfrac1N\mathbf 1\mathbf 1^{\!\top})\otimes I_3$
is its orthogonal projector for every such metric, because it is of the form
$P\otimes I_3$ with $P$ symmetric. Any operator of the form $B\otimes I_3$ or
$I_N\otimes A$ commutes with $\Pi_\perp$.

\emph{The fusion factor contracts the complement.} $C_k=(I-\kappa\Delta_cL_{\Gr,w(\hat s_k)})\otimes I_3$
is self-adjoint in $I_N\otimes G$ (its transpose against $I_N\otimes G$ is
itself, since $(B\otimes I_3)^{\!\top}(I_N\otimes G)=(I_N\otimes G)(B\otimes I_3)$
for symmetric $B$), equals the identity exactly on the gauge subspace, and
commutes with $\Pi_\perp$; on $\im\Pi_\perp$ its spectrum lies in
$[1-\kappa\Delta_c\lambda_{\max,k},\,1-\kappa\Delta_c\lambda_{2,k}]$, and
hypothesis (i) makes the left endpoint nonnegative, so
$\|C_kv\|\le(1-\kappa\Delta_c\lambda_{2,k})\|v\|$ for $v\in\im\Pi_\perp$ in
the chosen norm.

\emph{The correction factor does not expand it.} $\bar M$ is self-adjoint in
the chosen metric with $\bar MK=0$, so both subspaces are $\bar M$-invariant
and, on the complement, $0\preceq\Delta_c\bar M\preceq I$ (hypothesis (iii))
gives $\|U_kv\|\le\|v\|$.

\emph{The transport: case (a).} For $\eta\ne0$ let $p_\icr=(0,v/\eta)$. A
direct computation (recorded as check (V9) in Appendix~\ref{app:manifest})
gives $\Ad_{(I,p_\icr)}^{-1}\,A\,\Ad_{(I,p_\icr)}=\Ad_{(R(-\Delta_c\eta),0)}$:
in coordinates centred at the instantaneous centre of rotation the epoch
transport is a pure rotation, which is $G_0$-orthogonal. Hence $A$ is an
isometry of $G_\icr=\Ad_{(I,p_\icr)}^{\!\top}G_0\Ad_{(I,p_\icr)}$, and
$T_k=I_N\otimes A$ is an isometry of $I_N\otimes G_\icr$ commuting with
$\Pi_\perp$, so $\|\Pi_\perp T_k\epsilon\|_\icr=\|\Pi_\perp\epsilon\|_\icr$.
Collecting, $\|\Pi_\perp C_kU_kT_k\epsilon_k\|_\icr
=\|C_kU_k\Pi_\perp T_k\epsilon_k\|_\icr
\le(1-\kappa\Delta_c\lambda_{2,k})\|\Pi_\perp\epsilon_k\|_\icr$. The
estimated-shape terms: each map or weight entering $C_k$, $T_k$ or the
reconstructions differs from its true-shape value by at most
$c_\rho\|\tilde s_k\|$ on the compact domain, applied to quantities bounded
by $1+\|\epsilon_k\|$; the noise enters additively. This is
\eqref{eq:discrete}. The norm equivalence follows from Lemma~\ref{lem:notorth}
applied to $\Ad_{(I,p_\icr)}$: $G_0^{-1}G_\icr$ has eigenvalues
$\{\theta_-(\bar p),1,\theta_-(\bar p)^{-1}\}$ with $\bar p=|p_\icr|/l_0$.

\emph{The transport: case (b).} For $\eta=0$, $A=\Ad_{(I,(-\Delta_cv,0))}$
and $(A-I)^2=0$, so $A$ is unipotent and not diagonalizable; it is therefore
not similar to any $G$-orthogonal matrix, and no metric of the form
$I_N\otimes G$ makes $T_k$ an isometry. By Lemma~\ref{lem:notorth},
$\|A\|_{G_0}^2=\theta_-(\Delta_c|v|/l_0)^{-1}$, and since $T_k$ commutes with
$\Pi_\perp$, $\|\Pi_\perp T_k\epsilon\|_{G_0}\le\theta_-(\Delta_c|v|/l_0)^{-1/2}\|\Pi_\perp\epsilon\|_{G_0}$.
The displayed expansion uses $\theta_-(\bar t)^{-1}=1+\bar t+O(\bar t^2)$.
\hfill$\square$

\subsection{The Euclidean-stalk spectral penalty}\label{app:spectral}

Everything in this appendix concerns the Euclidean stalk metric
(Gram matrix $G_0$ on every stalk), under which $\LF^{L}$ is a congruence but
not a similarity of the graph object, and collects the statements that
Corollary~\ref{cor:gapbound} summarizes.

\begin{proposition}[The spectrum sees only the \mbox{load-frame} angles]\label{prop:loadonly}
Write $\Ad_{m(\sigma,\sigma_i)}=\Upsilon(\sigma)\,Q(\sigma,\sigma_i)$ with
$\Upsilon(\sigma)=\big[\begin{smallmatrix}I & J u(\sigma)\,l\\ 0 & 1\end{smallmatrix}\big]$
and $Q=\blkdiag(R(\sigma-\sigma_i),1)$, which is orthogonal in the metric
\eqref{eq:stalkmetric} (the shear factor is written $\Upsilon$, not $N$, which
denotes the agent count). Then, with $\Upsilon_D=\bigoplus_j\Upsilon(\sigma^{(j)})$ and
$Q_D=\bigoplus_jQ_j$, the Euclidean-stalk operator $\LF^{L}$ is orthogonally
similar to $(I_N\otimes G_0)^{-1}\Upsilon_D^{\!\top}(L_{\Gr,w}\otimes G_0)\Upsilon_D$, so at
fixed weights its entire spectrum depends only on the cable length $l$ and
the load-frame angles $\sigma^{(j)}$, never on the body-frame angles
$\sigma^{(j)}_j$.
\end{proposition}
\begin{proof}
$\Ad_{(R,t)}=\bigl(\begin{smallmatrix}I&Jt\\0&1\end{smallmatrix}\bigr)
\bigl(\begin{smallmatrix}R&0\\0&1\end{smallmatrix}\bigr)$ with $t=lu(\sigma)$,
and the second factor is $G_0$-orthogonal. The operator is
$(I\otimes G_0)^{-1}D^{\!\top}MD$ with $M=L_{\Gr,w}\otimes G_0$ and
$D=\Upsilon_DQ_D$; using $(I\otimes G_0)^{-1}Q_D^{\!\top}=Q_D^{-1}(I\otimes G_0)^{-1}$,
it equals $Q_D^{-1}\big[(I\otimes G_0)^{-1}\Upsilon_D^{\!\top}M\Upsilon_D\big]Q_D$, a
similarity by the $G_0$-orthogonal $Q_D$.
\end{proof}

\begin{proposition}[The ceiling, in two cases]\label{prop:ceiling}
$\sr(s)\le1$ holds for every shape and every $w_e>0$ \emph{(i)} when $N=2$,
and \emph{(ii)} on every weighted graph with $3\mult\lambda_2(L_{\Gr,w})>2N$.
\end{proposition}
\begin{proof}
(Norms and adjoints in the metric \eqref{eq:stalkmetric}.) \emph{(i)} For one
edge the coboundary is the map $B=[A_1,\,-A_2]$ of the stacked stalks into
the edge space, so the load-block form is $wB^{*}B$, whose nonzero spectrum
equals that of $wBB^{*}=w\big(A_1A_1^{*}+A_2A_2^{*}\big)$, all three
eigenvalues positive since each $A_j$ is invertible, whence
$\lgap=w\,\lambda_{\min}(A_1A_1^{*}+A_2A_2^{*})$, while
$\lambda_2(L_{K_2,w})=2w$. Each $A_jA_j^{*}$ has spectrum
$\{\theta_-,1,\theta_-^{-1}\}$ (Lemma~\ref{lem:notorth}); let $P_j$ be its
two-dimensional invariant subspace for $\{\theta_-,1\}$, on which
$u^{*}A_jA_j^{*}u\le\|u\|^2$. Two planes in a three-dimensional space
intersect in at least a line, so a unit $u\in P_1\cap P_2$ has
$u^{*}(A_1A_1^{*}+A_2A_2^{*})u\le2$, giving $\lambda_{\min}\le2$ and
$\sr\le1$. \emph{(ii)} Rerun the attainment construction of
Appendix~\ref{app:proofs} with $n_j$ the eigenvalue-$1$ unit eigenvector of
$A_jA_j^{*}$: membership of $y$ in $\mathcal E_2\otimes\R^3$ again imposes
$3(N-d_2)$ linear conditions on $N$ unknowns, so a nonzero solution exists
when $3d_2>2N$; now
$(A_jA_j^{*})^{-1}y_j=y_j$, so $\|D^{-1}y\|=\|y\|$ and admissibility
$\sum_j(A_jA_j^{*})^{-1}y_j=\sum_jy_j=0$ follows from
$\mathcal E_2\perp\mathbf 1$ directly. The Rayleigh quotient of $x=D^{-1}y$
is then exactly $\lambda_2$, so $\lgap\le\lambda_2$, i.e.\ $\sr\le1$.
\end{proof}

\begin{conjecture}[The upper endpoint, in general]\label{rem:upper}
Ostrowski's theorem bounds $\sr$ above only by
$\lambda_{\max}(D^{*}D)=\theta_-(\bar l)^{-1}$. The statement $\sr\le1$, under
which the Euclidean stalk metric could only slow consensus relative to the
graph, never accelerate it, is proved in the two cases of
Proposition~\ref{prop:ceiling} and conjectured beyond them. It survives every
draw of the numerical search of Section~\ref{sec:numerics}, and $\sr\to1$ as
$\bar l\to0$, where $\theta_-\to1$ and the interval collapses. The lower
endpoint does not weaken: with $l_0=1$\,m and $l=12$\,m, $\theta_-=0.00685$,
so on a graph with $3\mult\lambda_2>2N$ the Euclidean-stalk rule runs at as
little as $1/146$ of the rate the communication graph alone would predict
(Figure~\ref{fig:spectral}(b)).
\end{conjecture}

\begin{proposition}[Double penalty of the shape-blind metric]\label{prop:doublepenalty}
Under the Euclidean-stalk rule, Ostrowski's theorem bounds the top of the
spectrum the same way it bounds the gap:
$\lambda_{\max}(\LF^{L})\le\theta_-(\bar l)^{-1}\lambda_{\max}(L_{\Gr,w})$, and
the bound is near-attained in practice (measured $143$--$146$ against the
bound $146$ at $\bar l=12$). An explicit-Euler fusion step of length
$\Delta_c$ is stable only for $\kappa\Delta_c\lambda_{\max}(\LF^{L})<2$, so
on attainment graphs, at stability-limited gain and assuming exact
$\theta_-$ attainment of the gap, the achievable transverse rate under the
shape-blind metric scales as
$\kappa\lgap\approx2\,\theta_-^{2}\,\lambda_2(L_{\Gr,w})/
\big(\Delta_c\lambda_{\max}(L_{\Gr,w})\big)$: the shape-blind metric costs
$\theta_-$ in rate, $\theta_-$ in admissible gain, and $\theta_-^{2}$ in
wall-clock ($\approx2\times10^{4}$ at $\bar l=12$ under these assumptions;
Section~\ref{sub:e9} measures $8.0\times10^{3}$). The pullback rule of
Theorem~\ref{thm:dichotomy} pays neither factor.
\end{proposition}

\subsection{Proofs and details for Section~\ref{sec:floor}}\label{app:latency}

\begin{lemma}[Group-commutator defect]\label{lem:bch}
For $X,Y\in\se$,
$\log\!\big(e^{\varepsilon X}e^{\varepsilon Y}e^{-\varepsilon X}e^{-\varepsilon Y}\big)
=\varepsilon^2[X,Y]+O(\varepsilon^3)$, by Baker--Campbell--Hausdorff~\cite{hall2015lie}.
\end{lemma}

\begin{lemma}[General-cycle coefficients]\label{lem:alpha}
$\log\big(\prod_{k=1}^{n}e^{\tau C_{j_k}}\big)=\tau\sum_kC_{j_k}
+\tfrac{\tau^2}{2}\sum_{k<k'}[C_{j_k},C_{j_{k'}}]+O(\tau^3)$; reversing the
order negates the second-order term and leaves the first unchanged, so the
traversal discrepancy is $\tau^2\sum_{k<k'}[C_{j_k},C_{j_{k'}}]+O(\tau^3)$,
with no dependence on $n$ in the leading term. The remainder is bounded by the
Baker--Campbell--Hausdorff remainder of an $n$-fold product, which depends on
$n$ and on $\max_k|C_{j_k}|$; on the campaign draws of
Section~\ref{sec:numerics} its constant is measured as
$\sup_{s,\tau}\|R\|/\tau^{3}\le0.0133$ over $220$ draws.
\end{lemma}

\begin{lemma}[The two conventions are a relabeling]\label{lem:involution}
For every shape, $m(\sigma,\sigma_i)^{-1}=m(\sigma_i+\pi,\sigma+\pi)$. Hence
the generator $\Ad_{m(s)}\ad_\xi\Ad_{m(s)}^{-1}=\ad_{\Ad_{m(s)}\xi}$ equals
the generator \eqref{eq:Cj} evaluated at the relabeled shape
$\bar s=(\sigma_i+\pi,\sigma+\pi)$, and $s\mapsto\bar s$ is an involution of
$\Torus^2$. Every statement of Section~\ref{sec:floor} therefore holds in
either convention with $\zeta_j$ read at $s_j$ or at $\bar s_j$.
\end{lemma}
\begin{proof}
$m(\sigma,\sigma_i)^{-1}=\big(R(\sigma_i-\sigma),\,-R(\sigma_i-\sigma)\,l\,u(\sigma)\big)
=\big(R(\sigma_i-\sigma),\,-l\,u(\sigma_i)\big)$, and
$m(\sigma_i+\pi,\sigma+\pi)=\big(R(\sigma_i-\sigma),\,l\,u(\sigma_i+\pi)\big)$,
with $u(\sigma_i+\pi)=-u(\sigma_i)$.
\end{proof}

\emph{Proof of Proposition~\ref{thm:puretrans}.}
$\Ad$ is a homomorphism, so
$\exp(\tau C_j)=\exp\big(\tau\Ad_{m_j^{-1}}\ad_\xi\Ad_{m_j^{-1}}^{-1}\big)
=\Ad_{m_j^{-1}\Exp(\tau\xi)m_j}$, and conjugation preserves the rotation
angle $\tau\eta$ of $\Exp(\tau\xi)$. Writing each traversal as a product of
such elements, the rotation parts multiply in the abelian $SO(2)$ and
coincide, so the commutator word has trivial rotation and $\Hol_c$ lies in
the translation subgroup. For a pure translation $t$, $\Ad_{(I,t)}-I$ has the
single column $Jt$ and all others zero, hence rank at most one, with rank one
iff $t\neq0$. \hfill$\square$

\emph{Proof of Corollary~\ref{thm:exactamp}.}
Each $\Exp(\tau\zeta_j)$ carries rotation angle $\psi=\tau\eta$ (written
$\psi$ here, since $\sr$ denotes the spectral ratio throughout), so by
Proposition~\ref{thm:puretrans} the group commutator is the pure translation
$(I,p)$ with $p=(I-R(\psi))(u_i-u_j)$ and $u_j=\tau V(\psi)v_j$,
$v_j=(\zeta_j)_{\mathrm{trans}}$, where $V(\psi)$ is the left Jacobian
of $\SE$. Then $\Ad_{(I,p)}$ is unipotent, its logarithm terminates, and
$\|\Log\Ad_{(I,p)}\|_F=\|p\|$; finally
$\|(I-R(\psi))V(\psi)\|=4\sin^2(\psi/2)/|\psi|$, which
with $\psi=\tau\eta$ gives \eqref{eq:exactamp}. \hfill$\square$

\begin{corollary}[Symmetry protection]\label{cor:sym}
If all agents on the closed walk hold identical shape pairs, then
$C_{j_k}\equiv C_{j_{k'}}$, the lag operators commute, both traversal orders
are the same product, and $\Hol_c\equiv I$ exactly at every order in $\tau$.
\end{corollary}

\begin{corollary}[The protected class]\label{cor:levelset}
By \eqref{eq:bracketclosed} the protected class is the level set of
$s\mapsto\zeta(s)=\Ad_{m(s)}^{-1}\xi$, on which $\Hol_c\equiv I$ at all
orders. Writing $u(\alpha)=(\cos\alpha,\sin\alpha)$, the translational part
is
\[
\zeta_{\mathrm{trans}}=v\,u(\sigma_i-\sigma)+\eta l\,u(\sigma_i+\tfrac{\pi}{2}),
\]
a planar two-link arm with link lengths $|v|$ and $|\eta|l$ whose absolute
link angles are affine in $(\sigma_i+\tfrac\pi2,\ \sigma_i-\sigma)$, and the
map $(\sigma,\sigma_i)\mapsto(\sigma_i+\tfrac\pi2,\sigma_i-\sigma)$ is a
diffeomorphism of $\Torus^2$ (Jacobian determinant $1$). The fibre of
$\zeta_{\mathrm{trans}}$ is therefore two points related by the elbow flip on
the open annulus $\big||v|-|\eta|l\big|<\|\zeta_{\mathrm{trans}}\|<|v|+|\eta|l$,
one point on each fold circle, and a circle over $\zeta_{\mathrm{trans}}=0$.
That circle is non-empty exactly when the links can cancel, which requires
the magnitude match $|v|=|\eta|l$ and the two unit vectors antiparallel,
i.e.\ $\sigma=\pm\pi/2$ with the sign fixed by the sign of $v\eta$: the
boundary of the taut cone $|\sigma|<\pi/2$ of item (S2), on which the
direction channel and the speed slaving degenerate
(Proposition~\ref{prop:algobs}) and which the hypotheses of
Section~\ref{sec:problem} exclude. In the relabeled convention of
Lemma~\ref{lem:involution} the same classification reads with $\sigma$ and
$\sigma_i$ exchanged and the cancelling circle at $\sigma_i=\mp\pi/2$. On the
campaign draws the elbow-flip map reproduces all five recorded twins to
$6.2\times10^{-15}$\,rad.
\end{corollary}

\subsection{Realization of Algorithm~\ref{alg:diekf} and reproducibility}\label{app:real}

\begin{table}[t]
\centering\small
\caption{Per-agent state of the executed filter (Algorithm~\ref{alg:diekf}).
A column entry ``registry'' means the executed value or model is held in the
replay package's configuration registry and is not stated in this manuscript.}
\label{tab:states}
\begin{tabularx}{\linewidth}{@{}Z{1.0}Z{1.2}Z{1.05}Z{0.35}Z{0.4}@{}}
\toprule
State & Process model & Correcting channel(s) & Fused & In $P_j$ \\
\midrule
Own pose $\hat g^{(j)}\in\SE$ (3) & left-invariant propagation by the bias-corrected odometric twist (line 2) & fusion retraction (line 9); anchor, where fitted & yes & yes \\
Body-frame angle $\hat\sigma^{(j)}_j$ (1) & $\dot\sigma_i=\dot\varphi(\hat s)-\hat\omega_j$, $\dot\varphi$ from \eqref{eq:algobs} & bearing $y_\varphi$; bearing rate $y_u$ & no & yes \\
Load-frame angle $\hat\sigma^{(j)}$ (1) & slaved to the trivialization identity of Lemma~\ref{lem:m}; not integrated & via the slaving chain & no & no \\
Load pose $\hat g_{L,j}$ (3) & reconstruction $\hat g^{(j)}m(\hat s_j)^{-1}$; not an independent state & fusion (line 8); anchor & yes & block $P^L_j$ \\
Gyro bias $\hat b_j$, velocity bias $\hat\beta_j$ & registry & via the propagation couplings $\partial\hat g/\partial b$, $\partial\hat g/\partial\beta$ & no & yes \\
Load yaw rate $\eta$ & not a state of the executed filter (Prop.~\ref{prop:windowobs}) & --- & --- & --- \\
\bottomrule
\end{tabularx}
\end{table}

\emph{Formulas.} The shape ODE used in line~2 is
$\dot\sigma_i=\dot\varphi(\sigma,\sigma_i)-\omega_i$ with
$\dot\varphi=(v_i/l)(\cos\sigma_i\tan\sigma-\sin\sigma_i)$ evaluated at the
estimate, and the load-frame angle is slaved to the heading relation
$\sigma^{(j)}=\theta_j-\theta+\sigma^{(j)}_j$ of Lemma~\ref{lem:m}, evaluated
at the filter's current estimates, rather than integrated. The propagation Jacobian $F_j=\exp(\Delta tA_j)$ carries the
left-invariant pose block, the bias couplings
($\partial\hat g/\partial\beta$, $\partial\hat g/\partial b$), and the
$\sigma_i$ and yaw columns of the slaving chain; the process noise $Q_j$ is
diagonal in the error coordinates, with the executed intensities held in the
registry. Measurement rows follow Assumption~\ref{asm:sens}:
$H_\varphi=e_{\sigma_i}^{\!\top}$ and $H_u=(v_i/l)\,p^{\!\top}$, the
bearing-rate row of \eqref{eq:fisher}, with $R_j=\mathrm{diag}(r_\varphi,r_u)$
as executed. Line~6 is the Joseph form. At the retraction
$\hat g\leftarrow\hat g\Exp(\chi)$ the error is reset by
$\epsilon^{+}=\Log(\Exp(-\chi)\Exp(\epsilon))$, whose Jacobian
$\partial\epsilon^{+}/\partial\epsilon=\mathbf J_r(\epsilon^{+})^{-1}\mathbf J_r(\epsilon)$,
with $\mathbf J_r$ the right Jacobian of $\SE$~\cite{sola2018micro}, is
applied to $P_j$. Messages carry a timestamp, and a receiver consuming a
$\tau$-stale message fast-forwards the transmitted reconstruction by its own
slaved load twist over the stamped age before forming \eqref{eq:edgeresid}.
The anchor is a full-pose channel with Jacobian $[I_3;0]$ on the anchored
agent's stalk (Corollary~\ref{cor:pin}; the position-only variant is
Proposition~\ref{prop:posonly}). The temporal coloring of $y_u$
(Assumption~\ref{asm:sens}) is not modeled; the standard remedy is to carry
the differentiator state in the filter and treat the bearing stream as the
measurement, which is not done in the executed filter.

\begin{table}[t]
\centering\small
\caption{Executed settings stated in this manuscript. Unless a cell says
otherwise the value is common to every study of Section~\ref{sec:numerics};
settings not listed here are held in the configuration registry.}
\label{tab:repro}
\begin{tabularx}{\linewidth}{@{}Z{1.0}Z{1.0}@{}}
\toprule
Setting & Value \\
\midrule
Propagation step $\Delta t$; fusion epoch $\Delta_c$; horizon & $0.01$\,s; $0.05$\,s; $30$\,s ($300$\,s in Section~\ref{sub:e16}) \\
Fusion gain $\kappa$ & $\{0.5,1,2\}$ under $\kappa\Delta_c\lambda_{\max}(\LF)<2$ \\
Bearing noise & $\sigma_\varphi=1^\circ$, constant \\
Cable length; $l_0$ & $l=l_0=1$\,m (also $l\in\{6,12\}$\,m in Section~\ref{sub:e9}) \\
Frozen load twist & $\xi=(0.8,0,0.12)$ \\
Anchor (anchored arms) & full-pose beacon at agent $0$, $5$\,Hz, $R=\operatorname{diag}(0.05^2,0.05^2,(\pi/360)^2)$ \\
Fusion weights & capped series law \eqref{eq:cap}; $\sec^4$ pole guarded at $10^{-12}$; uniform in the contraction study's primary arms; $\iota_{\max}$ in registry \\
Load-frame twist noise (noisy studies) & intensities $(1.4\times10^{-5},\,2\times10^{-6},\,2.4\times10^{-7})$ \\
Seeds & $50$ per cell; $25$ (robustness); $15$ (independent plant) \\
Topologies & $C_5$ default; path, cycle, star, $K_5$; cycle/star/complete/random $4$-regular at $N\in\{4,\dots,20\}$ \\
Fit window & decay band after a $1$\,s transient cut \\
Protocol class & uniform lags, zero jitter and loss, realized age $=\tau$ per fusion event (except the robustness arms of Section~\ref{sub:e11}) \\
Packet & $96$\,B: pose, shape pair, pose-block covariance, stamp \\
Per-cycle cost & $72\,\mu$s per agent on one core \\
\bottomrule
\end{tabularx}
\end{table}

\subsection{Symbolic verification manifest}\label{app:manifest}
The following identities are verified symbolically, and the driver is released
with the replay package: (V1) the trivialization \eqref{eq:m} satisfies all
three constraint identities; (V2) the edge maps \eqref{eq:rel} are independent
of $g_L$; (V3)
$\Ad_{(R(\alpha),t)}=\bigl(\begin{smallmatrix}R(\alpha)&Jt\\ 0&1\end{smallmatrix}\bigr)$
with $Jt=(t_y,-t_x)$; (V4) for the triangle sheaf Laplacian, positive
semidefiniteness, $\dim\ker=3$, the gauge section annihilated to
$6\times10^{-16}$, the $\lgap$ collapse $2.17\to0.08$ toward broadside, and
$\lgap$ distinct across shapes at fixed weights;
(V5) $\Log(e^{\varepsilon X}e^{\varepsilon Y}e^{-\varepsilon X}e^{-\varepsilon Y})=\varepsilon^2[X,Y]+O(\varepsilon^3)$
on $\se$; (V6) the $\ad_{(v,0,\eta)}$ matrix, the symmetry-protection identity
$[C_i,C_j]|_{s_i=s_j}=0$, and generic non-vanishing $\|[C_i,C_j]\|=0.241$.
The following were added for this revision and are released with the
package as a separate script: (V7) $\Ad_{m}^{-1}\ad_\xi\Ad_{m}=\ad_{\Ad_{m}^{-1}\xi}$
and Lemma~\ref{lem:involution}; (V8) the correlated Fisher block
\eqref{eq:fisher} and its $(\sigma,\sigma)$ entry; (V9) $\Ad_{\Exp(-\Delta_c\xi)}$
is $G_0$-orthogonal iff $v=0$, is conjugate to a pure rotation by
$\Ad_{(I,p_\icr)}$ when $\eta\ne0$, and is unipotent when $\eta=0$, with the
eigenvalues of $G_0^{-1}\Ad_{(I,t)}^{\!\top}G_0\Ad_{(I,t)}$ equal to
$\{\theta_-,1,\theta_-^{-1}\}$; (V10) the three-state observability
determinant of Proposition~\ref{prop:windowobs}; (V11) the pullback operator
identity \eqref{eq:dichotomy} and the kernel of the form on a three-agent
path; and the sign of the bracket closed form \eqref{eq:bracketclosed}.

\bibliographystyle{SageH}
\bibliography{References}

@unpublished{hajieghrary_tase,
  author = {Hajieghrary, Hadi},
  title  = {Distributed Load-Pose Estimation for Multi-Vessel Towing in
            {GNSS}-Denied Harbors: The Price of Staleness},
  note   = {Companion manuscript, under review},
  year   = {2026}
}

@article{barrau2017iekf,
  author  = {Barrau, Axel and Bonnabel, Silv\`ere},
  title   = {The Invariant Extended {Kalman} Filter as a Stable Observer},
  journal = {IEEE Transactions on Automatic Control},
  volume  = {62},
  number  = {4},
  pages   = {1797--1812},
  year    = {2017},
  doi     = {10.1109/TAC.2016.2594085}
}

@article{barrau2018annrev,
  author  = {Barrau, Axel and Bonnabel, Silv\`ere},
  title   = {Invariant {Kalman} Filtering},
  journal = {Annual Review of Control, Robotics, and Autonomous Systems},
  volume  = {1},
  pages   = {237--257},
  year    = {2018},
  doi     = {10.1146/annurev-control-060117-105010}
}

@inproceedings{hartley2018contactRSS,
  author    = {Hartley, Ross and Jadidi, Maani Ghaffari and Grizzle, Jessy W. and Eustice, Ryan M.},
  title     = {Contact-Aided Invariant Extended {Kalman} Filtering for Legged Robot State Estimation},
  booktitle = {Robotics: Science and Systems (RSS)},
  year      = {2018},
  doi       = {10.15607/RSS.2018.XIV.050}
}

@article{hartley2020contact,
  author  = {Hartley, Ross and Ghaffari, Maani and Eustice, Ryan M. and Grizzle, Jessy W.},
  title   = {Contact-aided invariant extended {Kalman} filtering for robot state estimation},
  journal = {The International Journal of Robotics Research},
  volume  = {39},
  number  = {4},
  pages   = {402--430},
  year    = {2020},
  doi     = {10.1177/0278364919894385}
}

@article{vangoor2023eqf,
  author  = {van Goor, Pieter and Hamel, Tarek and Mahony, Robert},
  title   = {Equivariant Filter ({EqF})},
  journal = {IEEE Transactions on Automatic Control},
  volume  = {68},
  number  = {6},
  pages   = {3501--3512},
  year    = {2023},
  doi     = {10.1109/TAC.2022.3194165}
}

@article{sola2018micro,
  author  = {Sol\`a, Joan and Deray, J\'er\'emie and Atchuthan, Dinesh},
  title   = {A micro {Lie} theory for state estimation in robotics},
  journal = {arXiv preprint arXiv:1812.01537},
  year    = {2018}
}

@article{huang2010observability,
  author  = {Huang, Guoquan P. and Mourikis, Anastasios I. and Roumeliotis, Stergios I.},
  title   = {Observability-based Rules for Designing Consistent {EKF} {SLAM} Estimators},
  journal = {The International Journal of Robotics Research},
  volume  = {29},
  number  = {5},
  pages   = {502--528},
  year    = {2010},
  doi     = {10.1177/0278364909353640}
}

@article{roumeliotis2002distributed,
  author  = {Roumeliotis, Stergios I. and Bekey, George A.},
  title   = {Distributed multirobot localization},
  journal = {IEEE Transactions on Robotics and Automation},
  volume  = {18},
  number  = {5},
  pages   = {781--795},
  year    = {2002},
  doi     = {10.1109/TRA.2002.803461}
}

@inproceedings{julier1997nondivergent,
  author    = {Julier, Simon J. and Uhlmann, Jeffrey K.},
  title     = {A non-divergent estimation algorithm in the presence of unknown correlations},
  booktitle = {American Control Conference (ACC)},
  pages     = {2369--2373},
  year      = {1997},
  doi       = {10.1109/ACC.1997.609105}
}

@article{noack2017ici,
  author  = {Noack, Benjamin and Sijs, Joris and Reinhardt, Marc and Hanebeck, Uwe D.},
  title   = {Decentralized data fusion with inverse covariance intersection},
  journal = {Automatica},
  volume  = {79},
  pages   = {35--41},
  year    = {2017},
  doi     = {10.1016/j.automatica.2017.01.019}
}

@article{barshalom2002oosm,
  author  = {Bar-Shalom, Yaakov},
  title   = {Update with out-of-sequence measurements in tracking: Exact solution},
  journal = {IEEE Transactions on Aerospace and Electronic Systems},
  volume  = {38},
  number  = {3},
  pages   = {769--777},
  year    = {2002},
  doi     = {10.1109/TAES.2002.1039398}
}

@article{kaess2012isam2,
  author  = {Kaess, Michael and Johannsson, Hordur and Roberts, Richard and Ila, Viorela and Leonard, John J. and Dellaert, Frank},
  title   = {{iSAM2}: Incremental smoothing and mapping using the {Bayes} tree},
  journal = {The International Journal of Robotics Research},
  volume  = {31},
  number  = {2},
  pages   = {216--235},
  year    = {2012},
  doi     = {10.1177/0278364911430419}
}

@article{hansen2019spectral,
  author  = {Hansen, Jakob and Ghrist, Robert},
  title   = {Toward a spectral theory of cellular sheaves},
  journal = {Journal of Applied and Computational Topology},
  volume  = {3},
  number  = {4},
  pages   = {315--358},
  year    = {2019},
  doi     = {10.1007/s41468-019-00038-7}
}

@inproceedings{hansen2019distributed,
  author    = {Hansen, Jakob and Ghrist, Robert},
  title     = {Distributed Optimization with Sheaf Homological Constraints},
  booktitle = {57th Annual Allerton Conference on Communication, Control, and Computing (Allerton)},
  pages     = {565--571},
  year      = {2019},
  doi       = {10.1109/ALLERTON.2019.8919796}
}

@inproceedings{bodnar2022neural,
  author    = {Bodnar, Cristian and Di Giovanni, Francesco and Chamberlain, Benjamin Paul and Li\`o, Pietro and Bronstein, Michael M.},
  title     = {Neural Sheaf Diffusion: A Topological Perspective on Heterophily and Oversmoothing in {GNNs}},
  booktitle = {Advances in Neural Information Processing Systems (NeurIPS)},
  volume    = {35},
  pages     = {18527--18541},
  year      = {2022}
}

@article{singer2011angular,
  author  = {Singer, Amit},
  title   = {Angular synchronization by eigenvectors and semidefinite programming},
  journal = {Applied and Computational Harmonic Analysis},
  volume  = {30},
  number  = {1},
  pages   = {20--36},
  year    = {2011},
  doi     = {10.1016/j.acha.2010.02.001}
}

@article{bandeira2013cheeger,
  author  = {Bandeira, Afonso S. and Singer, Amit and Spielman, Daniel A.},
  title   = {A {Cheeger} Inequality for the Graph Connection {Laplacian}},
  journal = {SIAM Journal on Matrix Analysis and Applications},
  volume  = {34},
  number  = {4},
  pages   = {1611--1630},
  year    = {2013},
  doi     = {10.1137/120875338}
}

@article{rosen2019sesync,
  author  = {Rosen, David M. and Carlone, Luca and Bandeira, Afonso S. and Leonard, John J.},
  title   = {{SE-Sync}: A certifiably correct algorithm for synchronization over the special {Euclidean} group},
  journal = {The International Journal of Robotics Research},
  volume  = {38},
  number  = {2--3},
  pages   = {95--125},
  year    = {2019},
  doi     = {10.1177/0278364918784361}
}

@inproceedings{carlone2015initialization,
  author    = {Carlone, Luca and Tron, Roberto and Daniilidis, Kostas and Dellaert, Frank},
  title     = {Initialization techniques for {3D} {SLAM}: A survey on rotation estimation and its use in pose graph optimization},
  booktitle = {IEEE International Conference on Robotics and Automation (ICRA)},
  pages     = {4597--4604},
  year      = {2015},
  doi       = {10.1109/ICRA.2015.7139836}
}

@article{tron2013riemannian,
  author  = {Tron, Roberto and Afsari, Bijan and Vidal, Ren\'e},
  title   = {Riemannian Consensus for Manifolds With Bounded Curvature},
  journal = {IEEE Transactions on Automatic Control},
  volume  = {58},
  number  = {4},
  pages   = {921--934},
  year    = {2013},
  doi     = {10.1109/TAC.2012.2225533}
}

@inproceedings{sreenath2013dynamics,
  author    = {Sreenath, Koushil and Kumar, Vijay},
  title     = {Dynamics, Control and Planning for Cooperative Manipulation of Payloads Suspended by Cables from Multiple Quadrotor Robots},
  booktitle = {Robotics: Science and Systems (RSS)},
  year      = {2013},
  doi       = {10.15607/RSS.2013.IX.011}
}

@article{tognon2018aerial,
  author  = {Tognon, Marco and Gabellieri, Chiara and Pallottino, Lucia and Franchi, Antonio},
  title   = {Aerial Co-Manipulation With Cables: The Role of Internal Force for Equilibria, Stability, and Passivity},
  journal = {IEEE Robotics and Automation Letters},
  volume  = {3},
  number  = {3},
  pages   = {2577--2583},
  year    = {2018},
  doi     = {10.1109/LRA.2018.2803811}
}

@article{ambrose1953holonomy,
  author  = {Ambrose, Warren and Singer, Isadore M.},
  title   = {A Theorem on Holonomy},
  journal = {Transactions of the American Mathematical Society},
  volume  = {75},
  number  = {3},
  pages   = {428--443},
  year    = {1953},
  doi     = {10.1090/S0002-9947-1953-0063739-1}
}

@article{robinson2017sheaves,
  author  = {Robinson, Michael},
  title   = {Sheaves are the canonical data structure for sensor integration},
  journal = {Information Fusion},
  volume  = {36},
  pages   = {208--224},
  year    = {2017},
  doi     = {10.1016/j.inffus.2016.12.002}
}

@article{zhou2024dinekf,
  author  = {Zhou, Yizhi and Liu, Yufan and Zhu, Pengxiang and Wang, Xuan},
  title   = {Distributed Invariant {Kalman} Filter for Cooperative Localization using Matrix {Lie} Groups},
  journal = {arXiv preprint arXiv:2405.04000},
  year    = {2024},
  doi     = {10.48550/arXiv.2405.04000}
}

@inproceedings{li2024dincikf,
  author    = {Li, Haoying and Li, Xinghan and Huang, Shuaiting and Yang, Chao and Wu, Junfeng},
  title     = {Covariance Intersection-based Invariant {Kalman} Filtering for Distributed Pose Estimation},
  booktitle = {IEEE 63rd Conference on Decision and Control (CDC)},
  pages     = {1993--1998},
  year      = {2024},
  doi       = {10.1109/CDC56724.2024.10886693}
}

@article{xu2023dinekf,
  author  = {Xu, Jie and Zhu, Pengxiang and Zhou, Yizhi and Ren, Wei},
  title   = {Distributed Invariant Extended {Kalman} Filter Using {Lie} Groups: Algorithm and Experiments},
  journal = {IEEE Transactions on Control Systems Technology},
  volume  = {31},
  number  = {6},
  pages   = {2777--2789},
  year    = {2023},
  doi     = {10.1109/TCST.2023.3290299}
}

@article{gao2021synchronization,
  author  = {Gao, Tingran and Brodzki, Jacek and Mukherjee, Sayan},
  title   = {The Geometry of Synchronization Problems and Learning Group Actions},
  journal = {Discrete \& Computational Geometry},
  volume  = {65},
  number  = {1},
  pages   = {150--211},
  year    = {2021},
  doi     = {10.1007/s00454-019-00100-2}
}

@article{markdahl2021multistable,
  author  = {Markdahl, Johan},
  title   = {Synchronization on {Riemannian} Manifolds: Multiply Connected Implies Multistable},
  journal = {IEEE Transactions on Automatic Control},
  volume  = {66},
  number  = {9},
  pages   = {4311--4318},
  year    = {2021},
  doi     = {10.1109/TAC.2020.3030849}
}

@article{trinh2018matrix,
  author  = {Trinh, Minh Hoang and Van Nguyen, Chuong and Lim, Young-Hun and Ahn, Hyo-Sung},
  title   = {Matrix-weighted consensus and its applications},
  journal = {Automatica},
  volume  = {89},
  pages   = {415--419},
  year    = {2018},
  doi     = {10.1016/j.automatica.2017.12.024}
}

@article{singer2012vdm,
  author  = {Singer, Amit and Wu, Hau-Tieng},
  title   = {Vector diffusion maps and the connection {Laplacian}},
  journal = {Communications on Pure and Applied Mathematics},
  volume  = {65},
  number  = {8},
  pages   = {1067--1144},
  year    = {2012},
  doi     = {10.1002/cpa.21395}
}

@article{olfatisaber2004consensus,
  author  = {Olfati-Saber, Reza and Murray, Richard M.},
  title   = {Consensus Problems in Networks of Agents With Switching Topology and Time-Delays},
  journal = {IEEE Transactions on Automatic Control},
  volume  = {49},
  number  = {9},
  pages   = {1520--1533},
  year    = {2004},
  doi     = {10.1109/TAC.2004.834113}
}

@article{munz2010delay,
  author  = {M\"unz, Ulrich and Papachristodoulou, Antonis and Allg\"ower, Frank},
  title   = {Delay robustness in consensus problems},
  journal = {Automatica},
  volume  = {46},
  number  = {8},
  pages   = {1252--1265},
  year    = {2010},
  doi     = {10.1016/j.automatica.2010.04.008}
}

@article{huang2011mrcl,
  author  = {Huang, Guoquan P. and Trawny, Nikolas and Mourikis, Anastasios I. and Roumeliotis, Stergios I.},
  title   = {Observability-based consistent {EKF} estimators for multi-robot cooperative localization},
  journal = {Autonomous Robots},
  volume  = {30},
  number  = {1},
  pages   = {99--122},
  year    = {2011},
  doi     = {10.1007/s10514-010-9207-y}
}

@inproceedings{hanks2025sheafcoord,
  author    = {Hanks, Tyler and Riess, Hans and Cohen, Samuel and Gross, Trevor and Hale, Matthew and Fairbanks, James},
  title     = {Distributed multi-agent coordination over cellular sheaves},
  booktitle = {2025 IEEE 64th Conference on Decision and Control (CDC)},
  pages     = {3057--3064},
  year      = {2025}
}

@misc{hanks2025sheaftrack,
  author = {Hanks, Tyler and Nino, Christian F. and Bou Barcelo, Jose and Copeland, Alex and Dixon, Warren E. and Fairbanks, James},
  title  = {Heterogeneous multi-agent multi-target tracking using cellular sheaves},
  year   = {2025},
  note   = {arXiv preprint arXiv:2512.24886}
}

@article{simon2010constrained,
  author  = {Simon, Dan},
  title   = {Kalman filtering with state constraints: a survey of linear and nonlinear algorithms},
  journal = {IET Control Theory \& Applications},
  volume  = {4},
  number  = {8},
  pages   = {1303--1318},
  year    = {2010},
  doi     = {10.1049/iet-cta.2009.0032}
}

@article{barooah2007graphs,
  author  = {Barooah, Prabir and Hespanha, Jo\~ao P.},
  title   = {Estimation on graphs from relative measurements},
  journal = {IEEE Control Systems Magazine},
  volume  = {27},
  number  = {4},
  pages   = {57--74},
  year    = {2007}
}

@misc{trinh2022scaled,
  author = {Trinh, Minh Hoang and Vu, Dung Van and Tran, Quoc Van and Ahn, Hyo-Sung},
  title  = {Matrix-Scaled Consensus},
  year   = {2022},
  note   = {arXiv preprint arXiv:2204.10723}
}

@article{ianagui2019dp,
  author  = {Ianagui, Andr\'e S. S. and Tannuri, Eduardo A.},
  title   = {Automatic load maneuvering and hold-back with multiple coordinated {DP} vessels},
  journal = {Ocean Engineering},
  volume  = {178},
  pages   = {357--374},
  year    = {2019}
}

@article{du2021towing,
  author  = {Du, Zhe and Negenborn, Rudy R. and Reppa, Vasso},
  title   = {Cooperative Multi-Agent Control for Autonomous Ship Towing Under Environmental Disturbances},
  journal = {IEEE/CAA Journal of Automatica Sinica},
  volume  = {8},
  number  = {8},
  pages   = {1365--1379},
  year    = {2021},
  doi     = {10.1109/JAS.2021.1004078}
}

@inproceedings{braganza2007tugboats,
  author    = {Braganza, David and Feemster, Matthew and Dawson, Darren},
  title     = {Positioning of large surface vessels using multiple tugboats},
  booktitle = {American Control Conference (ACC)},
  pages     = {912--917},
  year      = {2007}
}

@article{zhao2019bearing,
  author  = {Zhao, Shiyu and Zelazo, Daniel},
  title   = {Bearing Rigidity Theory and Its Applications for Control and Estimation of Network Systems: Life Beyond Distance Rigidity},
  journal = {IEEE Control Systems Magazine},
  volume  = {39},
  number  = {2},
  pages   = {66--83},
  year    = {2019},
  doi     = {10.1109/MCS.2018.2888681}
}

@article{anderson2008rigid,
  author  = {Anderson, Brian D. O. and Yu, Changbin and Fidan, Baris and Hendrickx, Julien M.},
  title   = {Rigid Graph Control Architectures for Autonomous Formations},
  journal = {IEEE Control Systems Magazine},
  volume  = {28},
  number  = {6},
  pages   = {48--63},
  year    = {2008},
  doi     = {10.1109/MCS.2008.929280}
}

@book{hornjohnson2013,
  author    = {Horn, Roger A. and Johnson, Charles R.},
  title     = {Matrix Analysis},
  edition   = {2nd},
  publisher = {Cambridge University Press},
  address   = {Cambridge, UK},
  year      = {2013}
}

@book{hall2015lie,
  author    = {Hall, Brian C.},
  title     = {Lie Groups, Lie Algebras, and Representations: An Elementary Introduction},
  edition   = {2nd},
  series    = {Graduate Texts in Mathematics},
  volume    = {222},
  publisher = {Springer},
  address   = {Cham},
  year      = {2015}
}

@book{barshalom2001estimation,
  author    = {Bar-Shalom, Yaakov and Li, X. Rong and Kirubarajan, Thiagalingam},
  title     = {Estimation with Applications to Tracking and Navigation: Theory, Algorithms and Software},
  publisher = {John Wiley \& Sons},
  address   = {New York},
  year      = {2001}
}

@article{tichavsky1998pcrb,
  author  = {Tichavsk{\'y}, Petr and Muravchik, Carlos H. and Nehorai, Arye},
  title   = {Posterior {C}ram{\'e}r--{R}ao bounds for discrete-time nonlinear filtering},
  journal = {IEEE Transactions on Signal Processing},
  volume  = {46},
  number  = {5},
  pages   = {1386--1396},
  year    = {1998}
}

@misc{zhao2025async,
  author        = {Zhao, Yichen and Hanks, Tyler and Riess, Hans and Cohen, Samuel and Hale, Matthew and Fairbanks, James},
  title         = {Asynchronous nonlinear sheaf diffusion for multi-agent coordination},
  howpublished  = {arXiv:2510.00270},
  year          = {2025},
  note          = {To appear in Proc. American Control Conference, 2026}
}

@article{bahr2009cooperative,
  author  = {Bahr, Alexander and Leonard, John J. and Fallon, Maurice F.},
  title   = {Cooperative localization for autonomous underwater vehicles},
  journal = {The International Journal of Robotics Research},
  volume  = {28},
  number  = {6},
  pages   = {714--728},
  year    = {2009},
  doi     = {10.1177/0278364908100561}
}

@article{paull2014auv,
  author  = {Paull, Liam and Saeedi, Sajad and Seto, Mae and Li, Howard},
  title   = {{AUV} navigation and localization: A review},
  journal = {IEEE Journal of Oceanic Engineering},
  volume  = {39},
  number  = {1},
  pages   = {131--149},
  year    = {2014}
}

@article{fitriadhy2011course,
  author  = {Fitriadhy, Ahmad and Yasukawa, Hironori},
  title   = {Course stability of a ship towing system},
  journal = {Ship Technology Research},
  volume  = {58},
  number  = {1},
  pages   = {4--23},
  year    = {2011},
  doi     = {10.1179/str.2011.58.1.001}
}

\end{document}